\documentclass[fleqn,usenatbib]{mnras}
\usepackage{newtxtext,newtxmath}
\usepackage[T1]{fontenc}
\DeclareRobustCommand{\VAN}[3]{#2}
\let\VANthebibliography\thebibliography
\def\thebibliography{\DeclareRobustCommand{\VAN}[3]{##3}\VANthebibliography}
\usepackage{graphicx}
\usepackage{amsmath}
\usepackage{microtype}

\newcommand{\Ncand}{six}

\title[New black holes with luminous companions in Gaia DR4]{New highly plausible black holes with luminous companions in \textit{Gaia} DR4}

\author[T. Mouzykantskii et al.]{
Tatiana Mouzykantskii,$^{1,2}$\thanks{E-mail: tmbm4@cam.ac.uk}
Zofia Kaczmarek$^{3}$
and Vasily Belokurov$^{1}$
\\
$^{1}$Institute of Astronomy, University of Cambridge, Madingley Road, Cambridge CB3 0HA, UK\\
$^{2}$Trinity College, University of Cambridge, Cambridge CB2 1TQ, UK\\
$^{3}$Zentrum f\"ur Astronomie der Universit\"at Heidelberg, Astronomisches Rechen-Institut, M\"onchhofstr. 12--14, 69120 Heidelberg, Germany
}

\date{Accepted XXX. Received YYY; in original form ZZZ}
\pubyear{2026}

\begin{document}
\label{firstpage}
\pagerange{\pageref{firstpage}--\pageref{lastpage}}
\maketitle

\begin{abstract}
We search the Gaia DR4 epoch astrometry for dormant black holes in binaries with luminous companions. Among the 416\,257 stars brighter than $G=16$ with $\mathrm{RUWE}>1.15$ and no Gaia DR4 orbital solution, we look for those whose astrometric orbit requires a companion too massive to be an ordinary star. Our method does not rely on published orbits, and so picks up systems that fell off the edges of the Gaia DR4 binary analysis. For half of them, orbital motion ignored by the single-star solution biases the catalogue parallax below the pipeline's input cut; the others are too distant or too eccentric to pass its cuts. We find \Ncand{} black-hole candidates, each with an unseen companion heavier than $5.4\,\mathrm{M}_\odot$ at 99 per cent confidence. A star of that mass, or a close pair of stars, would outshine the host. Independent data confirm the orbits of three: Gaia radial velocities for two and, for a $\delta$~Scuti host, the timing of its pulsations. One system, with $e=0.96$, is to our knowledge the most eccentric black-hole binary known, and five of the six have $e>0.5$. Three lie 5--9\,kpc away, beyond all 26 Gaia DR4 black holes. One orbits a halo giant with $[\mathrm{Fe/H}]\approx-3$, possibly the most metal-poor black-hole host known; its orbit resembles that of the LMS-1/Wukong debris. We test the search thoroughly on realistic mock data: none of 117\,500 noise trials passes it, and it recovers a third of injected black holes. We therefore regard all six as high-confidence candidates, although the search is far from exhaustive.
\end{abstract}

\begin{keywords}
stars: black holes -- binaries: general -- astrometry -- Galaxy: kinematics and dynamics
\end{keywords}

\section{Introduction}
\label{sec:intro}

\begin{figure*}
    \centering
    \includegraphics[width=\textwidth]{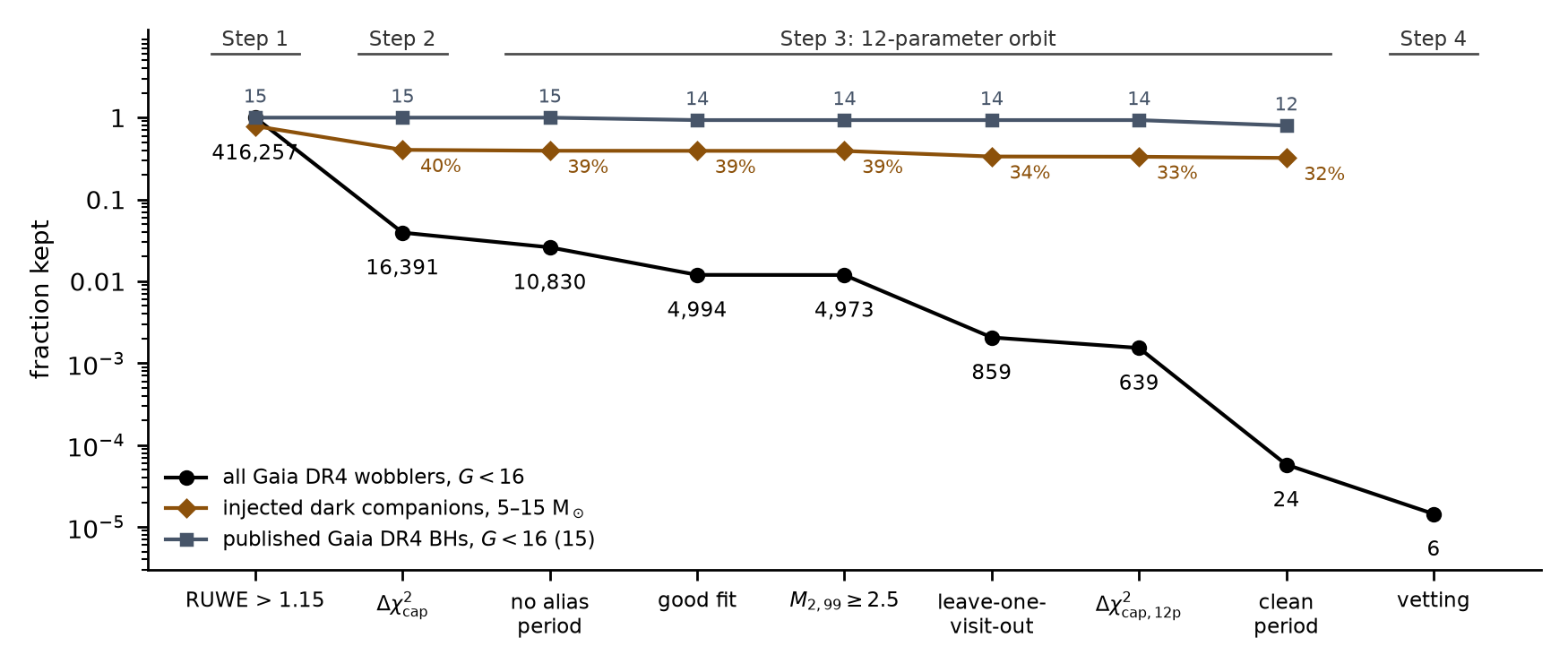}
    \caption{Fraction of stars kept after each cut of the search. Black: the 416\,257 Gaia DR4 stars with $G<16$, $\mathrm{RUWE}>1.15$ and no NSS solution (numbers: stars kept). Brown: 1\,000 dark companions of 5--15\,M$_\odot$ injected into the epoch astrometry of real astrometrically well-behaved stars (percentages: fraction recovered; Section~\ref{sec:completeness}). Their RUWE is computed from the per-transit positions, whereas the catalogue RUWE uses the individual CCD observations, about nine per transit; for our candidates $(\mathrm{RUWE}_\mathrm{transit}^2-1)/(\mathrm{RUWE}^2-1)=9.1$--$10.9$, so Step~1 is applied to the injections at $\mathrm{RUWE}=[1+(\mathrm{RUWE}_\mathrm{transit}^2-1)/9.3]^{1/2}$. Grey: the 15 published astrometric Gaia DR4 black holes with $G<16$ \citep{GaiaBH26}; BH26 fails the fit cut and BH1 and BH17 fall in the excluded period ranges.}
    \label{fig:funnel}
\end{figure*}

After decades of fumbling in the dark, we have begun to make great strides in our understanding of stellar black holes, and we can now shape our ignorance into clear, pressing questions. Here are five of them.
Is there a gap between the heaviest neutron stars and the lightest black holes, at roughly 2.5--5\,$\mathrm{M}_\odot$, and if so, why \citep{Bailyn98,Ozel10,Farr11,Kreidberg12,Fryer12,Abbott20GW190814,Abbott23GWTC3pop,Abac24}?
What is the dominant channel for the formation of black-hole binaries: were the two companions born together, or were the pairs assembled later in dense star clusters \citep{Rodriguez16,Mapelli20,Zevin21,MandelFarmer22,DiCarlo24,Nagarajan25}?
What controls the kicks that black holes receive at birth, which shape the masses, periods and eccentricities of the binaries that survive \citep{Repetto12,Janka13,Mandel16,Atri19,Callister21,Shenar22,Nagarajan25kick}?
How does the mass of a black hole depend on the chemistry of its progenitor star \citep{Vink01,Belczynski10,Spera15,Abbott16GW150914,Neijssel19}?
And at what stage of Galactic evolution did black holes form most prolifically \citep{Lamberts18,FishbachKalogera21,vanSon22,WaggUnderworld26}?

About $100$ million stellar-mass black holes are expected in the Milky Way \citep{Timmes96,Samland98,Agol02,Olejak20}, yet only a few dozen are known; until recently, nearly all of them were found in X-ray binaries \citep{CorralSantana16}.
Additionally, gravitational-wave searches have revealed several hundred extragalactic merging black holes \citep{GWTC3,GWTC4}.
Neither sample can fully answer the questions above.
X-ray binaries are detected because their black holes feed on a close companion \citep{Remillard06,CasaresJonker14}. Very few black holes are expected to follow this evolutionary track: the mass loss and natal kick at the black hole's birth disrupt many systems and leave most survivors on wide, eccentric orbits \citep{Blaauw61,Kalogera96,Renzo19, Olejak20}. Black holes found in X-ray binaries are therefore a small and strongly biased subset of the Galactic population.
The need for X-ray emission also restricts the sample to orbits of hours to weeks, which mass transfer has reshaped since the black hole formed \citep{Podsiadlowski03,CorralSantana16}.
Finally, their masses depend on the orbital inclination, a long-standing source of systematic error \citep{Kreidberg12,CasaresJonker14}.
Gravitational waves weigh black holes precisely, but only at the end of their lives, as tight pairs in distant galaxies \citep{GWTC3,GWTC4}.
There is no star in these systems to tell us their age, chemistry or birthplace.

However, a dormant black hole on a wide orbit around an ordinary star keeps the record of its formation conditions \citep{Breivik17,Mashian17,ElBadry24review}.
Mass transfer has not rewritten its orbit, so the period and eccentricity still carry the imprint of the birth kick and of any later encounters \citep{Kalogera96}.
Its companion records the chemistry of the gas the pair formed from, and its Galactic orbit points back to where they formed, as for BH3 \citep{Balbinot24,Hackshaw25,VandenBroeck26}.
The difficulty, of course, is finding them: a dormant black hole emits nothing, and gives itself away only through the motion of its companion \citep{Chawla22}.

ESA's astrometric mission Gaia \citep{GaiaMission16} is a black-hole machine.
It finds black holes through the motion of their companions on the sky alone, so its sample is free of the selection by accretion that shapes the X-ray binaries \citep{Breivik17,Chawla22}.
The first glimpses were tantalising.
Gaia BH1 and BH2, a Sun-like star and a red giant, orbit black holes of about $9\,\mathrm{M}_\odot$ every 186 and 1277 days, on wide orbits that standard binary evolution struggles to explain \citep{ElBadry23a,ElBadry23b}.
Gaia BH3 holds a $33\,\mathrm{M}_\odot$ black hole around a very metal-poor giant, in the debris of a disrupted star cluster \citep{Panuzzo24,Balbinot24}.
Gaia DR4 has now turned these glimpses into a population of 26 black holes, in which trends can be seen for the first time \citep{GaiaBH26}.
It brought surprises: masses from 6 to $37\,\mathrm{M}_\odot$ with none in the gap, eccentricities up to 0.9, the heaviest black holes around the most metal-poor stars, and a black hole orbited by a white dwarf.
But the sample comes with its own selection biases.
Astrometry favours bright, nearby stars on orbits of months to years, shorter than the span of the data \citep{ElBadry24sel,Nagarajan25}, and the DR4 pipeline publishes only the most secure solutions.

The Gaia Data Processing and Analysis Consortium has made it remarkably easy to mine the riches of the Gaia archive.
DR4 releases, for the first time, the individual astrometric measurements of every star, not only the orbits its pipeline chose to publish \citep{GaiaDR4,Hernandez26}.
We are inspired by the trailblazing searches that found Gaia BH1, BH2 and BH3 \citep{ElBadry23a,ElBadry23b,Panuzzo24}, and guided by recipes for recognising a dark companion from an astrometric orbit alone \citep[e.g.][]{Shahaf19,Shahaf23,Penoyre2022,Andrew2022} and by predictions of how many black holes Gaia should find, and of what kind \citep{Breivik17,Mashian17,Yamaguchi18,Janssens22,Chawla22,Shikauchi23,Nagarajan25}.
Our approach is simple, and differs from earlier searches.
Rather than start from published orbits, we ask of every wobbling star's measurements whether an ordinary companion can explain them.
We fit each star twice, once with any orbit and once with the largest orbit a companion of stellar mass could produce, and keep the stars that the second fit cannot describe.
The DR4 pipeline answers a broader question.
It must deliver reliable orbits for binaries of every kind across the whole sky, so it fits orbits only for stars on an input list, chosen partly by their single-star parallax, and publishes only the orbits that pass strict significance tests \citep{Arenou26}.
The black holes are then identified among the published solutions \citep{GaiaBH26}.
Our search needs neither step.
It fits the parallax together with the orbit, and it asks only for a secure lower limit on the companion's mass, not for a fully determined orbit.
It can therefore reach black holes that the pipeline was not built to find, such as distant or very eccentric ones.
Injected companions and noise trials tell us what the search can find and how often it is fooled.

\begin{figure*}
    \centering
    \includegraphics[width=\textwidth]{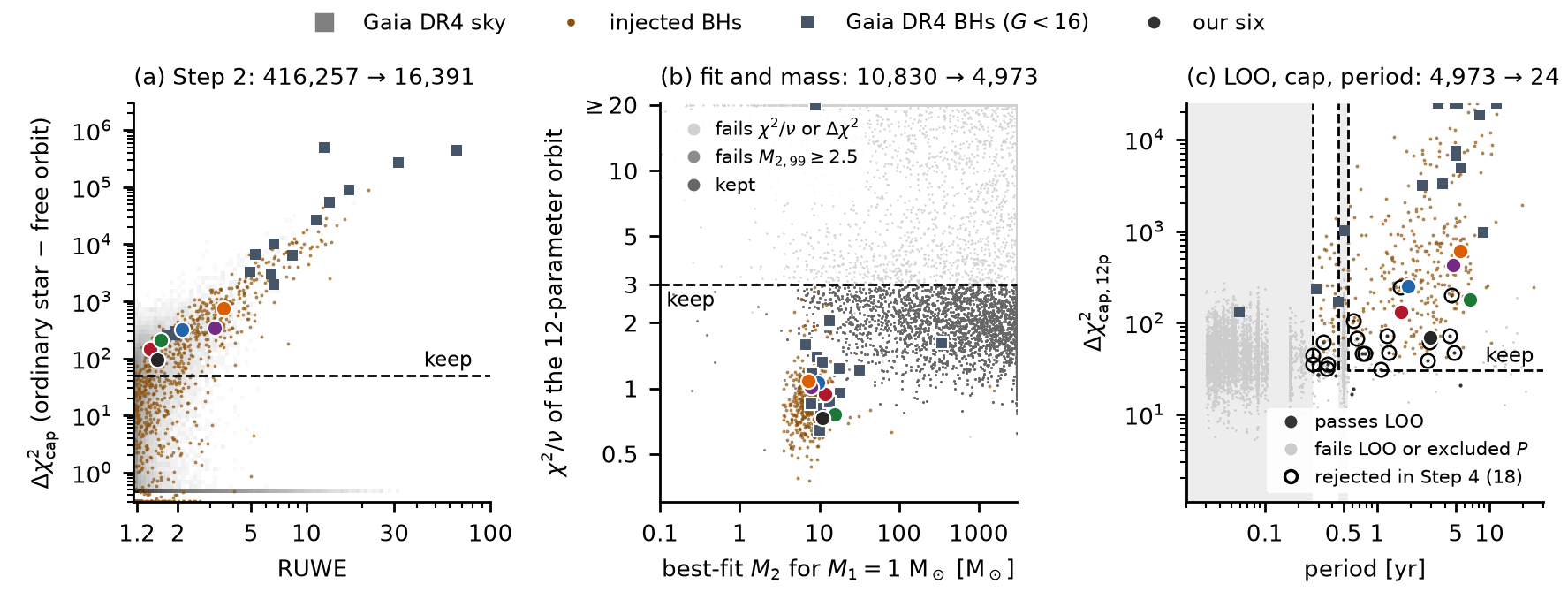}
    \caption{The cuts of the search. (a) Step 2: $\Delta\chi^2_\mathrm{cap}$ against RUWE for all 416\,257 stars (grey scale: number of stars; $\Delta\chi^2_\mathrm{cap}\le0.45$ is drawn at the bottom edge). Injected companions are plotted at the catalogue-equivalent RUWE (Fig.~\ref{fig:funnel}). (b) Step 3, fit and mass: $\chi^2/\nu$ of the 12-parameter orbit against the best-fitting $M_2$ for a 1\,M$_\odot$ host, for the 10\,830 stars with alias-free periods; values above 20 are drawn at the top edge. Shading marks stars that fail the fit cut, pass it but fail $M_{2,99}\ge2.5$\,M$_\odot$, or pass both. (c) The remaining cuts for the 4\,973 stars that pass (b): $\Delta\chi^2_\mathrm{cap,12p}$ against period. Dashed outline: the kept region; grey bands: excluded periods. Open circles: the 18 clean-period stars rejected in Step 4. Brown: injected dark companions at the same stage, in (b) those with alias-free periods; squares: published Gaia DR4 black holes; coloured circles: our \Ncand{} candidates (colours as in Fig.~\ref{fig:sky}).}
    \label{fig:search2d}
\end{figure*}

The paper is structured as follows.
Section~\ref{sec:data} describes the Gaia DR4 data, including XPANDA, our catalogue of stellar atmospheric parameters, absolute magnitudes and distances from the XP spectra.
It then sets out our search for dark companions in the epoch astrometry, and tests it on the published black holes, on noise trials and on injected companions.
Section~\ref{sec:candidates} presents the \Ncand{} candidates, their orbits and why the DR4 pipeline missed them.
Section~\ref{sec:followup} takes a closer look at each system: its host star, counterparts at other wavelengths, Galactic orbit and follow-up data.
Section~\ref{sec:discussion} places the candidates in the context of the questions above and summarises our conclusions.
The appendices give the details of XPANDA, the orbit fits, the DR4 selection, the search benchmarks, the RVS spectra of 2041 and the pulsation timing of 5255.

\section{Data and search}
\label{sec:data}

\subsection{Gaia DR4 epoch astrometry and the parent sample}
\label{sec:epochs}

From the Gaia DR4 catalogue \citep{GaiaDR4,Hernandez26} we select stars with $G<16$ (\texttt{raw\_g\_mean\_mag}), a full astrometric solution (\texttt{astrometric\_params}\,=\,95), no duplicate or quality flags (\texttt{duplicated\_source}\,=\,false, \texttt{quality\_flag}\,=\,0) and clean image parameters (\texttt{ipd\_gof\_harmonic\_amplitude}\,$\le0.2$, \texttt{ipd\_frac\_multi\_peak}\,$\le2$, to reject partially resolved doubles), with no cut on parallax. Of these, 417\,048 pass Step~1 of the search (Section~\ref{sec:search}; $\mathrm{RUWE}>1.15$ and no non-single star solution available), and 416\,257 (99.8 per cent) have epoch astrometry in the $G<16$ public release (\texttt{EpochAstrometryGoldenSample}). For each transit we form the inverse-variance weighted mean along-scan (AL) centroid, and the circular mean scan angle, over the astrometric-field CCDs used by the astrometric solution (\texttt{used\_by\_agis\_al}), relative to the J2017.5 catalogue position. The formal transit uncertainties exclude the single-star astrometric excess noise, which for a binary absorbs part of the orbital signal.

\subsection{Stellar parameters and distances from XPANDA}
\label{sec:xp}

We take the effective temperature, surface gravity, metallicity and absolute magnitude $M_G$ of every host from a catalogue that we
computed from the Gaia DR4 \citep{GaiaDR4} BP/RP (XP) mean spectra \citep{DeAngeli26} of all $1.82\times10^{9}$ sources that have them, using XPANDA (XP Absolute
magNitudes, Distances and Abundances; release 5.4; Belokurov et al., in prep.). This neural network estimates the four quantities from the shape of the XP spectrum and the \citet{SFD98} reddening alone; it uses neither the
parallax nor auxiliary broad-band photometry. Each quantity comes as a posterior distribution, which we summarise by its median and 16th and
84th percentiles. $M_G$, the apparent magnitude and the extinction from 3D dust maps give a distance that is independent of the
astrometry. Appendix~\ref{app:xp} describes the model and its validation (Fig.~\ref{fig:xp}).

\begin{figure*}
    \centering
    \includegraphics[width=0.83\textwidth]{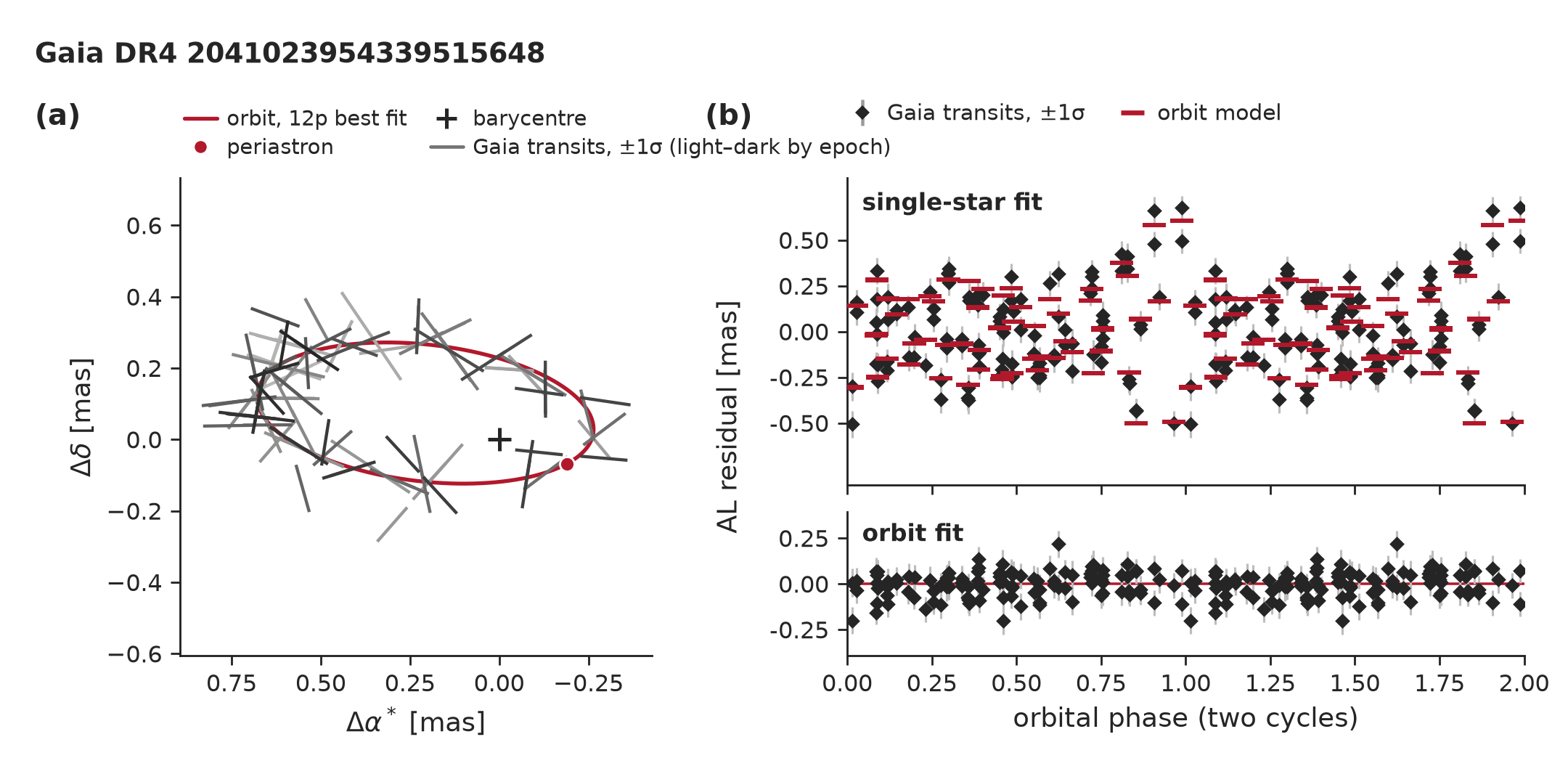}\\[0.3em]
    \includegraphics[width=0.83\textwidth]{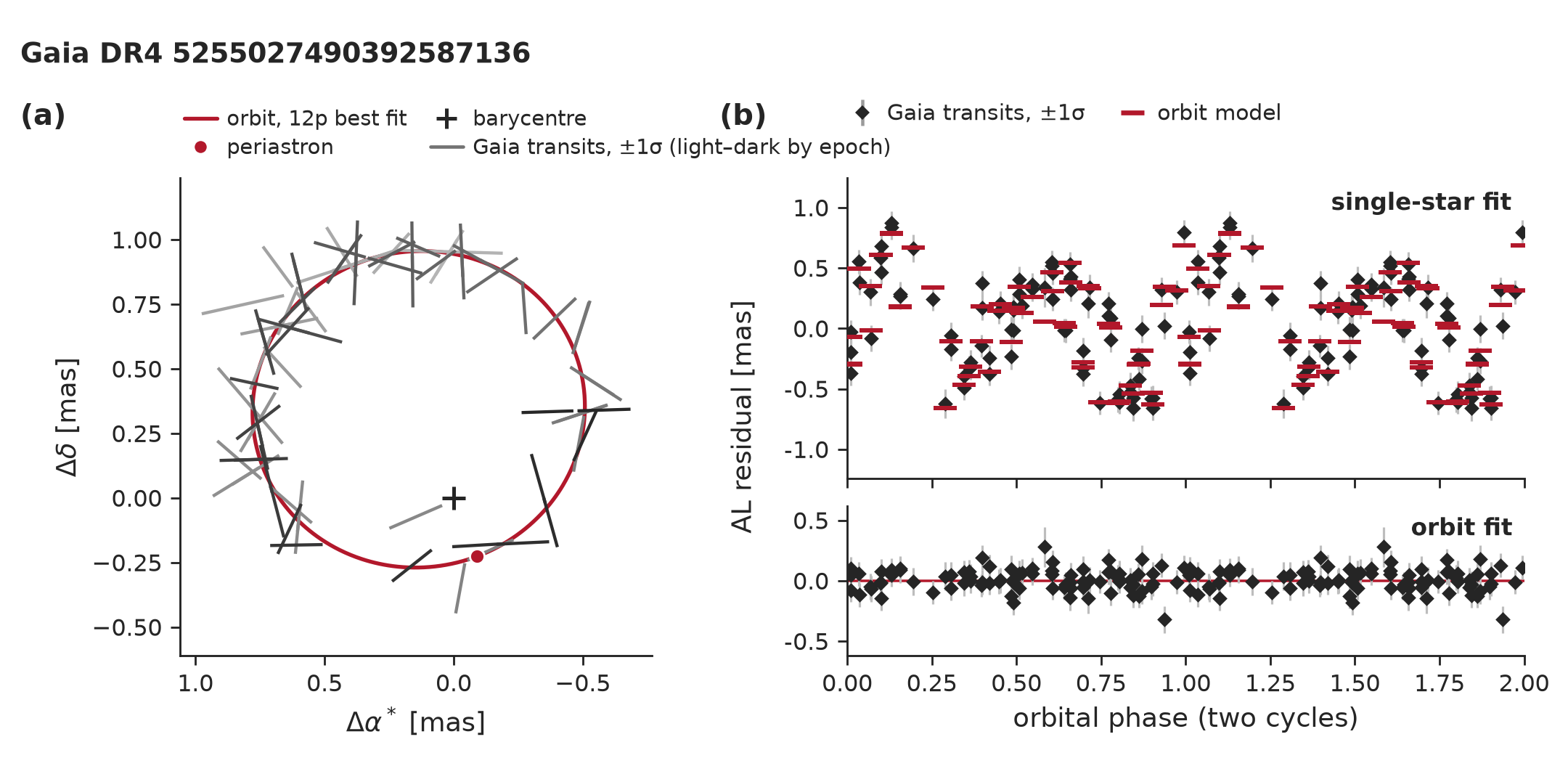}\\[0.3em]
    \includegraphics[width=0.83\textwidth]{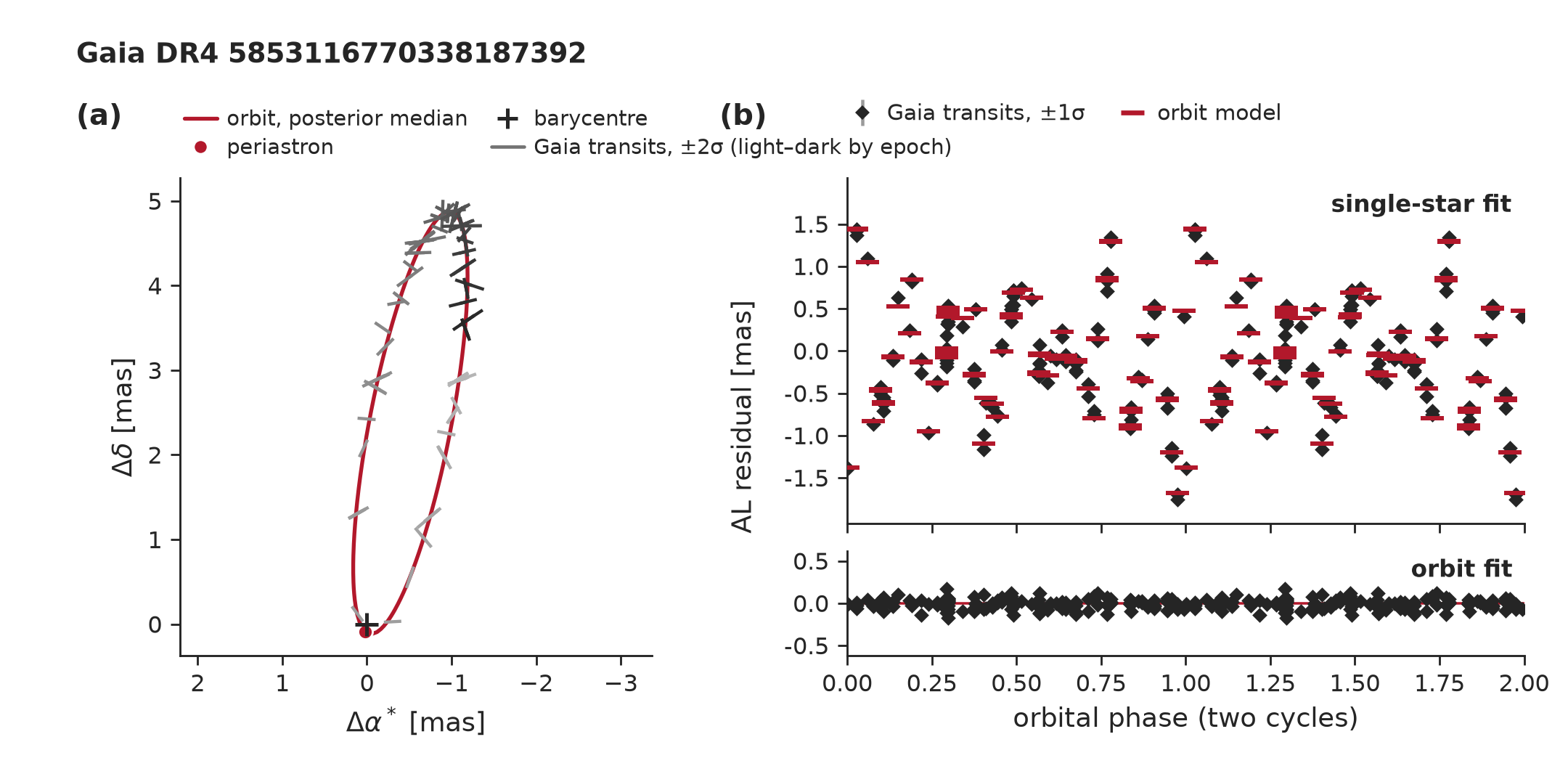}
    \caption{Orbits of 2041, 5255 and 5853 (top to bottom), the three candidates with independent support (Gaia RVS spectra, pulsation timing and Gaia radial velocities). (a) Photocentre orbit on the sky. For 5853 the orbit has the median $P$, $e$ and time of periastron of the joint fit with the radial velocities. Each transit is drawn along its scan direction at the model position plus its along-scan residual. (b) Along-scan residuals against orbital phase (zero at periastron), about the five-parameter single-star solution (top) and the orbit fit (bottom), on the same scale.}
    \label{fig:orbits_1}
\end{figure*}

\begin{figure*}
    \centering
    \includegraphics[width=0.83\textwidth]{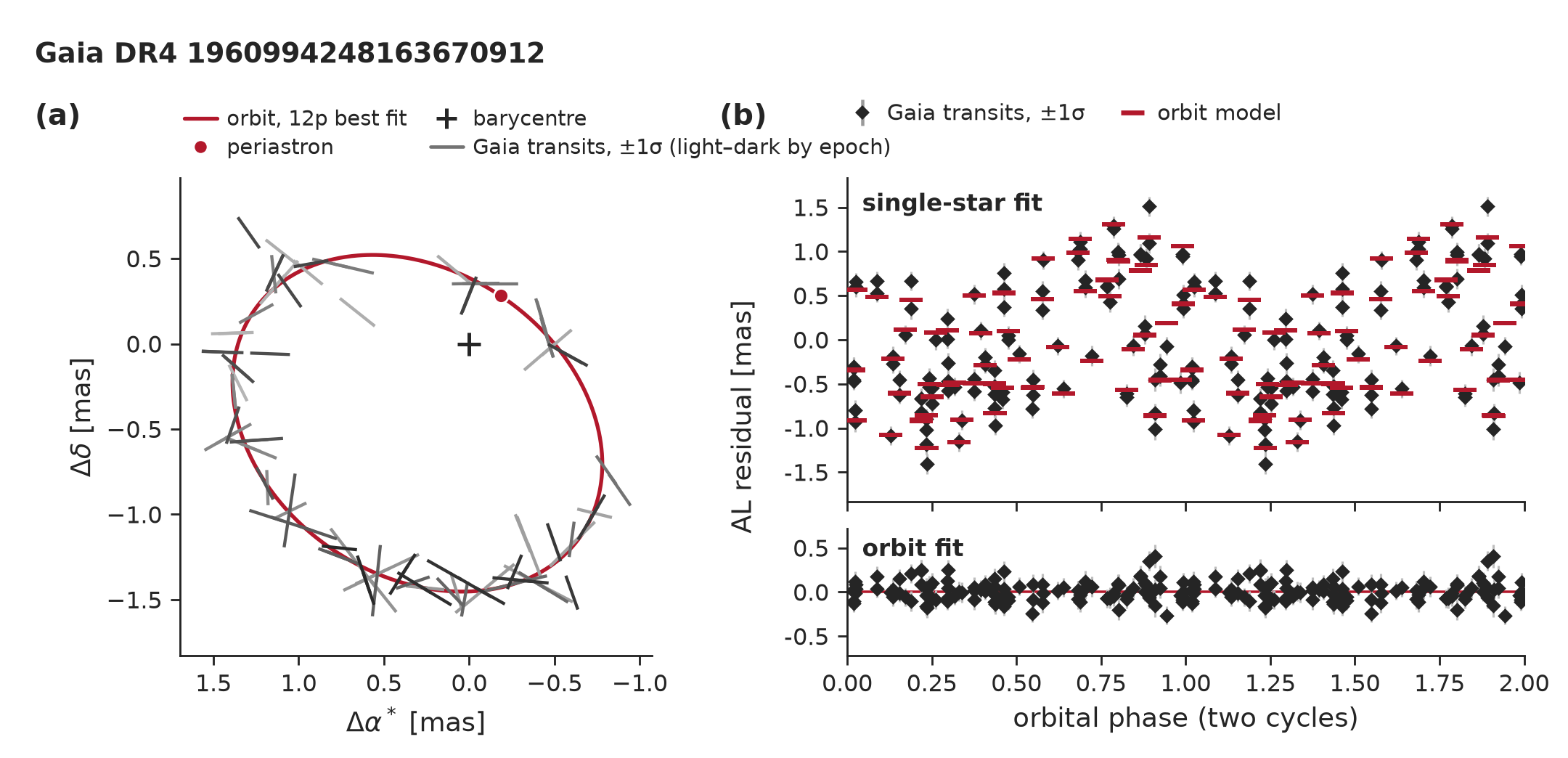}\\[0.3em]
    \includegraphics[width=0.83\textwidth]{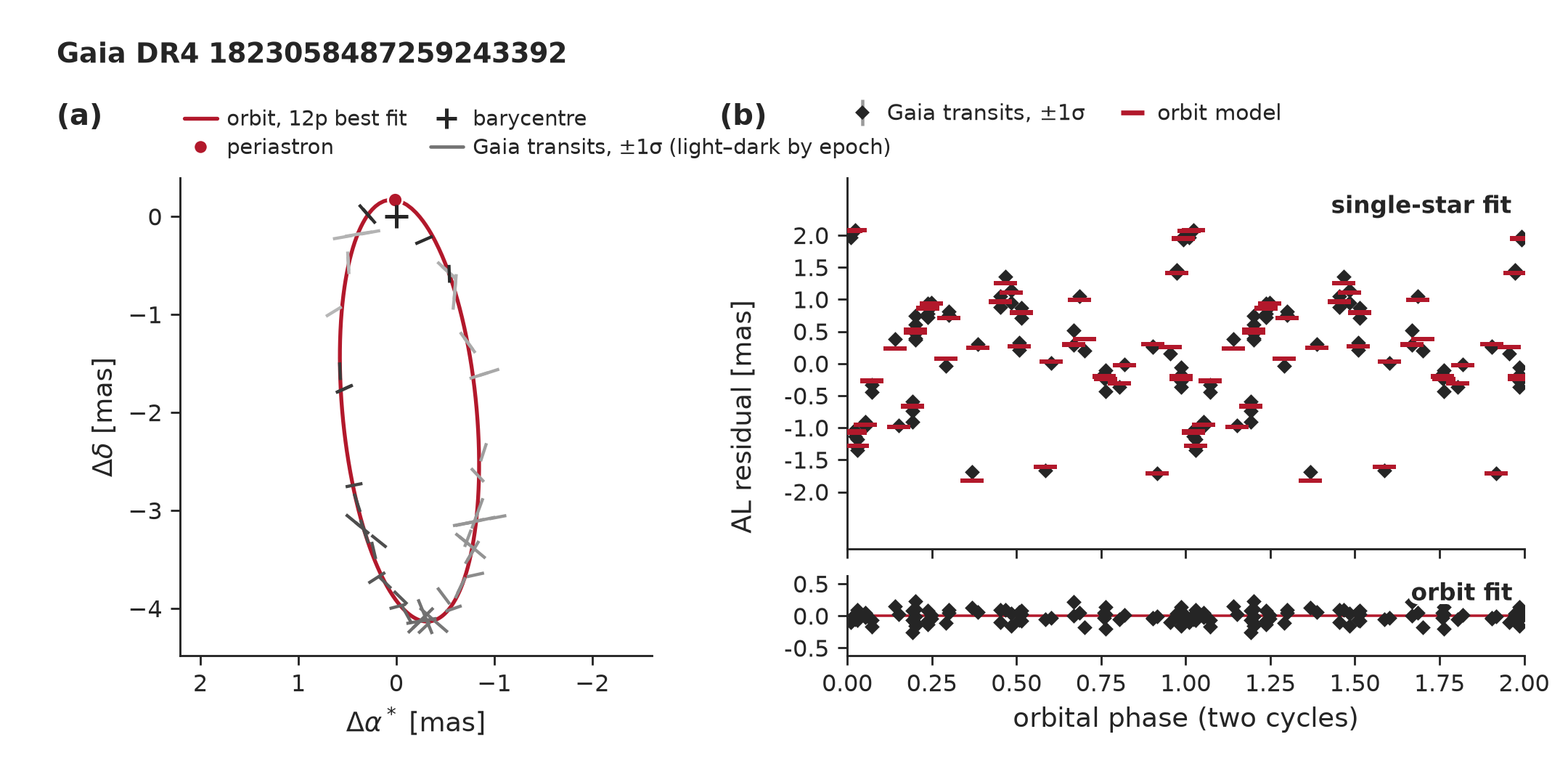}\\[0.3em]
    \includegraphics[width=0.83\textwidth]{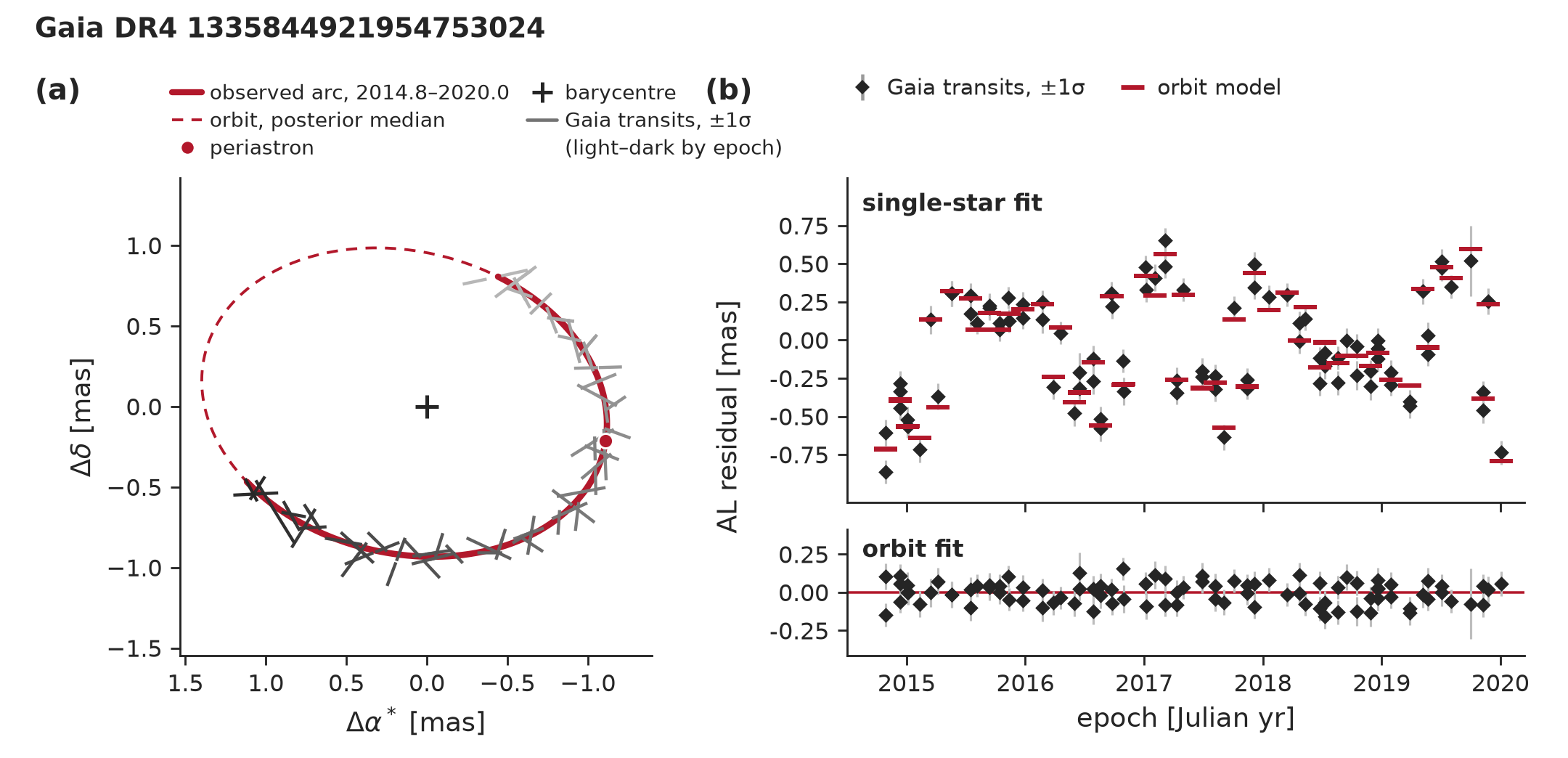}
    \caption{As Fig.~\ref{fig:orbits_1}, for 1960, 1823 and 1335 (top to bottom). The clipped transits of 1960 and 1823 are not shown. For 1335, whose orbit is longer than the data, (a) shows the orbit with the median $P$, $e$ and time of periastron, and (b) plots the residuals against epoch rather than orbital phase.}
    \label{fig:orbits_2}
\end{figure*}

\begin{table*}
    \centering
    \footnotesize
    \setlength{\tabcolsep}{3pt}
    \renewcommand{\arraystretch}{1.15}
    \caption{Astrometric, host-star and orbital parameters of the \Ncand{} black-hole candidates. Values are posterior medians with 16--84 per cent intervals; $f(M)_{99}$ (for a massless host) and $M_{2,99}$ are 99 per cent lower bounds (1st percentiles). $\varpi_\mathrm{cat}$ is the bias-corrected DR4 catalogue parallax; $N_\mathrm{tr}$ is the number of transits used, with the number removed by the $5\sigma$ clip in brackets, and $\varpi_\mathrm{orb}$ the bias-corrected parallax of the orbit fit. $d_\mathrm{XP}$, $T_\mathrm{eff}$, $[\mathrm{Fe/H}]$, $A_G$ (from 3D dust maps at $d_\mathrm{XP}$) and the absolute magnitude $M_G$ are from XPANDA (Section~\ref{sec:xp}), and $M_1$ is from MIST (Appendix~\ref{app:orbits}); $\chi^2_\mathrm{single}\to\chi^2_\mathrm{orb}$ are computed without jitter. $v_\mathrm{r,DR4}$ is the Gaia DR4 mean radial velocity, which includes the orbital motion; $N_\mathrm{RV}/N_\mathrm{RVS}$ is the number of valid DR4 epoch radial velocities against the number of RVS epoch spectra. $T_p$ is the periastron passage nearest J2017.5 (TCB), and $K_{1,\mathrm{pred}}$ is the semi-amplitude predicted from the orbit. For 1960, 1823 and 1335, $(\omega, \Omega)$ is degenerate with $(\omega+180^\circ, \Omega+180^\circ)$; the listed node is fitted for 5853 (joint fit), confirmed for 5255 (pulsation timing) and selected by the RVS spectra for 2041.}
    \label{tab:params}
    \begin{tabular}{lcccccc}
        \hline
        Parameter & 2041 & 5255$^a$ & 5853$^b$ & 1960 & 1823 & 1335$^c$ \\
        \hline
        \noalign{\smallskip}
        \multicolumn{7}{l}{\textit{Astrometry and photometry}} \\
        Gaia DR4 ID & \scriptsize 2041023954339515648 & \scriptsize 5255027490392587136 & \scriptsize 5853116770338187392 & \scriptsize 1960994248163670912 & \scriptsize 1823058487259243392 & \scriptsize 1335844921954753024 \\
        Nickname & Megalosaurus & Ankylosaurus & Oviraptor & Ceratosaurus & Carnotaurus & Titanosaurus \\
        RA (deg) & $285.21233$ & $155.03257$ & $217.33711$ & $329.93599$ & $300.06743$ & $261.20718$ \\
        Dec (deg) & $29.98798$ & $-59.81581$ & $-63.81944$ & $43.56832$ & $19.48485$ & $35.28699$ \\
        $G$ (mag) & $14.90$ & $15.74$ & $14.28$ & $15.89$ & $15.52$ & $15.14$ \\
        $N_\mathrm{tr}$ (clipped) & $109$ ($0$) & $81$ ($0$) & $143$ ($0$) & $102$ ($1$) & $67$ ($1$) & $92$ ($0$) \\
        $\chi^2_\mathrm{single} \to \chi^2_\mathrm{orb}$ & $1\,319 \to 111.8$ & $1\,278 \to 61.3$ & $21\,735 \to 173.2$ & $3\,910 \to 113.3$ & $6\,448 \to 70.8$ & $1\,655 \to 72.9$ \\
        $\varpi_\mathrm{cat}$ (mas) & $0.167\pm0.019$ & $0.079\pm0.030$ & $0.286\pm0.047$ & $0.149\pm0.049$ & $-0.205\pm0.079$ & $0.051\pm0.024$ \\
        $\varpi_\mathrm{orb}$ (mas) & $0.169^{+0.018}_{-0.018}$ & $0.197^{+0.025}_{-0.025}$ & $0.506^{+0.016}_{-0.018}$ & $0.494^{+0.029}_{-0.029}$ & $0.436^{+0.029}_{-0.029}$ & $0.110^{+0.017}_{-0.018}$ \\
        $v_\mathrm{r,DR4}$ (km\,s$^{-1}$) & $-64.3\pm2.9$ & -- & $-20.7\pm1.6$ & $-46.9\pm12.7$ & -- & $-188.0\pm6.2$ \\
        $N_\mathrm{RV}/N_\mathrm{RVS}$ & 4/61 & 0/25 & 21/43 & 0/59 & 0/26 & 0/50 \\
        $d_\mathrm{XP}$ (kpc) & $5.29^{+0.84}_{-0.62}$ & $4.91^{+2.15}_{-1.43}$ & $1.77^{+0.36}_{-0.27}$ & $1.28^{+1.18}_{-0.21}$ & $2.21^{+0.45}_{-0.31}$ & $10.59^{+1.75}_{-2.14}$ \\
        \noalign{\smallskip}
        \hline
        \noalign{\smallskip}
        \multicolumn{7}{l}{\textit{Host star (XPANDA and MIST v1.2)}} \\
        $T_\mathrm{eff}$ (K) & $4\,706^{+104}_{-96}$ & $6\,770^{+197}_{-572}$ & $4\,887^{+120}_{-98}$ & $5\,406^{+141}_{-173}$ & $6\,169^{+122}_{-111}$ & $5\,118^{+162}_{-139}$ \\
        $[\mathrm{Fe/H}]$ (dex) & $-0.57^{+0.13}_{-0.13}$ & $-0.37^{+0.44}_{-0.49}$ & $0.05^{+0.12}_{-0.11}$ & $-0.10^{+0.16}_{-0.18}$ & $-0.04^{+0.12}_{-0.12}$ & $-2.97^{+0.32}_{-0.31}$ \\
        $A_G$ (mag) & $0.45$ & $2.86$ & $1.15$ & $0.57$ & $0.57$ & $0.14$ \\
        $M_G$ (mag) & $0.69^{+0.27}_{-0.32}$ & $-0.66^{+0.74}_{-0.79}$ & $1.66^{+0.36}_{-0.40}$ & $4.71^{+0.38}_{-1.41}$ & $3.30^{+0.33}_{-0.41}$ & $-0.09^{+0.49}_{-0.33}$ \\
        $M_1$ ($\mathrm{M}_\odot$) & $0.99^{+0.24}_{-0.15}$ & $2.65^{+0.37}_{-0.34}$ & $1.55^{+0.30}_{-0.29}$ & $0.97^{+0.08}_{-0.06}$ & $1.23^{+0.11}_{-0.13}$ & $0.788^{+0.057}_{-0.001}$ \\
        \noalign{\smallskip}
        \hline
        \noalign{\smallskip}
        \multicolumn{7}{l}{\textit{Orbit and companion}} \\
        $P$ (d) & $599^{+3}_{-3}$ & $1\,076^{+9}_{-9}$ & $1\,985^{+28}_{-26}$ & $684^{+2}_{-2}$ & $1\,742^{+6}_{-6}$ & $3\,533^{+2\,289}_{-781}$ \\
        $e$ & $0.519^{+0.063}_{-0.067}$ & $0.585^{+0.066}_{-0.065}$ & $0.964^{+0.008}_{-0.011}$ & $0.616^{+0.039}_{-0.039}$ & $0.917^{+0.021}_{-0.025}$ & $0.112^{+0.159}_{-0.080}$ \\
        $a_0$ (mas) & $0.494^{+0.027}_{-0.025}$ & $0.792^{+0.062}_{-0.051}$ & $2.852^{+0.136}_{-0.118}$ & $1.471^{+0.078}_{-0.068}$ & $2.227^{+0.120}_{-0.076}$ & $1.425^{+1.510}_{-0.437}$ \\
        $i$ (deg) & $115.4^{+2.5}_{-2.4}$ & $40.5^{+4.6}_{-5.2}$ & $124.2^{+2.4}_{-2.6}$ & $127.1^{+2.1}_{-2.0}$ & $137.2^{+5.8}_{-4.5}$ & $131.7^{+8.7}_{-7.1}$ \\
        $\omega$ (deg) & $35^{+7}_{-8}$ & $92^{+7}_{-7}$ & $34^{+6}_{-5}$ & $89^{+3}_{-3}$ & $23^{+14}_{-10}$ & $180^{+81}_{-130}$ \\
        $\Omega$ (deg) & $268^{+3}_{-3}$ & $108^{+7}_{-7}$ & $189^{+5}_{-5}$ & $56^{+2}_{-2}$ & $21^{+12}_{-8}$ & $81^{+19}_{-14}$ \\
        $T_p$ (Julian yr) & $2017.465^{+0.029}_{-0.030}$ & $2016.775^{+0.039}_{-0.042}$ & $2015.772^{+0.004}_{-0.005}$ & $2017.195^{+0.011}_{-0.012}$ & $2019.805^{+0.019}_{-0.024}$ & $2016.853^{+3.130}_{-2.035}$ \\
        $f(M)_{99}$ ($\mathrm{M}_\odot$) & $4.37$ & $3.69$ & $4.28$ & $5.19$ & $3.68$ & $5.71$ \\
        $M_2$ ($\mathrm{M}_\odot$) & $11.19^{+4.36}_{-2.83}$ & $11.55^{+3.75}_{-2.56}$ & $8.55^{+1.20}_{-1.01}$ & $9.26^{+1.50}_{-1.13}$ & $7.93^{+1.73}_{-1.24}$ & $26.88^{+57.03}_{-14.21}$ \\
        $M_{2,99}$ ($\mathrm{M}_\odot$) & $5.88$ & $6.67$ & $6.39$ & $6.75$ & $5.42$ & $7.06$ \\
        $K_{1,\mathrm{pred}}$ (km\,s$^{-1}$) & $56.6^{+9.3}_{-7.7}$ & $32.6^{+6.6}_{-5.6}$ & $95.9^{+14.7}_{-12.8}$ & $48.0^{+4.9}_{-4.1}$ & $52.9^{+10.0}_{-6.6}$ & $30.0^{+12.8}_{-7.3}$ \\
        \noalign{\smallskip}
        \hline
    \end{tabular}
    \\[0.5em]
    \begin{minipage}{\textwidth}
        \footnotesize
        $^a$ Flagged in XPANDA ($T_\mathrm{eff}$ above the calibrated range, high SFD reddening; $[\mathrm{Fe/H}]$ uncertain; XPANDA is $\approx 200$\,K too hot at $6\,500$--$7\,750$\,K, Appendix~\ref{app:xp}).
        $^b$ Joint fit to astrometry and 21 valid Gaia DR4 radial velocities ($e<0.99$); $\chi^2_\mathrm{orb}=173.2$ is for the astrometry-only fit at $e<0.99$.
        $^c$ $P$, $a_0$, $\omega$, $T_p$ and $M_2$ are prior-dependent because $P$ exceeds the 5.2-yr transit span (56 per cent true-anomaly coverage); $M_1$ lies against the 12.6-Gyr age limit of the MIST grid; $d_\mathrm{XP}$ is flagged in XPANDA (luminous metal-poor giant beyond the range of the 3D dust map; XP-only distance may be too small).
    \end{minipage}
\end{table*}

\subsection{The four-step search}
\label{sec:search}

We search the 416\,257 stars of the parent sample (Section~\ref{sec:epochs}) in four steps. Fig.~\ref{fig:funnel} gives the number of stars kept after each cut and Fig.~\ref{fig:search2d} shows the cuts.
All our fits use the per-transit along-scan positions without excess noise. Their formal uncertainties are increased in quadrature by a calibration floor $\sigma_\mathrm{cal}(G)$ of 20--52\,$\mu$as, set in bins of $G$ so that 17\,599 stars with $\mathrm{RUWE}<1.15$ and no NSS solution have a mean $\chi^2/\nu=1$.

\textit{Step 1} keeps stars with $\mathrm{RUWE}>1.15$ and no NSS solution in Gaia DR4 (\texttt{non\_single\_star}\,=\,0).

\textit{Step 2} fits each star twice with a Keplerian orbit: once with any photocentre orbit, and once with the photocentre semi-major axis capped so that the mass function does not exceed 1\,M$_\odot$, i.e. an ordinary stellar companion, at a parallax ceiling of the fitted parallax plus 0.05\,mas plus $2\sigma$. The difference $\Delta\chi^2_\mathrm{cap}$ measures how strongly the data prefer a mass function above 1\,$\mathrm{M}_\odot$. We keep the 16\,391 stars with $\Delta\chi^2_\mathrm{cap}\ge50$ (Fig.~\ref{fig:search2d}a).

\textit{Step 3} refits these stars with a 12-parameter orbit (position offsets, parallax, proper motion, four Thiele--Innes constants, $P$, $e\le0.95$ and the orbital phase, with $P$ searched over 0.04--30\,yr and no priors) after a single $5\sigma$ clip of the transits, applied only if it removes at most $\max(3,\lfloor0.05N\rfloor)$ of the $N$ transits. We keep stars whose period avoids the scanning aliases ($0.105$--$0.165$, $0.235$--$0.265$ and $0.95$--$1.05$\,yr); whose fit is good ($\chi^2/\nu<3$) and significant ($\Delta\chi^2\ge100$ against the single-star solution); whose companion mass for a 1\,M$_\odot$ host exceeds 2.5\,M$_\odot$ at 99 per cent confidence, $M_{2,99}$, taken as the smallest $a_0^3/P^2$ within $\Delta\chi^2\le9.21$ of the best fit and the parallax plus $2\sigma$ (Fig.~\ref{fig:search2d}b); whose orbit survives the removal of any one visit with at least half of its $\Delta\chi^2$ and $\Delta\chi^2\ge100$; and whose preference for a mass function above 1\,$\mathrm{M}_\odot$ survives the 12-parameter fit, $\Delta\chi^2_\mathrm{cap,12p}\ge30$. This leaves 639 stars. Of these, 615 have periods shorter than 0.265\,yr or within 0.05\,yr of half a year, where scanning systematics concentrate; the remaining 24 have clean periods (Fig.~\ref{fig:search2d}c).

\textit{Step 4} vets the 24 against the Gaia DR4 variability, astrophysical-parameter, radial-velocity and source tables. It rejects 9 long-period variables in Gaia DR4, 6 orbits at the $e=0.95$ edge of the grid without radial-velocity support, 2 massive OB hosts ($T_\mathrm{eff}>15\,000$\,K and $M_G<0$) and one star whose orbit disappears when the transits aligned with a neighbour within 2\,arcsec are removed. The remaining \Ncand{} are our candidates.

\begin{figure*}
    \centering
    \includegraphics[width=\textwidth]{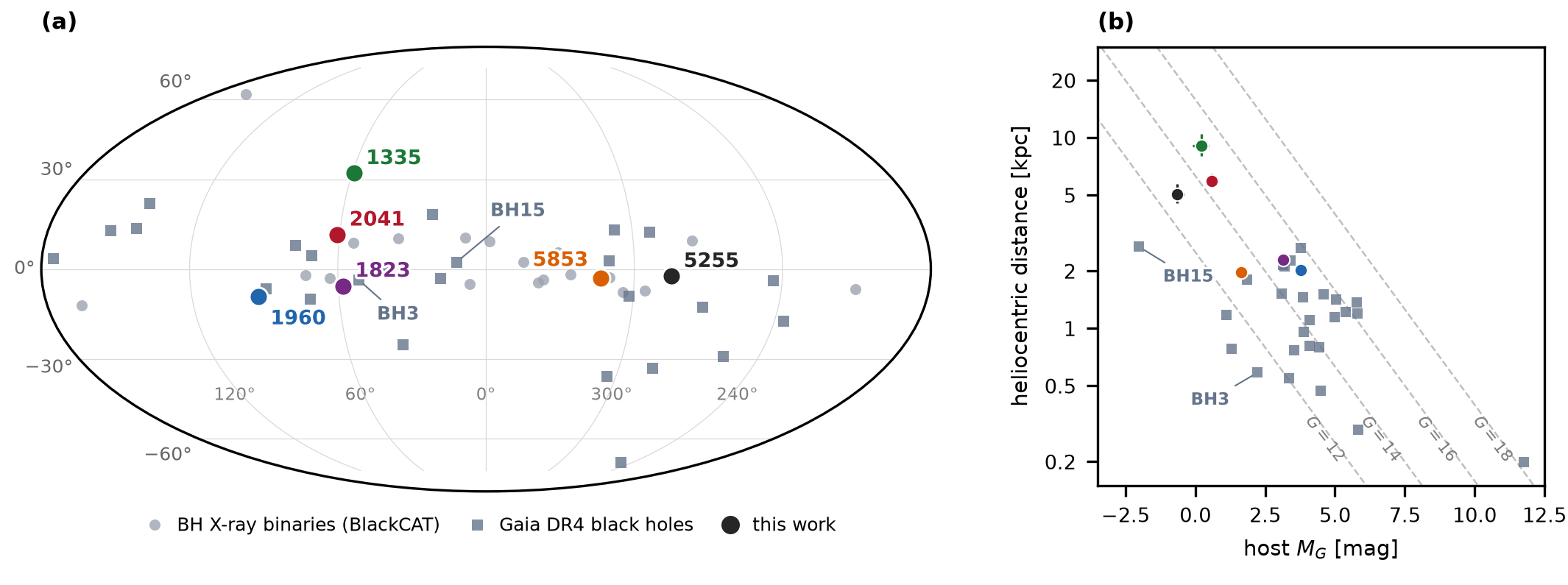}
    \caption{Our \Ncand{} candidates among known black holes. (a) Galactic coordinates (Mollweide projection; $l=0$ at the centre, increasing to the left) of the \Ncand{} candidates (coloured), the 26 Gaia DR4 black holes (squares; \citealt{GaiaBH26}) and the 20 dynamically confirmed black-hole X-ray binaries of BlackCAT (online version; grey circles; \citealt{CorralSantana16}). (b) Heliocentric distance against the absolute magnitude of the host, $M_G=G-5\log_{10}(d/10\,\mathrm{pc})-A_G$, with $A_G$ from XPANDA, for the candidates (orbit-fit parallaxes; 16--84 per cent intervals) and the DR4 black holes ($1/\varpi$, with $\varpi$ corrected for the zero point). Dashed lines: constant apparent magnitude $G=12$, 14, 16 and 18 without extinction; extinction moves a host to the left of the line of its apparent magnitude ($A_G=2.9$ for 5255). The X-ray binaries are not shown in (b): most have no Gaia magnitude of the host.}
    \label{fig:sky}
\end{figure*}

\subsection{Recovery of published black holes, false positives and completeness}
\label{sec:completeness}

Of the 26 published Gaia DR4 black holes \citep{GaiaBH26}, 15 with astrometric orbits enter our search; of the other 11, nine are fainter than $G=16$, BH14 has \texttt{ipd\_gof\_harmonic\_amplitude}\,=\,0.87, and BH4 ($\mathrm{RUWE}=1.04$) fails Step~1. Since the published black holes are in the NSS tables, we apply Step~1 to their RUWE alone: all 15 pass Steps~1 and~2 and 14 pass Step~3; BH26 fails the goodness-of-fit cut because six of its 48 transits exceed $5\sigma$, above the one-pass clipping limit of three transits (Section~\ref{sec:search}). BH1 ($P=0.51$\,yr) and BH17 (21.6\,d) fall within the excluded period ranges, leaving 12 recovered systems (Fig.~\ref{fig:funnel}).

We also apply the orbit fit of Section~\ref{sec:orbits} to the Gaia DR4 epoch astrometry of the published black holes, without their radial velocities. We exclude BH4, whose 1.88-d orbit has a photocentre semi-major axis of $\approx0.07$\,mas and is constrained by the radial velocities. Fig.~\ref{fig:published_bh} (Appendix~\ref{app:benchmarks}) compares the resulting $M_2$, computed with the published $M_1$, against the published values. For the 18 black holes with astrometric DR4 solutions, the masses agree within $1\sigma$ in every case (median difference $+0.11\sigma$); our 68 per cent intervals are wider by a median factor of 1.12, and no published mass lies below our 99 per cent lower bound. The remaining seven have joint astrometric and spectroscopic solutions, in which $M_2$ follows from the radial-velocity semi-amplitude and the astrometric inclination. Four agree within $1\sigma$, but our masses are systematically higher (median $+0.88\sigma$), and the published masses of BH12 and BH17 lie slightly below our 99 per cent lower bounds (by 0.3 and 0.2\,$\mathrm{M}_\odot$). In both cases our astrometric mass function agrees with Gaia DR4's (to 0.3 and 2 per cent); the small difference lies between Gaia's radial-velocity and astrometric values. The largest discrepancy is for BH15, whose period ($2\,621$\,d) exceeds the DR4 baseline: astrometry alone yields $M_2=108\,[28,1\,100]\,\mathrm{M}_\odot$, compared with the published $37.4\pm1.7\,\mathrm{M}_\odot$.

We estimate the false-positive rate from 117\,500 noise trials: 100\,000 real stars with $\mathrm{RUWE}>1.15$ whose single-star residuals are scrambled across transits, 10\,000 real astrometrically well-behaved stars ($\mathrm{RUWE}<1.15$, tested through Steps~2 and~3), 5\,000 Gaussian-noise realisations on the scan patterns of our candidates, and 2\,500 realisations with an added 5--15$\sigma$ single-transit outlier. None passes Step~3, yielding a 95 per cent Poisson upper limit of $2.5\times10^{-5}$ per star ($3.0\times10^{-5}$ for the scrambled $\mathrm{RUWE}>1.15$ sample, or fewer than 13 noise false positives across the 416\,257 stars searched).

To characterise the search completeness, we inject 1\,000 synthetic dark companions into the epoch astrometry of real astrometrically well-behaved stars ($\mathrm{RUWE}<1.15$), weighted to match the magnitude distribution of the sample: $M_2$ uniform over 5--15\,$\mathrm{M}_\odot$, $P$ log-uniform over 0.3--12\,yr, $e$ uniform over 0--0.92, distance uniform over 1--10\,kpc, $M_1=1\,\mathrm{M}_\odot$ and isotropic orientations. The recovery fraction is 78.9 per cent after Step~1, 40.4 per cent after Step~2, 33.3 per cent after Step~3 and 32.2 per cent after the clean-period cut (Fig.~\ref{fig:funnel}). Completeness peaks at 44--49 per cent for $P=1$--5.5\,yr, compared with 20 per cent at 0.3--1\,yr (where most of the excluded period ranges lie) and 13 per cent at 8--12\,yr; it declines from 69 per cent at 1--3\,kpc to 7 per cent at 7.5--10\,kpc, and is 18 per cent at $e>0.8$.

\section{The \texorpdfstring{\MakeUppercase{\Ncand}}{\Ncand} candidates}
\label{sec:candidates}

The search of Section~\ref{sec:search} yields \Ncand{} black-hole candidates. For each of the candidates, any allowed orbital solution would make the companion, if it were a star, much brighter and hotter than the observed Gaia source (Section~\ref{sec:luminous_test}). We refer to each by the first four digits of its Gaia DR4 source ID (Table~\ref{tab:params}). Gaia DR4 gives mean radial velocities for four hosts and valid epoch radial velocities for two, 2041 and 5853 (Table~\ref{tab:params}), which we use in Sections~\ref{sec:fu2041} and~\ref{sec:fu5853}.

\begin{figure}
    \centering
    \includegraphics[width=\columnwidth]{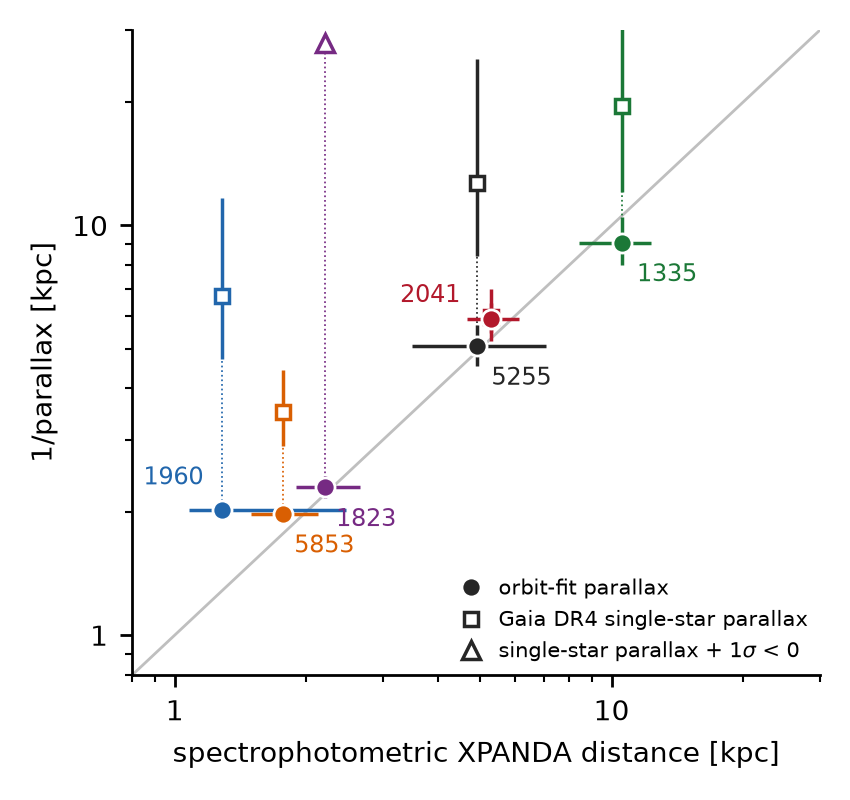}
    \caption{Distances to the six hosts. Horizontal axis: XPANDA distance, which uses no parallax. Vertical axis: inverse parallax from our orbit fits (filled circles, 16th--84th percentiles) and from the Gaia DR4 single-star solution (open squares; bias-corrected, errors $\times1.3$; the triangle marks a parallax that is negative by more than $1\sigma$). Dotted lines join the two values for each host; for 2041 they coincide. Grey line: equal distances.}
    \label{fig:distances}
\end{figure}

\begin{figure*}
    \centering
    \includegraphics[width=\textwidth]{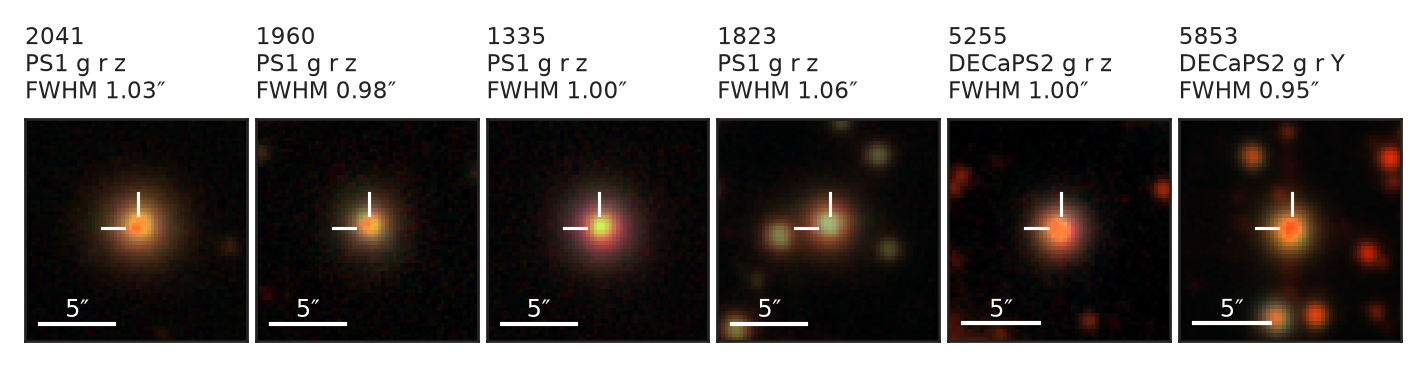}
    \caption{Colour images of the \Ncand{} hosts, $15\times15$\,arcsec, north up and east left; ticks mark the Gaia DR4 position. The title of each panel gives the survey, the bands mapped to blue, green and red, and the best single-band seeing on the star.}
    \label{fig:cutouts}
\end{figure*}

\subsection{Binary orbits}
\label{sec:orbits}

We fit the Gaia DR4 along-scan (AL) transits of each candidate with a Keplerian orbit, sampled with \textsc{nautilus} \citep{Lange23}.
To the formal transit uncertainties (Section~\ref{sec:epochs}) we add a free jitter in quadrature, instead of the fixed calibration floor $\sigma_\mathrm{cal}(G)$ used in the search (Section~\ref{sec:search}).

A single $5\sigma$ clip about the best-fitting orbit removes one transit each of 1960 and 1823 (at 2018.39 and 2018.94, respectively, both outliers in $G$) and none of the other four. The sampled parameters are the period (log-normal prior of \citealt{Raghavan10}, truncated to $0.05<P<50$\,yr), the eccentricity ($e\le0.95$), the orbital phase, the jitter and the prior width of the Thiele--Innes constants.
The five astrometric parameters and the four Thiele--Innes constants enter linearly; they are marginalised analytically and drawn from their conditional Gaussian posterior.
The astrometric orbit of 5853 lies at the eccentricity limit, so for it we adopt $e<0.99$ and fit the 143 transits jointly with the 21 valid Gaia DR4 radial velocities, with a radial-velocity jitter and a broad outlier component.
The astrometry alone gives a consistent orbit, $e=0.962\,[0.927,0.981]$ and $M_2=8.4\,[6.8,12.8]\,\mathrm{M}_\odot$.
The radial velocities fix the ascending node and narrow the eccentricity posterior (Fig.~\ref{fig:rv}b).
Parallaxes are corrected for the parallax bias given in the DR4 catalogue, with an additional 10\,$\mu$as zero-point uncertainty.
Table~\ref{tab:params} lists the parameters and Appendix~\ref{app:orbits} shows their posteriors.

Figs~\ref{fig:orbits_1} and \ref{fig:orbits_2} show the orbits and the AL residuals.
The orbit reduces $\chi^2$ from $1\,278$--$21\,735$ (single star) to 61--173 for 67--143 retained transits, $\chi^2/\nu=0.9$--1.3 without jitter.
For five of the \Ncand{} hosts, the catalogue parallax differs from the orbit parallax by 2.1--7.7$\sigma$ (for 1823, $-0.205\pm0.079$\,mas against $0.436\,[0.407,0.466]$\,mas).
The orbit parallaxes agree with the XP-only distances (Section~\ref{sec:hosts}).

For a massless host the mass function, $(a_0/\varpi)^3/P^2=M_2^3/(M_1+M_2)^2$, gives $M_2>3.7$--5.7\,$\mathrm{M}_\odot$ at 99 per cent, above the maximum neutron-star mass. With $M_1$ from the MIST v1.2 models \citep{Choi16,Dotter16} that match the XPANDA temperature and metallicity of the host and its luminosity at the orbit parallax, $M_2>5.4\,\mathrm{M}_\odot$ at 99 per cent for all \Ncand{} candidates.

We test the two least constrained astrometry-only orbits (1823 and 1335) and the most eccentric orbit (5853).
\begin{itemize}
\item \textit{1823} ($e=0.92$). The orbit is constrained mainly by the transits near periastron. Without the 17 transits within $0.05P$ of periastron, or the 24 within $0.10P$, $P$ and $e$ are poorly constrained ($P\approx4\,200$ and $7\,600$\,d) and the 99 per cent bound on $M_2$ falls to 3.6 and 2.4\,$\mathrm{M}_\odot$. A neighbour at 3.44\,arcsec (flux ratio 0.18) lies outside the Gaia window but may bias transits in which it lies nearly along the scan direction. Away from periastron, transits with the neighbour within 1.06\,arcsec across scan (half the window width) have residuals consistent with the others ($\chi^2$ per transit 1.16 and 1.14; Kolmogorov--Smirnov $p=0.91$). Removing the transits with the neighbour within 1.06--2.0\,arcsec across scan (21--26 of 67; Fig.~\ref{fig:robust_1823}) gives $P=2\,085$--$2\,167$\,d and $M_2=8.8$--10.3\,$\mathrm{M}_\odot$, with a 99 per cent bound of 3.6--3.7\,$\mathrm{M}_\odot$.
\item \textit{1335} ($P=9.7\,[7.5,15.9]$\,yr). The period exceeds the 5.2-yr span of the transits, which cover $56\,[45,67]$ per cent of the orbit in true anomaly, so the mass depends on the period prior (Fig.~\ref{fig:robust_1335}). A log-uniform prior gives $M_2=25$ instead of 27\,$\mathrm{M}_\odot$; truncating the prior at 20, 15 or 10\,yr gives 24, 22 and 18\,$\mathrm{M}_\odot$. The 99 per cent lower bound is 6.1--6.9\,$\mathrm{M}_\odot$ under these priors and 7.1\,$\mathrm{M}_\odot$ under the default.
\item \textit{5853} ($e=0.96$). With the radial velocities included, $M_2$ is stable: removing the two outlying radial velocities gives $8.2\,[7.3,9.2]\,\mathrm{M}_\odot$, removing the 14 transits within 120\,d of periastron $8.0\,[6.8,9.4]\,\mathrm{M}_\odot$, and removing the 39 transits with a neighbour within 1.0\,arcsec across scan $9.2\,[7.9,10.8]\,\mathrm{M}_\odot$. The 99 per cent lower bound exceeds 5.5\,$\mathrm{M}_\odot$ in each case.
\end{itemize}

\subsection{Why the Gaia DR4 pipeline missed them}
\label{sec:missed}

None of the \Ncand{} candidates appears in the Gaia DR4 non-single-star (NSS) tables.
Four (1960, 1823, 5255 and 1335) fail the DR4 astrometric-binary input-list criteria \citep[Appendix~A]{Arenou26}, because their uncorrected single-star parallaxes lie below 0.1\,mas at $G<16.5$.
2041 and 5853 enter the pipeline but fail its publication quality cuts \citep[Appendix~B]{Arenou26}: 2041 falls below the \texttt{Orbital} parallax-significance threshold before zero-point correction, while for 5853 our reproduction of the pipeline's prior-free orbit fit converges at $e=0.9885$, inflating $\sigma_{a_0}$ and failing the $a_0/\sigma_{a_0}$ cut (see Appendix~\ref{app:missed} for details).

\section{A closer look at the candidates}
\label{sec:followup}

Fig.~\ref{fig:sky} shows where the candidates lie, together with the Gaia DR4 black holes and the black-hole X-ray binaries. The 26 DR4 black holes are within 2.7\,kpc of the Sun. The astrometric sample is limited by flux, so distance increases with host luminosity (Fig.~\ref{fig:sky}b), and the most distant systems have giant or other luminous hosts. 5255, 2041 and 1335 have $M_G=-0.6$ to $0.6$ and lie at 5--9\,kpc, beyond all DR4 black holes and at the distances of the black-hole X-ray binaries.

\subsection{Host stars}
\label{sec:hosts}

Fig.~\ref{fig:distances} compares three distances to each host: the XPANDA distance, which uses no parallax, and the inverse of the orbit-fit parallax and of the Gaia DR4 single-star parallax.
The XPANDA and orbit distances agree within their combined 16--84 per cent intervals (offsets $-0.24$, $-0.07$, $-0.24$, $-0.99$, $-0.08$ and $+0.33$\,mag for 2041, 5255, 5853, 1960, 1823 and 1335; the 1960 offset is within a broad, skewed interval).
The single-star parallaxes of all hosts except 2041 are smaller than the orbit parallaxes, by 2.1--7.7$\sigma$ (Section~\ref{sec:orbits}); the single-star solution does not model the orbital motion.
This comparison is a strong test of the orbit fits. The XPANDA distance uses no astrometry, only the shape of the XP spectrum and the reddening. For five hosts the single-star and orbit parallaxes differ by 2.1--7.7$\sigma$, so the XP distances must side with one of them, and in every case they side with the orbit fit. A wrong orbit model would leave the parallax biased, as ignoring the orbit does in the single-star solution. The agreement does not test every orbital element, but it shows that the orbit fits capture the motion of the photocentre well enough to recover its parallax. It also confirms the host luminosities that enter $M_1$, and hence $M_2$, with a measurement that shares none of the systematics of the orbit fits.

Note that two hosts carry XPANDA catalogue warnings. 5255 is hotter than the labels calibrate ($T_\mathrm{eff}>6300$\,K) and lies behind $E(B-V)\approx1.1$, so its XP [Fe/H] is poorly constrained ($-0.37\,[-0.85,0.07]$). 1335 is a luminous metal-poor giant ($[\mathrm{Fe/H}]=-2.97$), a class whose XP distances XPANDA flags as possibly too small; its XP distance is nonetheless consistent with the orbit parallax.

For each host we compare $M_1$ from the MIST models (Appendix~\ref{app:orbits}) with the mass implied by the XP surface gravity, $M=gR^2/G$, with $R$ from the luminosity at the orbit distance (bolometric correction of \citealt{Andrae18}) and the XP $T_\mathrm{eff}$. For fixed $a_0/\varpi$ and $P$, $\mathrm{d}M_2/\mathrm{d}M_1=2M_2/(3M_1+M_2)\approx1.2$--1.8, so the uncertainty in $M_1$ changes $M_2$ much less than the orbit does.

Fig.~\ref{fig:cutouts} shows the best available optical images of the hosts: Pan-STARRS1 \citep{Chambers16,Flewelling20} for the four northern stars and DECaPS2 \citep{Saydjari23} for 5255 and 5853, with seeing of 0.95--1.06\,arcsec on the star. Each host is a single point source. The nearest visible neighbour of 1823 is about 3\,arcsec away and resolved; 5853 lies in a crowded low-latitude field. No \textit{HST} or \textit{JWST} image exists within 30\,arcsec of any host.

These images are only a quick look, to check that nothing unusual lies next to the hosts. Nothing does: each host is a single point source, and even 5255 and 5853, close to the Galactic plane, have no other source within 2\,arcsec. Gaia itself can probe the surroundings of a source at a resolution comparable to that of \textit{HST}: the along-scan pixels of its astrometric field are 59\,mas wide. The Gaia source environment analysis reconstructs two-dimensional images from the one-dimensional transits \citep{Harrison11} and searches them for companions missed by the on-board detection \citep{Harrison23,Harrison26}. We instead fit the one-dimensional window samples of all transits of each host directly, once with a single source and once with two, and measure our sensitivity by injecting artificial companions into the same windows. We find no second source around any host. A companion brighter than $\Delta G\approx4$ at 100\,mas, or $\Delta G\approx5$ at 200--450\,mas, would have been detected in 90 per cent of the trials. Gaia DR4 lists neighbours within 3.5\,arcsec for only two hosts, 1823 (Section~\ref{sec:orbits}) and 5853 ($G=20.4$ at 2.4\,arcsec), and none of them enters the astrometric windows. The black-hole binaries themselves, a few mas across, remain unresolved.

\begin{figure*}
    \centering
    \includegraphics[width=\textwidth]{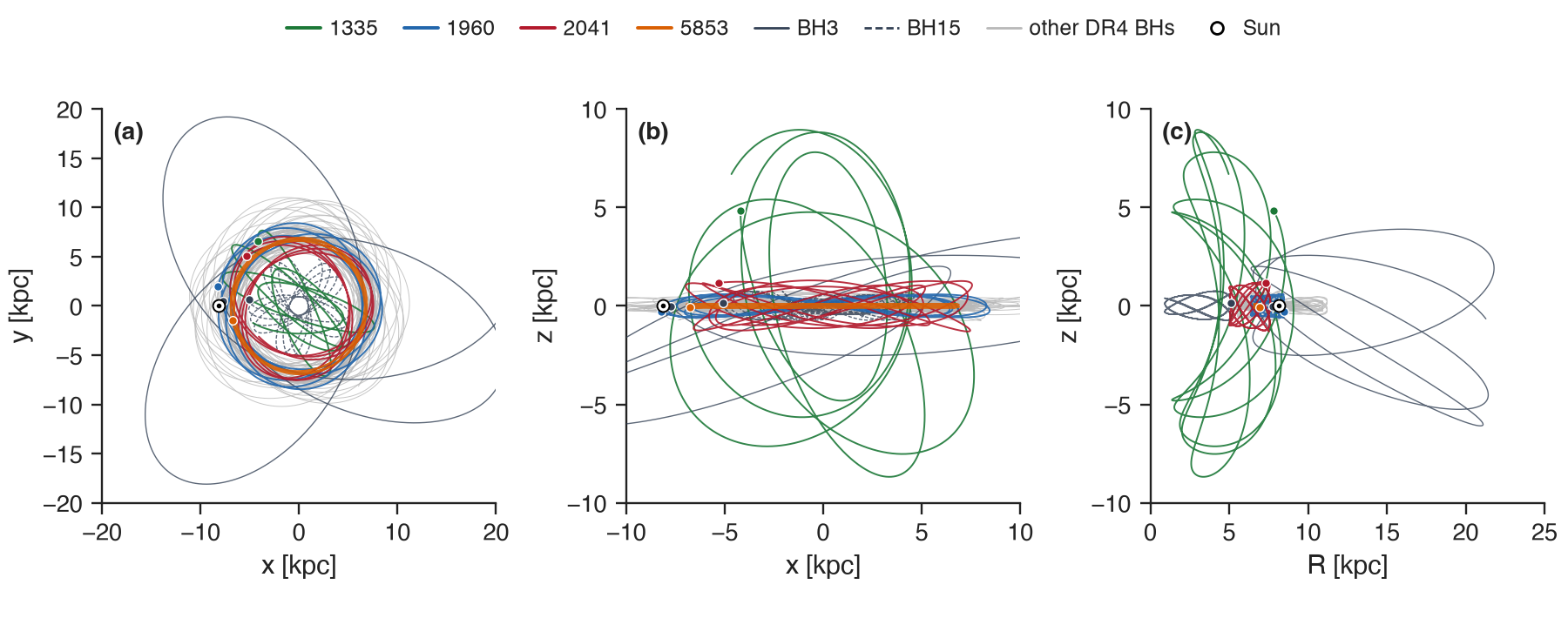}
    \caption{Galactic orbits over 1\,Gyr in the \citet{McMillan17} potential, from the central phase-space coordinates: (a) $x$--$y$, (b) $x$--$z$ and (c) $R$--$z$, with the Galactic Centre at the origin. Coloured: the four candidates with radial velocities; dark grey: BH3 (solid) and BH15 (dashed); light grey: the other 12 Gaia DR4 black holes with radial velocities. Dots mark the present positions; $\odot$: the Sun.}
    \label{fig:galorbits}
\end{figure*}

\subsection{X-ray, radio and gamma-ray counterparts}
\label{sec:multiwave}

We searched 16 catalogues for counterparts of the \Ncand{} hosts. In X-rays we used 2RXS \citep{Boller16}, eRASS1 \citep{Merloni24},
4XMM-DR13 \citep{Webb20}, CSC~2.1 \citep{Evans24CSC}, 2SXPS \citep{Evans20SXPS} and the XMM-Newton slew survey \citep{Saxton08}.
In the radio we used NVSS \citep{Condon98}, FIRST \citep{Helfand15}, the VLASS epoch-1 quick-look catalogue \citep{Gordon21},
WENSS \citep{Rengelink97}, TGSS ADR1 \citep{Intema17}, LoTSS-DR2 \citep{Shimwell22}, SUMSS \citep{Mauch03}, RACS-low \citep{Hale21}
and RACS-mid \citep{Duchesne24}. In gamma rays we used 4FGL-DR4 \citep{Ballet23}. The search radii were 10--60\,arcsec,
several times the positional errors of each catalogue, and 1\,deg for 4FGL.
None of the \Ncand{} hosts has a counterpart. The nearest radio source is 28.6\,arcsec from 2041 (RACS-mid), well beyond its
positional uncertainty. No host lies inside a 4FGL 95 per cent error ellipse; the nearest source is 31\,arcmin away.
2RXS covers all \Ncand{} hosts. eRASS1 covers 5255 and 5853, which lie in the western Galactic hemisphere; NVSS and VLASS cover the
four northern hosts; and SUMSS and RACS cover the two southern ones. No XMM-Newton or Chandra observation has been pointed within
15\,arcmin of any host. The non-detections are as expected for black
holes accreting at a low rate from the wind of a detached companion, and they limit any emission to below the flux limits of these surveys.

\subsection{Galactic orbits}
\label{sec:galorbits}
We integrate the Galactic orbits of the four candidates with radial velocities and of the 14 DR4 black holes that have one, in the \citet{McMillan17} potential with \textsc{agama} \citep{Vasiliev19}, taking $R_0=8.122$\,kpc \citep{Gravity18}, $z_\odot=20.8$\,pc \citep{Bennett19} and $\mathbf{v}_\odot=(12.9,245.6,7.78)$\,km\,s$^{-1}$ \citep{Drimmel18}. Uncertainties come from Monte Carlo draws of the phase-space coordinates. For the candidates we use the parallax and proper motion of the orbit fit (Section~\ref{sec:orbits}), from which the orbital motion is removed (the single-star proper motions of Gaia DR4 differ from these by up to 0.6\,mas\,yr$^{-1}$, for 1335 and 5853), and the DR4 mean radial velocity, whose uncertainty we inflate by $K_1/\sqrt{2}$ because the orbital motion is not removed; for 2041 and 5853 we use instead the systemic velocities from the RVS spectra, $\gamma=-47.2\,[-50.4,-43.4]$\,km\,s$^{-1}$ (Section~\ref{sec:fu2041}), and from the joint fit of the astrometry and radial velocities, $\gamma=-20.8\,[-22.4,-19.3]$\,km\,s$^{-1}$ (Section~\ref{sec:fu5853}). For the DR4 black holes we use the DR4 astrometry and the systemic velocity of the orbital solution where it is given (BH2, BH3, BH4, BH12, BH15 and BH26), and otherwise the mean radial velocity, inflated by $K_1/\sqrt{2}$ for an edge-on orbit. 1823, 5255 and 12 DR4 black holes have no radial velocity. Fig.~\ref{fig:galorbits} shows the orbits, and Table~\ref{tab:galorbits} lists the phase-space coordinates and orbital properties of the candidates, from the DR4 single-star astrometry and from ours. The two differ most for 1335 and 1960, whose DR4 parallaxes have $\varpi/\sigma_\varpi=2.1$ and 3.1: with the DR4 astrometry 1335 would lie at 19\,kpc and reach 18\,kpc above the plane.

1960 and 5853 are on thin-disc orbits: $e=0.15\,[0.06,0.29]$ and $0.03\,[0.02,0.04]$, maximum heights $z_\mathrm{max}=0.6$ and $0.1$\,kpc. 2041 is on a nearly circular orbit ($e=0.20\,[0.17,0.23]$) that reaches $z_\mathrm{max}=1.3\,[1.2,1.4]$\,kpc, a thick-disc height, consistent with its $[\mathrm{Fe/H}]=-0.57$. Twelve of the 14 DR4 black holes are on similar disc orbits ($e\leq0.36$, $z_\mathrm{max}\leq0.8$\,kpc). The exceptions are the two metal-poor systems BH3 and BH15, and among our candidates 1335, the only one on a halo orbit, which rises to 9\,kpc above the plane; we discuss these three in Section~\ref{sec:fu1335}.

\begin{table*}
    \centering
    \footnotesize
    \setlength{\tabcolsep}{3pt}
    \renewcommand{\arraystretch}{1.2}
    \caption{Phase-space coordinates and Galactic orbits of the four candidates with radial velocities, from the Gaia DR4 single-star astrometry (DR4) and from our orbit fits (ours). DR4: catalogue parallax corrected for the zero point, catalogue proper motions and mean radial velocity. Ours: parallax (including the 10\,$\mu$as zero-point uncertainty) and proper motion of the orbit fit, from which the orbital motion is removed, and the mean radial velocity with its uncertainty inflated by $K_1/\sqrt{2}$ (for 2041 and 5853, the systemic velocity). Medians and 16--84 per cent intervals of 2\,000 Monte Carlo draws in the \citet{McMillan17} potential; actions are computed with the St\"ackel fudge \citep{Vasiliev19}, and the inclination is that of the angular momentum to the Galactic $z$ axis. The last row gives the fraction of draws with a positive parallax and a bound orbit, over which the orbital quantities are computed.}
    \label{tab:galorbits}
    \begin{tabular}{lcccccccc}
    \hline
     & \multicolumn{2}{c}{2041} & \multicolumn{2}{c}{1960} & \multicolumn{2}{c}{5853} & \multicolumn{2}{c}{1335} \\
     & DR4 & ours & DR4 & ours & DR4 & ours & DR4 & ours \\
    \hline
$\varpi$ [mas] & $0.167^{+0.019}_{-0.019}$ & $0.170^{+0.017}_{-0.017}$ & $0.149^{+0.050}_{-0.048}$ & $0.494^{+0.029}_{-0.028}$ & $0.285^{+0.047}_{-0.047}$ & $0.506^{+0.017}_{-0.018}$ & $0.052^{+0.024}_{-0.025}$ & $0.110^{+0.018}_{-0.019}$ \\
$d$ [kpc] & $6.0^{+0.8}_{-0.6}$ & $5.9^{+0.7}_{-0.5}$ & $6.7^{+3.1}_{-1.7}$ & $2.0^{+0.1}_{-0.1}$ & $3.5^{+0.7}_{-0.5}$ & $2.0^{+0.1}_{-0.1}$ & $18.9^{+16.2}_{-5.8}$ & $9.1^{+1.8}_{-1.3}$ \\
$\mu_{\alpha*}$ [mas\,yr$^{-1}$] & $-3.45^{+0.01}_{-0.01}$ & $-3.44^{+0.01}_{-0.01}$ & $0.26^{+0.02}_{-0.02}$ & $0.29^{+0.01}_{-0.01}$ & $-5.10^{+0.02}_{-0.02}$ & $-4.99^{+0.01}_{-0.01}$ & $0.95^{+0.01}_{-0.01}$ & $0.51^{+0.19}_{-0.42}$ \\
$\mu_\delta$ [mas\,yr$^{-1}$] & $-5.78^{+0.01}_{-0.01}$ & $-5.79^{+0.01}_{-0.01}$ & $-5.52^{+0.03}_{-0.03}$ & $-5.45^{+0.01}_{-0.01}$ & $-2.90^{+0.02}_{-0.02}$ & $-3.46^{+0.03}_{-0.03}$ & $-1.97^{+0.01}_{-0.01}$ & $-1.68^{+0.26}_{-0.12}$ \\
$v_\mathrm{los}$ [km\,s$^{-1}$] & $-64.3^{+2.9}_{-2.9}$ & $-47.3^{+3.4}_{-3.2}$ & $-46.5^{+12.6}_{-13.2}$ & $-46.2^{+35.7}_{-36.9}$ & $-20.7^{+1.7}_{-1.7}$ & $-20.8^{+1.5}_{-1.6}$ & $-187.9^{+6.1}_{-6.6}$ & $-188.2^{+22.6}_{-21.9}$ \\
\hline
$E$ [$10^5$\,km$^2$\,s$^{-2}$] & $-1.72^{+0.04}_{-0.03}$ & $-1.69^{+0.03}_{-0.02}$ & $-1.36^{+0.24}_{-0.12}$ & $-1.61^{+0.08}_{-0.06}$ & $-1.76^{+0.03}_{-0.03}$ & $-1.67^{+0.01}_{-0.01}$ & $-1.20^{+0.42}_{-0.22}$ & $-1.62^{+0.07}_{-0.05}$ \\
$L_z$ [kpc\,km\,s$^{-1}$] & $1254^{+122}_{-75}$ & $1361^{+102}_{-67}$ & $2321^{+706}_{-321}$ & $1694^{+282}_{-297}$ & $1295^{+75}_{-82}$ & $1568^{+18}_{-17}$ & $1185^{+1947}_{-543}$ & $365^{+160}_{-152}$ \\
$J_R$ [kpc\,km\,s$^{-1}$] & $71^{+11}_{-13}$ & $42^{+9}_{-9}$ & $36^{+322}_{-27}$ & $29^{+68}_{-25}$ & $10^{+5}_{-4}$ & $0.79^{+0.45}_{-0.34}$ & $62^{+967}_{-21}$ & $130^{+68}_{-31}$ \\
$J_z$ [kpc\,km\,s$^{-1}$] & $38^{+9}_{-6}$ & $39^{+7}_{-6}$ & $309^{+463}_{-167}$ & $9.6^{+3.8}_{-3.0}$ & $1.4^{+0.8}_{-0.5}$ & $0.42^{+0.05}_{-0.05}$ & $2396^{+1965}_{-796}$ & $999^{+277}_{-238}$ \\
inclination [deg] & $11^{+1}_{-1}$ & $11^{+1}_{-1}$ & $30^{+8}_{-6}$ & $8^{+1}_{-1}$ & $2^{+1}_{-1}$ & $1^{+0}_{-0}$ & $71^{+2}_{-5}$ & $75^{+6}_{-6}$ \\
$e$ & $0.27^{+0.03}_{-0.03}$ & $0.20^{+0.02}_{-0.03}$ & $0.14^{+0.21}_{-0.06}$ & $0.15^{+0.14}_{-0.09}$ & $0.10^{+0.03}_{-0.02}$ & $0.03^{+0.01}_{-0.01}$ & $0.19^{+0.22}_{-0.05}$ & $0.38^{+0.10}_{-0.07}$ \\
$r_\mathrm{peri}$ [kpc] & $4.4^{+0.6}_{-0.4}$ & $5.1^{+0.5}_{-0.4}$ & $10.3^{+2.2}_{-1.5}$ & $6.4^{+1.8}_{-1.8}$ & $5.1^{+0.4}_{-0.4}$ & $6.6^{+0.1}_{-0.1}$ & $14.3^{+9.8}_{-5.7}$ & $4.2^{+1.2}_{-1.0}$ \\
$r_\mathrm{apo}$ [kpc] & $7.7^{+0.4}_{-0.2}$ & $7.6^{+0.3}_{-0.2}$ & $13.6^{+12.5}_{-3.3}$ & $8.5^{+0.4}_{-0.0}$ & $6.3^{+0.2}_{-0.2}$ & $6.9^{+0.0}_{-0.0}$ & $19.0^{+38.7}_{-6.8}$ & $9.5^{+1.2}_{-0.7}$ \\
$z_\mathrm{max}$ [kpc] & $1.3^{+0.2}_{-0.2}$ & $1.3^{+0.2}_{-0.1}$ & $5.9^{+9.5}_{-2.7}$ & $0.61^{+0.16}_{-0.12}$ & $0.18^{+0.05}_{-0.03}$ & $0.10^{+0.01}_{-0.01}$ & $17.9^{+34.5}_{-6.2}$ & $9.0^{+1.3}_{-0.9}$ \\
\hline
valid draws & 100\% & 100\% & 98\% & 100\% & 100\% & 100\% & 88\% & 100\% \\
    \hline
    \end{tabular}
\end{table*}

\subsection{2041 (Megalosaurus)}
\label{sec:fu2041}
\paragraph*{Host mass.} The host is a red giant ($T_\mathrm{eff}=4706$\,K, $\log g=2.49$, $[\mathrm{Fe/H}]=-0.57$) with $L\approx52\,\mathrm{L}_\odot$ and $R\approx10.8\,\mathrm{R}_\odot$ at the orbit distance. MIST gives $M_1=0.99\,[0.84,1.23]\,\mathrm{M}_\odot$; the XP gravity gives $1.3\,[0.8,2.0]\,\mathrm{M}_\odot$. Over the MIST interval $M_2$ changes by $-0.24/{+0.38}\,\mathrm{M}_\odot$, against $8.4$--$15.6\,\mathrm{M}_\odot$ from the orbit.

\begin{figure*}
    \centering
    \includegraphics[width=0.49\textwidth]{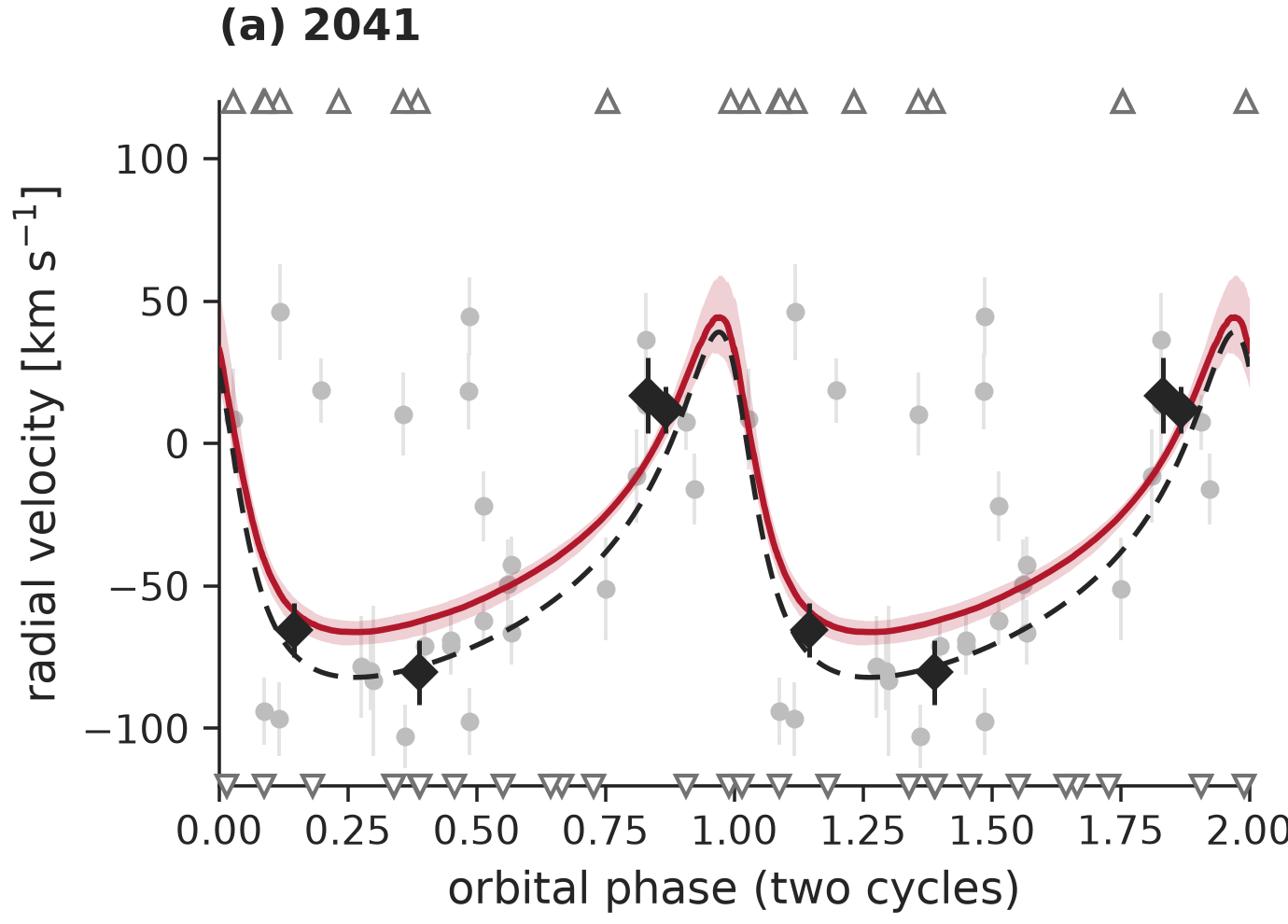}\hfill
    \includegraphics[width=0.49\textwidth]{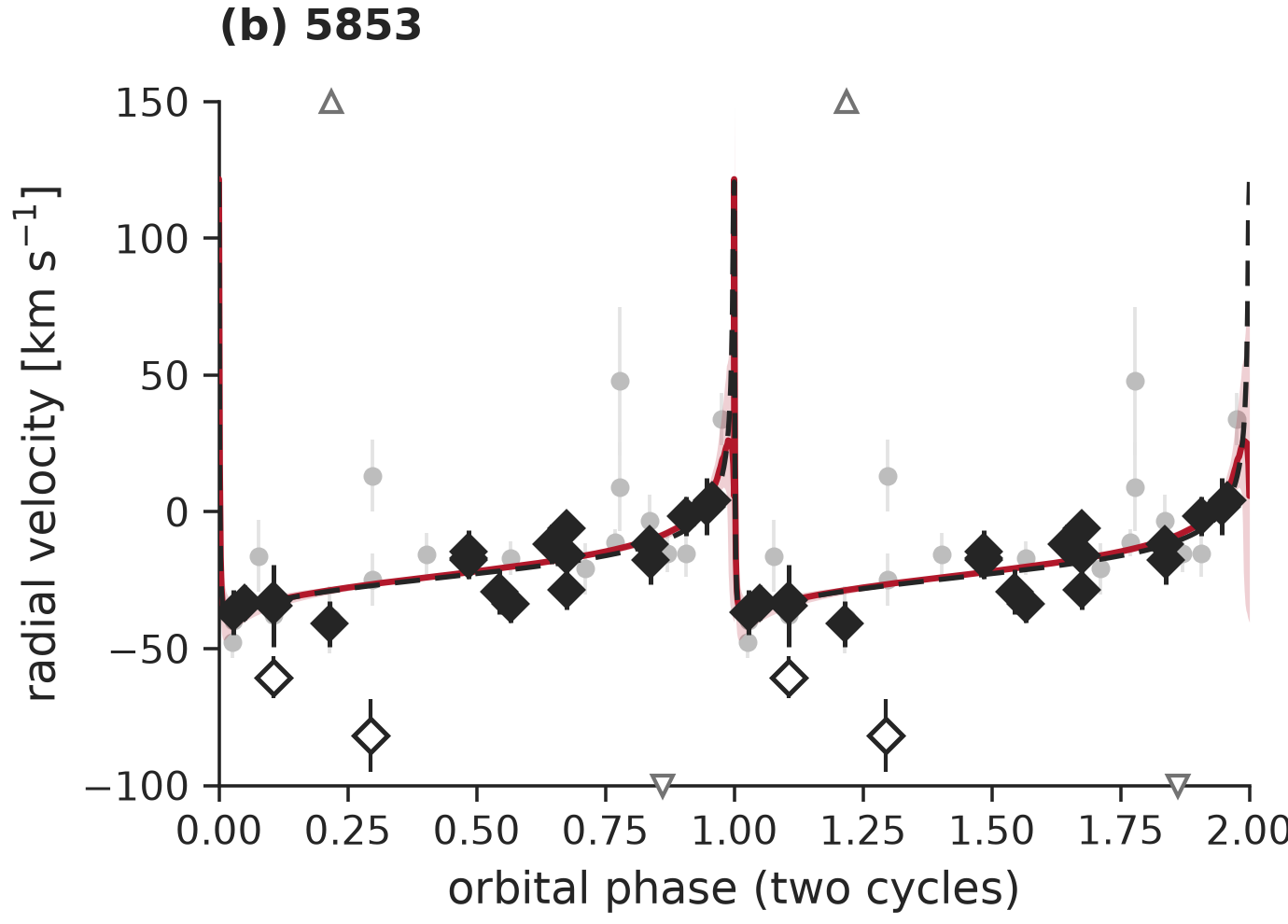}
    \caption{Gaia DR4 radial velocities of (a) 2041 and (b) 5853 against orbital phase from periastron, over two cycles. Black filled diamonds: valid radial velocities; open diamonds: the two single-transit outliers of 5853, not used for the systemic velocity; grey circles: velocities flagged as invalid in Gaia DR4; open triangles: flagged velocities above ($\triangle$) or below ($\triangledown$) the plotted range, drawn at its edge. Error bars are $1\sigma$. Red solid line and band: median and 68 per cent interval of the velocity curve from the orbit posterior, (a) the astrometric fit and (b) the joint fit to astrometry and radial velocities, with the systemic velocity fitted to the filled diamonds for each draw. Black dashed line: the fit to all RVS epoch spectra with a Ca\,\textsc{ii} template, (a) $K_1=60.6$ and $\gamma=-47.2$\,km\,s$^{-1}$ for 61 spectra and (b) $K_1=87$ and $\gamma=-20$\,km\,s$^{-1}$ for 43 spectra, on the median orbit.}
    \label{fig:rv}
\end{figure*}

\paragraph*{Gaia radial velocities.} Gaia DR4 gives radial velocities for 56 of the 61 RVS transits of the host but flags 52 of them as invalid; these span $-990$ to $+920$\,km\,s$^{-1}$ (median absolute deviation 105\,km\,s$^{-1}$; Fig.~\ref{fig:rv}a, grey and triangles) and we do not use them. The four valid velocities follow the curve predicted by the astrometric orbit, with the systemic velocity as the only free parameter: $\chi^2=6.4\,[4.2,9.9]$ for three degrees of freedom, against 72 for a constant velocity and $216\,[196,243]$ for the opposite sign of the curve (the same sky orbit with $\omega$ and $\Omega$ rotated by 180\,deg). Fitted on their own they give $K_1=74\,[63,87]$\,km\,s$^{-1}$, within $1.3\sigma$ of the astrometric prediction.

\paragraph*{Gaia RVS spectra.} Gaia DR4 provides 61 RVS epoch spectra of the host \citep{GaiaDR4}, each with S/N\,$\approx1$ per pixel. Fitting all spectra with a Ca\,\textsc{ii} template whose velocity follows the shape of the astrometric orbit gives $K_1=60.6\,[51.8,73.2]$\,km\,s$^{-1}$, against $56.6\,[48.8,65.9]$\,km\,s$^{-1}$ predicted by the astrometry (Table~\ref{tab:params}), and a systemic velocity $\gamma=-47.2\,[-50.4,-43.4]$\,km\,s$^{-1}$ (dashed curve in Fig.~\ref{fig:rv}a); it selects one sign of the velocity curve over the other by $\Delta\ln Z=37$. In the co-added spectrum (Appendix~\ref{app:rvs2041}) the Ca\,\textsc{ii} triplet has $\mathrm{EW}(8542)+\mathrm{EW}(8662)=4.5\,[3.6,5.3]$\,\AA. The calibration of \citet{Starkenburg10} in terms of $M_V$ then gives $[\mathrm{Fe/H}]=-0.9\,[-1.3,-0.5]$ for $0.6<M_V<1.2$ (the value changes by less than 0.1\,dex over this range), consistent with the XPANDA value. The star lies partly outside the calibrated range ($M_V<0.8$, $[\mathrm{Fe/H}]\leq-0.5$), so this is a consistency check, not an abundance measurement. A companion of $\approx10\,\mathrm{M}_\odot$ moves by only $K_1M_1/M_2\approx6$\,km\,s$^{-1}$, so its own lines would appear at the systemic velocity; the co-add shows none, in particular no Paschen absorption from a hot star.

\begin{figure*}
    \centering
    \includegraphics[width=\textwidth]{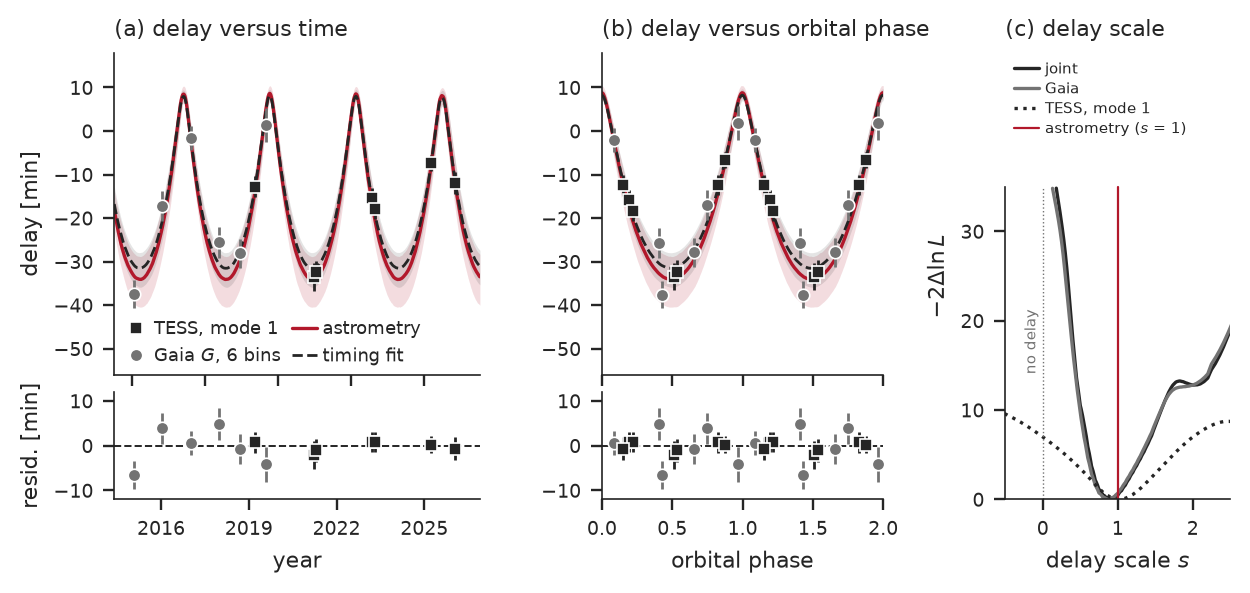}
    \caption{Pulsation light-travel delay of 5255.
    (a) Delay against time and (b) against orbital phase (two cycles), with residuals below. Red: the delay predicted by the astrometric orbit (median and 68 per cent band over the posterior). Black dashed: the timing fit, $s$ times the prediction (median and 68 per cent band). Squares: TESS sectors, pulsation mode~1, relative to the fitted quadratic pulsation ephemeris; circles: Gaia $G$ epochs in six bins. Points are residuals from the fit for the reference orbit, added to the median fit curve.
    (c) $-2\Delta\ln L$ against the delay scale $s$, averaged over the orbit posterior, for Gaia and TESS together, Gaia alone and TESS alone; $s=1$ is the astrometric prediction and $s=0$ no delay (the joint curve reaches 45 at $s=0$).}
    \label{fig:ltt5255}
\end{figure*}

\subsection{5255 (Ankylosaurus)}
\label{sec:fu5255}
\paragraph*{Host mass.} The XPANDA temperature, 6770\,K, lies outside the calibrated range of the labels (Section~\ref{sec:hosts}). At this temperature and $A_G=2.86$ the luminosity at the orbit distance, $L\approx132\,\mathrm{L}_\odot$, implies $R\approx8.4\,\mathrm{R}_\odot$, and with the XP $\log g=3.89$ a mass of $20\,\mathrm{M}_\odot$: the XP labels of this star are not consistent with each other. MIST gives $M_1=2.65\,[2.30,3.02]\,\mathrm{M}_\odot$, and a hotter solution ($T_\mathrm{eff}=8700$\,K, $A_G=2.25$, solar metallicity) gives $2.69\,\mathrm{M}_\odot$, because $M_1$ is set mainly by the luminosity. The two pulsation modes (frequency ratio 0.978) are not a radial pair, and no further mode is detected in TESS or Gaia above a signal-to-noise ratio of 4, so the pulsations do not yet constrain the mean density. Over the MIST interval $M_2$ changes by $\pm0.4\,\mathrm{M}_\odot$, against $9.0$--$15.3\,\mathrm{M}_\odot$ from the orbit.

\paragraph*{Pulsation timing.}
The host of 5255 is a $\delta$~Scuti pulsator (Appendix~\ref{app:timing}), so its pulsations act as a clock: as the star moves along its orbit, the light-travel time to us changes and the pulsations arrive early or late \citep{Murphy14}.
The astrometric orbit predicts a delay that varies by about 40\,min peak to peak over the 1076-d period.
We fix the shape of the delay curve from each astrometric posterior draw and fit one scale, $s$, to the pulsations ($s=1$: the predicted delay; $s=0$: no delay), modelling the unbinned Gaia $G$ epochs and the TESS sector phases directly \citep[cf.][]{Hey20}, with a quadratic pulsation ephemeris for TESS.

The delay is detected and matches the astrometric orbit (Fig.~\ref{fig:ltt5255}).
A model without delay is worse by $2\Delta\ln L=69$ for the reference orbit (45 after averaging over the orbit posterior), and random wandering of the pulsation phase reproduces the improvement with probability $p\le0.008$.
The fit gives $s=0.92\,[0.78,1.10]$; Gaia alone gives $0.90\,[0.76,1.08]$ and TESS alone $1.02\,[0.74,1.33]$.
Orbits with random orientation fit the timing as well in 3 per cent of cases.
The width of $s$ comes from the astrometric orbit, mainly its inclination and parallax: for a given orbit the timing fixes $s$ to $\pm0.07$.

The timing measures the orbit of the star itself, without the parallax: $a_1\sin i=2.42\,[2.19,2.68]$\,au and a mass function $(a_1\sin i)^3/P^2=1.63\,[1.21,2.22]\,\mathrm{M}_\odot$.
With $M_1=2.65\,\mathrm{M}_\odot$, this requires $M_2>3.0\,\mathrm{M}_\odot$ (97.5 per cent) even for an edge-on orbit, and gives $M_2=9.8\,[7.6,13.2]\,\mathrm{M}_\odot$ with the astrometric inclination.
A luminous companion would shrink the photocentre orbit relative to the orbit of the star and give $s>1$; the measured $s$ limits the companion to less than 17 per cent of the $G$-band light (95 per cent).

\subsection{5853 (Oviraptor)}
\label{sec:fu5853}
\paragraph*{Host mass.} The host is a giant ($T_\mathrm{eff}=4887$\,K, $\log g=3.11$, solar metallicity) with $L\approx18\,\mathrm{L}_\odot$ and $R\approx6.0\,\mathrm{R}_\odot$. MIST gives $M_1=1.55\,[1.26,1.86]\,\mathrm{M}_\odot$; the XP gravity gives $1.7\,[1.1,2.8]\,\mathrm{M}_\odot$. The radial velocities constrain the orbit, not $M_1$. Over the MIST interval $M_2$ changes by $\pm0.4\,\mathrm{M}_\odot$, against $7.5$--$9.8\,\mathrm{M}_\odot$ from the orbit.

\paragraph*{Gaia radial velocities and RVS spectra.} Gaia DR4 gives 21 valid radial velocities of the host and flags 20 more as invalid (Fig.~\ref{fig:rv}b). Two valid velocities, at 2016.35 and 2017.37, lie more than $3.5\sigma$ from the median orbit; we treat them as single-transit outliers. The other 19 test the astrometry-only orbit ($e<0.99$) with the systemic velocity as the only free parameter: $\chi^2=23.5\,[18.9,42.6]$ for 18 degrees of freedom, against 60 for a constant velocity and $193\,[148,330]$ for the opposite sign of the curve; orbits with a random time and argument of periastron match them with $p=0.003$ (10\,000 trials). The semi-amplitude agrees between the astrometry, $K_1=92\,[67,153]$\,km\,s$^{-1}$, the 43 RVS epoch spectra fitted with a Ca\,\textsc{ii} template, $87\,[65,105]$\,km\,s$^{-1}$ (dashed curve in Fig.~\ref{fig:rv}b), and the 19 non-outlying velocities, $86\,[69,103]$\,km\,s$^{-1}$. The spectra alone select the same sign of the curve in every orbit draw. The joint fit of Section~\ref{sec:orbits} (red band in Fig.~\ref{fig:rv}b) uses these velocities to fix the ascending node and narrow the eccentricity posterior.

\subsection{1960 (Ceratosaurus)}
\label{sec:fu1960}
\paragraph*{Host mass.} The host is a G-type star ($T_\mathrm{eff}=5406$\,K, $\log g=4.18$, $[\mathrm{Fe/H}]=-0.10$) with $L\approx2.4\,\mathrm{L}_\odot$ and $R\approx1.8\,\mathrm{R}_\odot$ at the orbit distance of 2.0\,kpc; its XP-only distance is 1.0\,mag shorter, within a broad interval (Section~\ref{sec:hosts}). MIST gives $M_1=0.97\,[0.91,1.05]\,\mathrm{M}_\odot$; the XP gravity gives $1.7\,[0.6,2.8]\,\mathrm{M}_\odot$. Over the MIST interval $M_2$ changes by $\pm0.1\,\mathrm{M}_\odot$.

\begin{figure*}
    \centering
    \includegraphics[width=\textwidth]{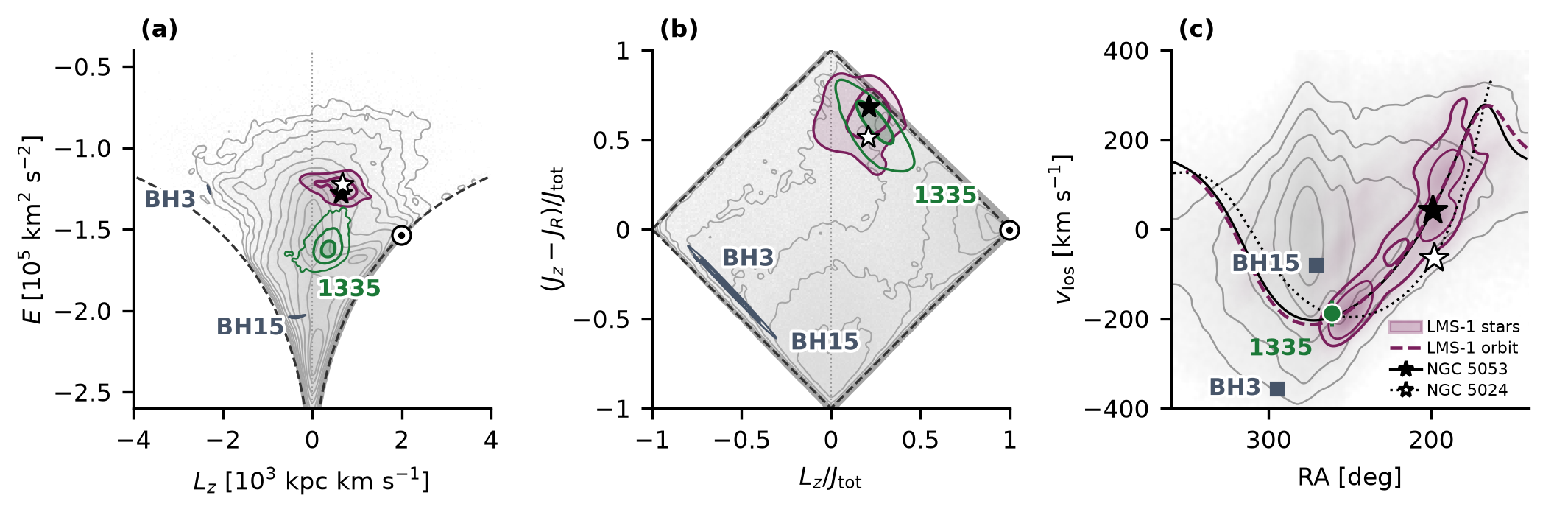}
    \caption{1335, BH3 and BH15 against the metal-poor halo and LMS-1: (a) $E$ against $L_z$, (b) the action diamond \citep{Vasiliev19b,Myeong19}, $(J_z-J_R)/J_\mathrm{tot}$ against $L_z/J_\mathrm{tot}$ with $J_\mathrm{tot}=J_R+J_z+|L_z|$, and (c) line-of-sight velocity against right ascension. Grey: density and contours of $488\,431$ XPANDA giants ($\log g<3.5$, $[\mathrm{Fe/H}]<-1$) with Gaia DR4 radial velocities. Coloured contours enclose 39, 86 and 99 per cent of the Monte Carlo draws of each star (1, 2 and $3\sigma$ in two dimensions; only the first two for 1335 in (b)). In (c), the error bar of 1335 is $\pm K_1$, the predicted semi-amplitude, and squares mark BH3 and BH15. Purple: LMS-1, contours enclosing 50 and 90 per cent (30 and 60 per cent in (c), over a faint density map) of its 95 blue-horizontal-branch and RR Lyrae members \citep{Yuan20}, with their distances and radial velocities and Gaia DR3 proper motions \citep{GaiaDR3}, taken from the compilation of Monty et al. (in preparation; Zenodo record 22312829). Stars: NGC~5053 (filled) and NGC~5024 (open), with distances, radial velocities and proper motions from \citet{BaumgardtHilker18}, \citet{BaumgardtVasiliev21} and \citet{VasilievBaumgardt21}. Purple dashed line: an orbit fitted to the positions, distances, radial velocities and proper motions of these members in the \citet{McMillan17} potential; over $180<\alpha<300$\,deg its line-of-sight velocity differs by at most 17\,km\,s$^{-1}$ from the orbit of \citet{Malhan21}. Black solid and dotted lines: orbits of NGC~5053 and NGC~5024. Grey dashed lines: circular orbits in (a) and the boundary of the diamond in (b); $\odot$: the Sun.}
    \label{fig:iom}
\end{figure*}

\subsection{1823 (Carnotaurus)}
\label{sec:fu1823}
\paragraph*{Host mass.} The host is an F-type star near the main-sequence turn-off ($T_\mathrm{eff}=6169$\,K, $\log g=3.95$, solar metallicity) with $L\approx4.0\,\mathrm{L}_\odot$ and $R\approx1.8\,\mathrm{R}_\odot$. MIST gives $M_1=1.23\,[1.10,1.34]\,\mathrm{M}_\odot$; the XP gravity gives $1.0\,[0.75,1.4]\,\mathrm{M}_\odot$. Over the MIST interval $M_2$ changes by $\pm0.2\,\mathrm{M}_\odot$.

\subsection{1335 (Titanosaurus)}
\label{sec:fu1335}
\paragraph*{Host mass.} The host is a metal-poor giant ($T_\mathrm{eff}=5118$\,K, $\log g=2.02$, $[\mathrm{Fe/H}]=-2.97$) with $L\approx66\,\mathrm{L}_\odot$ and $R\approx10\,\mathrm{R}_\odot$. MIST gives $M_1=0.79\,[0.79,0.84]\,\mathrm{M}_\odot$, the giant-branch mass of the oldest isochrones of the grid (12.6\,Gyr) at this metallicity, so the narrow interval reflects the age limit rather than the data; the 10 per cent of orbit draws with no isochrone match take the $M_1$ of a random matched draw. The XP gravity gives $0.4\,[0.2,1.0]\,\mathrm{M}_\odot$. $M_2$ changes by $0.1\,\mathrm{M}_\odot$ over the MIST interval and is limited by the period instead (Section~\ref{sec:orbits}).

\paragraph*{Orbit in the Galaxy.} The hosts of 1335, BH3 and BH15 are the three most metal-poor among our candidates and the DR4 black holes (Fig.~\ref{fig:pop_hosts}), and the only three on halo orbits; all the others orbit in the disc (Section~\ref{sec:galorbits}). Fig.~\ref{fig:iom} places them in integrals-of-motion space. We compute the energy $E$, the angular momentum $L_z$ (positive for prograde orbits) and $L_\perp=(L_x^2+L_y^2)^{1/2}$, and the actions $J_R$, $J_z$ (St\"ackel approximation in \textsc{agama}) for the Monte Carlo draws of Section~\ref{sec:galorbits}.

BH3 is on a retrograde orbit ($L_z=-2\,310$\,kpc\,km\,s$^{-1}$, $e=0.53$, pericentre 6.7\,kpc, apocentre 22\,kpc), in the debris of the disrupted star cluster ED-2 \citep{Balbinot24}. BH15 is on an eccentric, mildly retrograde orbit confined to the inner Galaxy ($L_z=-330$\,kpc\,km\,s$^{-1}$, $e=0.70$, apocentre 5.2\,kpc, $|z|<0.8$\,kpc; \citealt{Wagg26} find $e=0.87$ in a different potential). 1335 is on a prograde, nearly polar orbit of moderate eccentricity: $L_z=365\,[213,525]$\,kpc\,km\,s$^{-1}$, inclination $75\,[69,81]$\,deg, $e=0.38\,[0.31,0.48]$, pericentre $4.2$\,kpc, apocentre $9.5$\,kpc and $|z|<9.0$\,kpc, with $J_R=130$ and $J_z=1\,000$\,kpc\,km\,s$^{-1}$. It is thus far from the radial orbits ($e\gtrsim0.7$) of the Gaia-Sausage/Enceladus debris, which dominate the inner stellar halo at $[\mathrm{Fe/H}]\gtrsim-1.7$ \citep{Belokurov18,Helmi18,Iorio19,Naidu20,DeasonBelokurov24}.

In orbit shape and metallicity 1335 resembles LMS-1 \citep{Yuan20,Malhan21}, a dwarf-galaxy stream with $\langle[\mathrm{Fe/H}]\rangle=-2.1$ and a dispersion of 0.4\,dex \citep{Malhan21} on a prograde orbit inclined by $\approx75$\,deg, associated with the globular clusters NGC~5053 and NGC~5024 and part of the LMS-1/Wukong merger \citep{Naidu20,Malhan21}, the most metal-poor merger known \citep{Malhan22}. Its members reach $[\mathrm{Fe/H}]\approx-3.5$ \citep{Limberg24}, so 1335 ($[\mathrm{Fe/H}]=-2.97\,[-3.28,-2.66]$) lies in the metal-poor tail of the stream. In the action diamond (Fig.~\ref{fig:iom}b) 1335 lies inside the LMS-1 contours, next to both clusters. It is, however, more bound: $E=-1.62\times10^5$\,km$^2$\,s$^{-2}$ against $-1.25\times10^5$ for the LMS-1 members, $L_\perp=1\,350$ against $2\,800$\,kpc\,km\,s$^{-1}$, and an apocentre of 9.5\,kpc against 18 and 22\,kpc for NGC~5053 and NGC~5024. No globular cluster in the catalogue of \citet{VasilievBaumgardt21} has integrals of motion consistent with those of 1335. A member of the stream would also lie on its track in position, distance and velocity (Fig.~\ref{fig:iom}c). At the right ascension of 1335, an orbit fitted to the LMS-1 members has $v_\mathrm{los}=-202$\,km\,s$^{-1}$, close to the $-188$\,km\,s$^{-1}$ of 1335 (which includes orbital motion of up to $K_1\approx30$\,km\,s$^{-1}$). The orbit, however, lies at 18.8\,kpc and $\delta=24.6$\,deg, against 9.1\,[7.8,10.9]\,kpc and 35.3\,deg for 1335, while the members scatter about it by 2.7\,kpc in distance and 3.5\,deg in declination. 1335 is therefore not a member of the LMS-1 stream. Any link to LMS-1 is indirect: 1335 may be debris that the LMS-1 progenitor lost at smaller radii, or an unrelated star on a similar orbit.

\section{Discussion and conclusions}
\label{sec:discussion}

\subsection{A niche left by the DR4 pipeline}

Our search adds \Ncand{} black-hole candidates, none of which has a DR4 orbital solution (Section~\ref{sec:missed}), to the 26 published from Gaia DR4 \citep{GaiaBH26}.
Four (1960, 1823, 5255 and 1335) never entered the non-single-star pipeline, which fits binary orbits only to stars on its input list. At $G<16.5$ this list requires an uncorrected single-star parallax above 0.1\,mas \citep{Arenou26}, and their parallaxes fall below it.
Two entered it but their orbits were not published: 2041 falls below the parallax-significance threshold before the zero-point correction, and for 5853 a reproduction of the pipeline fit converges at $e=0.9885$ and fails the $a_0/\sigma_{a_0}$ cut.
The DR4 selection is conservative, as it must be for a catalogue of non-single stars across the whole sky, and it removes three kinds of black-hole binary: those whose orbital motion pulls the single-star parallax below the input cut (1960, 1823 and 5255), distant ones, such as 1335 at 9\,kpc in the halo (Fig.~\ref{fig:sky}), and very eccentric ones.
Their orbits are nonetheless measurable in the epoch astrometry, which DR4 releases for every source.

\begin{figure*}
    \centering
    \includegraphics[width=\textwidth]{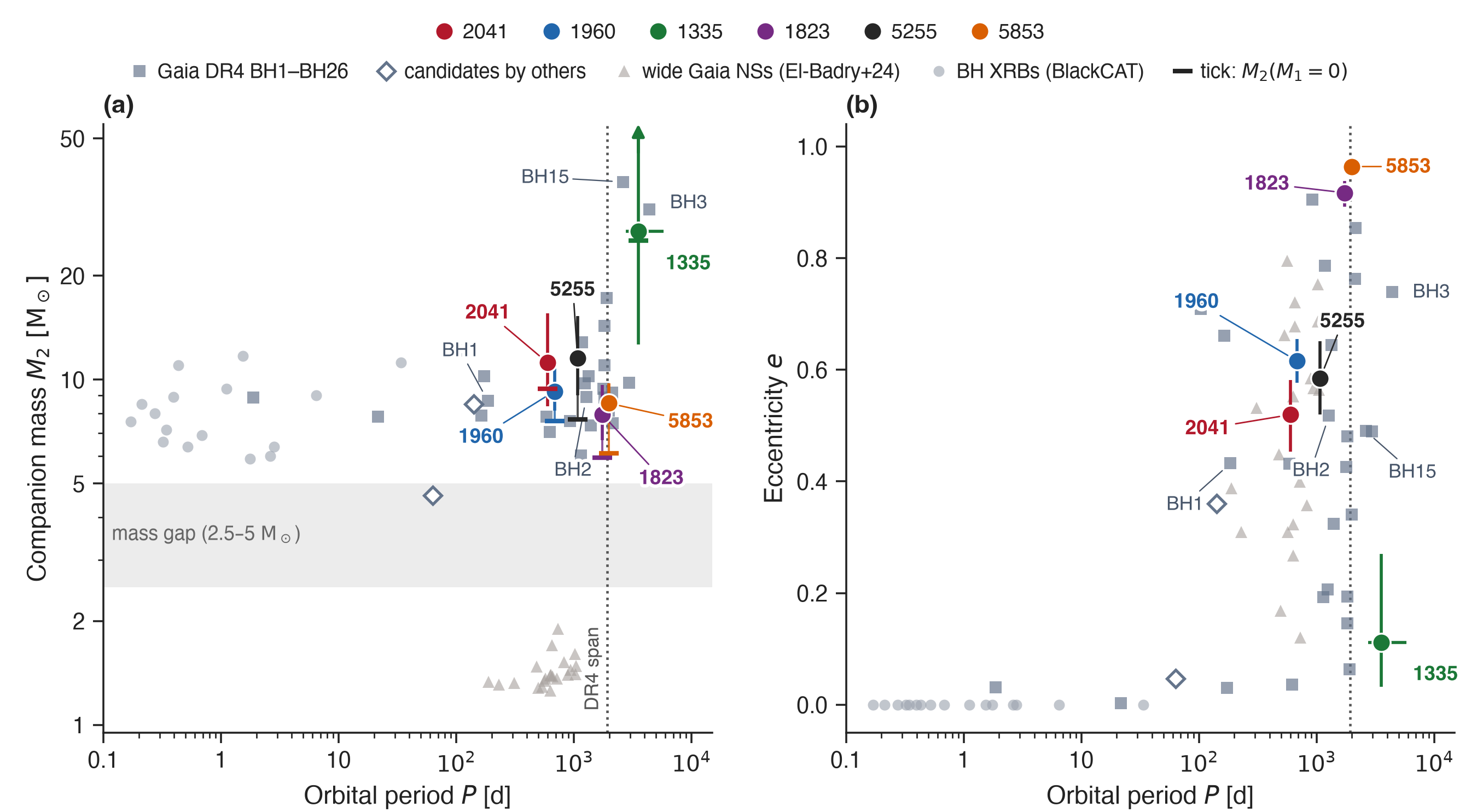}
    \caption{Orbits of the \Ncand{} candidates (medians and 16--84 per cent intervals) compared with known compact objects in binaries: (a) companion mass $M_2$ and (b) eccentricity against orbital period. The comparison samples, plotted without uncertainties, are the 26 Gaia DR4 black holes with their DR4 values \citep{GaiaBH26}, two DR4 candidates from other work \citep{Mathur26,Li26}, the wide neutron-star binaries of \citet{ElBadry24} and the 16 black-hole X-ray binaries with dynamical masses in BlackCAT \citep[online version;][]{CorralSantana16}, whose eccentricities are not measured and are plotted as zero. The arrow marks the 84th percentile of $M_2$ for 1335 ($84\,\mathrm{M}_\odot$); the dotted line marks the $1\,928$-d DR4 baseline \citep{Hernandez26}.}
    \label{fig:pop_orbits}
\end{figure*}

\subsection{How secure are the candidates?}
\label{sec:luminous_test}
Each candidate passed four search steps, including the test that its orbit needs a companion heavier than an ordinary star, and the vetting of Section~\ref{sec:search}; the same orbit fit reproduces within $1\sigma$ the masses of all 18 DR4 black holes whose solutions rest on astrometry alone (Section~\ref{sec:completeness}).
Scanning-law systematics are suppressed by the calibration floor set on astrometrically well-behaved stars, the exclusion of periods near 0.5 and 1\,yr and below 0.265\,yr, and the requirement that the orbit survive the removal of any one visit.

The companions cannot be luminous stars. Light from the companion would pull the photocentre towards it and shrink the observed orbit. A luminous companion must therefore be more massive than our fit, which assumes a dark one, implies. We test the faintest case, a companion of mass $M_{2,99}$. A zero-age main-sequence star of this mass (MIST; \citealt{Choi16,Dotter16}) has $L=700$--$2\,200\,\mathrm{L}_\odot$ and $T_\mathrm{eff}=18\,000$--$29\,000$\,K. Its $G$-band absolute magnitude would be $M_G\approx-1.4$ to $-1.9$ (blackbody, 330--1050\,nm), 1.2--5.6\,mag brighter than the host. An inner binary of two stars of $M_{2,99}/2$ each, the faintest arrangement of a hierarchical triple, would have $L=110$--$470\,\mathrm{L}_\odot$ at $11\,000$--$20\,000$\,K and still outshine the host by factors of 2 to 65. Either would dominate the light, whereas the XP spectra of the hosts give $T_\mathrm{eff}=4\,700$--$6\,800$\,K. The exception is a triple in 5255, which would only match its host; for 5255 the pulsation timing limits any companion to 17 per cent of the $G$-band light (Section~\ref{sec:fu5255}).

Three candidates have independent confirmation from data beyond the epoch astrometry.
The RVS spectra of 2041 give $K_1=60.6\,[51.8,73.2]\,\mathrm{km\,s^{-1}}$, against $56.6\,[48.8,65.9]$ predicted from the astrometry, with no Paschen absorption from a hot companion (Section~\ref{sec:fu2041}).
The 19 non-outlying radial velocities of 5853 give $K_1=86\,[69,103]\,\mathrm{km\,s^{-1}}$, against $92\,[67,153]$ predicted from the astrometry, and follow the predicted curve ($\chi^2=23.5$ for 18 degrees of freedom, against 60 for a constant velocity; Section~\ref{sec:fu5853}).
The host of 5255 is a $\delta$~Scuti star, and its pulsations arrive early and late by the light-travel time across the orbit, as our astrometric fit predicts. This timing measures the size of the star's orbit independently of the astrometry, and with the MIST host mass requires a companion of more than $3\,\mathrm{M}_\odot$ (Section~\ref{sec:fu5255}). To our knowledge, this is the first black-hole candidate whose orbit is confirmed by pulsation timing.

Two candidates call for some caution. 1823 has a fainter neighbour at 3.44\,arcsec, but the transits that it could affect have normal residuals, and removing them gives $M_2=8.8$--$10.3\,\mathrm{M}_\odot$, with a 99 per cent bound of 3.6--3.7\,$\mathrm{M}_\odot$ (Section~\ref{sec:orbits}). The period of 1335 exceeds the 5.2-yr span of the transits, but the transits trace more than half of the photocentre ellipse, and $M_2>6\,\mathrm{M}_\odot$ under every period prior tested.

Radial velocities can test all \Ncand{} candidates. The astrometric orbits predict $K_1=30$--$96\,\mathrm{km\,s^{-1}}$ (Table~\ref{tab:params}) and the phase of the velocity curve, and a dark companion predicts a single set of lines. 5853 is best observed near periastron. Its velocity then swings by about 190\,km\,s$^{-1}$ in a few weeks. Unfortunately, the next periastron falls around the start of 2032.

\begin{figure*}
    \centering
    \includegraphics[width=\textwidth]{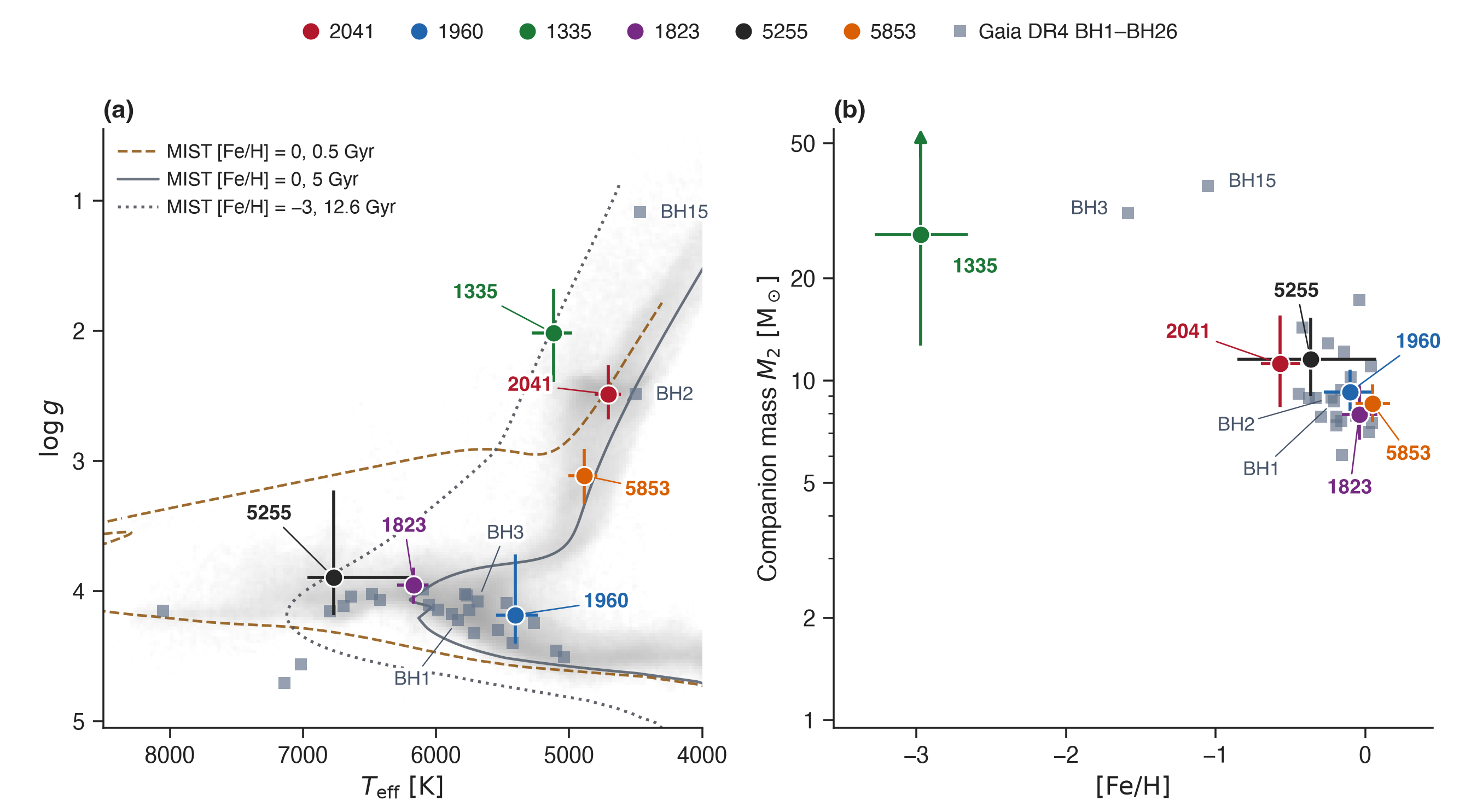}
    \caption{Hosts of the \Ncand{} candidates and of the Gaia DR4 black holes \citep{GaiaBH26}, with XPANDA parameters: (a) $\log g$ against $T_\mathrm{eff}$ over the density (grey) of $218\,899$ XPANDA stars with $G_\mathrm{XP}<17$ (a $G$ magnitude estimated from the summed BP/RP coefficients, with 0.16\,mag scatter about Gaia $G$) in 48 fields of 1.2\,deg$^2$ spread uniformly over the sky, with MIST v1.2 isochrones \citep{Choi16,Dotter16}, and (b) companion mass $M_2$ against [Fe/H], for the 23 black holes with an XPANDA [Fe/H]. Error bars: 16--84 per cent; arrow as in Fig.~\ref{fig:pop_orbits}. XPANDA places BH3, a metal-poor giant ($[\mathrm{Fe/H}]=-2.56$, $\log g=2.93$; \citealt{Panuzzo24}), at $[\mathrm{Fe/H}]=-1.59$ and $\log g=4.08$.}
    \label{fig:pop_hosts}
\end{figure*}

\subsection{The mass gap?}

Fig.~\ref{fig:pop_orbits} places the \Ncand{} candidates among known Galactic black-hole and neutron-star binaries, including the 26 Gaia DR4 black holes \citep[among them BH1--BH3;][]{ElBadry23a,ElBadry23b,Panuzzo24,GaiaBH26}.
All six companions lie above the mass gap between neutron stars and black holes.
Neutron stars reach about $2\,\mathrm{M}_\odot$, while black holes in X-ray binaries rarely have less than $5\,\mathrm{M}_\odot$ \citep{Bailyn98,Ozel10,Farr11}.
Whether this gap is real is still debated.
The X-ray masses may be biased by light from the accretion disc \citep{Kreidberg12}.
Gravitational waves have found objects of 2.5--4.5\,$\mathrm{M}_\odot$ \citep{Abbott20GW190814,Abac24}, but the merger population cannot yet confirm or rule out a gap \citep{Abbott23GWTC3pop}.
If the gap is real, supernovae must explode quickly after core collapse \citep{Fryer12,Belczynski12}.

Astrometric masses avoid the biases of X-ray binaries.
Our search can find companions inside the gap: it removes only those whose 99 per cent lower bound lies below 2.5\,$\mathrm{M}_\odot$ for a Sun-like host. Yet all \Ncand{} have 99 per cent lower bounds above $5.4\,\mathrm{M}_\odot$, and five have median masses of 8--12\,$\mathrm{M}_\odot$.
None of the 26 DR4 black holes lies in the gap either: the lightest, BH13, has $6.0\,\mathrm{M}_\odot$.
With the Gaia neutron stars at 1.3--1.9\,$\mathrm{M}_\odot$ \citep{ElBadry24}, the Gaia binaries show the same gap.
Our search is less sensitive to lighter companions, so this is not yet a measurement of the gap.

\subsection{Periods and eccentricities}

Black-hole X-ray binaries with dynamical masses (BlackCAT; \citealt{CorralSantana16}) have $P=0.17$--34\,d, short enough for the black hole to accrete from its companion.
Twenty-four of the 26 DR4 black holes have $P=104$--$4\,400$\,d, where the photocentre orbit ($a_0\propto P^{2/3}$) is large enough for Gaia; only BH4 (1.9\,d) and BH17 (21.6\,d), with combined astrometric and spectroscopic solutions, lie at shorter periods.
Our candidates occupy the same wide regime: four have $P=599$--$1\,742$\,d, shorter than the $1\,928$-d DR4 baseline. The period of 5853 ($1\,985$\,d) is only slightly longer, so the transits cover almost all of its orbit. 1335 ($P\approx3\,500$\,d) joins the longest-period DR4 systems: BH3 at $4\,400$\,d, BH6 at $2\,951$\,d and BH15 at $2\,621$\,d.

With $e=0.964\,[0.953,0.972]$, 5853 is more eccentric than any DR4 black hole (the highest is BH16, at $e=0.905$), and is to our knowledge the most eccentric black-hole binary known; 1823 ($e=0.92$) is the second.
Two of our \Ncand{} exceed $e=0.9$, against one (BH16) of the 26 DR4 black holes.
In such orbits the astrometric signal is concentrated in the few transits near periastron, which makes them hard to fit; this is why the DR4 pipeline missed 5853, and it suggests that the DR4 catalogue under-represents very eccentric black-hole binaries.

The eccentricities hint at how these binaries formed.
In star clusters, close encounters swap partners and leave wide, eccentric orbits.
Repeated encounters push binaries towards a thermal distribution, $f(e)=2e$ \citep{Heggie75}, in which 19 per cent have $e>0.9$.
If the DR4 black holes followed it, about five of the 26 would exceed $e=0.9$; only one does, although the DR4 selection disfavours such orbits.
In simulations, dormant black-hole binaries with $e\gtrsim0.5$ form mostly in clusters \citep{Rastello23,DiCarlo24}.
For the DR4 sample, eccentricity is the clearest sign of cluster origin: systems that likely formed in clusters all have $e\ge0.43$, and most isolated ones have $e\le0.21$ \citep{MarinPina26}.
Five of our \Ncand{} have $e=0.52$--$0.96$.
Isolated binaries can also end up eccentric, if they start wide and eccentric \citep{Iorio24}.
In a triple, the inner pair may merge and leave a wide, eccentric binary \citep{Generozov24,Kummer25}.
By this measure, though, most of our candidates resemble the cluster-formed systems, such as BH3 \citep{MarinPina24}.

\subsection{Metallicity and black-hole mass}

Fig.~\ref{fig:pop_hosts} compares the hosts of our candidates and of the DR4 black holes, with the atmospheric parameters of all of them ($T_\mathrm{eff}$, $\log g$ and [Fe/H]) taken from XPANDA.
Across the Kiel diagram, our hosts span the upper main sequence (1960), the turn-off (1823), the $\delta$~Scuti instability strip (5255) and the giant branch (5853, 2041 and 1335).
The giant hosts sit where stellar models of their metallicity place them (Fig.~\ref{fig:pop_hosts}a).
At its surface gravity, 1335 is 800\,K hotter than a red giant of solar metallicity, which requires $[\mathrm{Fe/H}]\lesssim-2$.
Spectroscopy exists for four of the DR4 hosts.
For the two near-solar ones, BH1 and BH2, XPANDA agrees with it to 0.01\,dex in [Fe/H] \citep{ElBadry23a,ElBadry23b}.
For the two metal-poor giants it does not.
XPANDA gives $-1.59$ for BH3 and $-1.05$ for BH15, against $-2.56$ \citep{Panuzzo24} and $-1.85$ (Gaia DR4 GSP-Spec; \citealt{GaiaDR4}).
If 1335 behaves the same way, its true [Fe/H] lies below $-3$.
The host of 1335 may therefore be the most metal-poor black-hole host known, below BH3; high-resolution spectroscopy is needed to confirm it.
Radial velocities or Gaia DR5, with about twice the DR4 baseline, will measure the period of 1335 and the mass of its black hole.

The three most metal-poor hosts carry the three heaviest black holes: BH15 ($37.4\,\mathrm{M}_\odot$, $[\mathrm{Fe/H}]=-1.05$ in XPANDA), BH3 ($31.1\,\mathrm{M}_\odot$; $-1.59$ in XPANDA and $-2.56$ spectroscopically, \citealt{Panuzzo24}) and 1335 ($27\,[13,84]\,\mathrm{M}_\odot$, $-2.97$).
The other 21 DR4 black holes with XPANDA metallicities and our other five candidates have $[\mathrm{Fe/H}]>-0.6$ and $M_2=6$--$17\,\mathrm{M}_\odot$.
Metal-poor massive stars lose less mass in winds \citep{Vink01}, so they can leave heavier black holes: up to about $80\,\mathrm{M}_\odot$ at 1 per cent of the solar metallicity, against $15\,\mathrm{M}_\odot$ at solar \citep{Belczynski10}.
A population analysis of the DR4 black holes already favours a mass function that extends to higher masses at low metallicity \citep{Gholamhoseinian26}.
Our candidates fit this trend, but they add little weight: the trend rests on three systems, and the mass of 1335 is bounded only from below ($M_2>6\,\mathrm{M}_\odot$ across all tested priors).

\subsection{Birth environments}

BH3, BH15 and 1335 have old metal-poor giant hosts, so their black holes formed more than 10\,Gyr ago, while the halo was being assembled. Each may come from a known old population. BH3 lies in the debris of the disrupted star cluster ED-2 \citep{Balbinot24} and may have been assembled dynamically in it \citep{MarinPina24}. 1335 shares the orbit shape and metallicity of LMS-1/Wukong (Section~\ref{sec:fu1335}), a dwarf galaxy that brought in the very metal-poor globular clusters NGC~5053 and NGC~5024 \citep{Yuan20,Malhan21} and at least one more cluster that has since dissolved \citep{Limberg24}. 1335 could have formed in the field of the LMS-1 progenitor or in one of its clusters. About 75 per cent of the star--black-hole binaries formed in globular clusters are ejected from them within the first Gyr and do not follow the stream of their cluster today \citep{MarinPina24}, consistent with 1335 lying off the LMS-1 track.

BH15 stays within 5.2\,kpc of the centre and 0.8\,kpc of the plane, on a hot, slightly retrograde orbit. \citet{GaiaBH26} suggested a possible accreted origin, but the chemistry and age of its companion favour the ancient in-situ proto-Galaxy \citep{Wagg26}, also known as Aurora \citep{BelokurovKravtsov22}.
Metal-poor stars on such orbits are concentrated in the inner Galaxy, where Aurora dominates \citep{Rix22,ArdernArentsen24,Kurbatov24}.
At the metallicity of BH15, up to 70 per cent of Aurora stars formed in massive bound clusters \citep{BelokurovKravtsov23}, and stars that escaped such clusters are found mostly in the inner Galaxy \citep{Kane25,Kane26}.
BH15 may therefore also have formed in a cluster, like BH3 and perhaps 1335.

Chemistry can test these links.
The companion of BH3 shares the abundance pattern of ED-2 stars across 51 elements \citep{VandenBroeck26}.
A high-resolution spectrum of 1335 could test its link to LMS-1 in the same way.
High [N/O] or [Al/Fe] in the host of BH15 would point to a cluster origin.
Dissolving clusters may also release many black holes into the halo: the tidal tails of the diffuse cluster Palomar~5 suggest a large black-hole population \citep{Gieles21}.
The search can also run the other way.
Members of known streams and old populations could be searched first, with looser cuts, because a short list of targets gives fewer false detections.
The longer baseline of Gaia DR5 will make such searches possible.

\subsection{Summary}
\label{sec:summary}
Our search fits orbits directly to the Gaia DR4 epoch astrometry of 416\,257 bright stars with RUWE above 1.15 that have no DR4 orbital solution.
It yields \Ncand{} black-hole candidates, whose unseen companions all exceed $5.4\,\mathrm{M}_\odot$ at 99 per cent confidence.
In mock data the search produces no false detections and finds about one black hole in three.
For four of the candidates, the binary motion biased the catalogue parallax, so the DR4 binary pipeline never processed them.
Three orbits are backed by data other than the epoch astrometry: RVS spectra for 2041, Gaia radial velocities for 5853 and pulsation timing for 5255.
The candidates extend the known black-hole population.
Most of their orbits are highly eccentric, and 5853 ($e=0.96$) exceeds every black-hole binary we know of.
Half of them lie farther away than any DR4 black hole.
1335 orbits a halo giant with $[\mathrm{Fe/H}]\approx-3$, on an orbit similar to that of the LMS-1/Wukong debris.
Radial-velocity monitoring can test all six, and Gaia DR5, with about twice the baseline, will reach longer periods and smaller photocentre orbits.

\section*{Acknowledgements}

We thank Zhen Yuan and Stephanie Monty for permission to use the LMS-1 member list, and for an expert discussion of the LMS-1 orbit and of the association of 1335 with the stream, which improved Section~\ref{sec:fu1335}.
This work has made use of data from the European Space Agency (ESA) mission \textit{Gaia} (\url{https://www.cosmos.esa.int/gaia}), processed by the \textit{Gaia} Data Processing and Analysis Consortium (DPAC, \url{https://www.cosmos.esa.int/web/gaia/dpac/consortium}). Funding for the DPAC has been provided by national institutions, in particular the institutions participating in the \textit{Gaia} Multilateral Agreement.
This paper made use of the Whole Sky Database (WSDB) created and maintained by Sergey Koposov at the Institute of Astronomy, Cambridge, with financial support from the Science \& Technology Facilities Council (STFC) and the European Research Council (ERC). Large language models (Anthropic's Claude, Google's Gemini and OpenAI's ChatGPT) were used during this work to assist with code development, plotting, literature and consistency checks, and editing the text. All scientific decisions, verification of results and final wording were carried out by the authors, who take full responsibility for the content of this paper.

\section*{Data Availability}

The Gaia DR4 epoch astrometry, radial velocities, RVS epoch spectra and BP/RP spectra are public in the Gaia Archive (\url{https://gea.esac.esa.int/archive/}). The LMS-1 member list is in Zenodo record 22312829, and the globular-cluster parameters are from \citet{BaumgardtHilker18} and \citet{VasilievBaumgardt21}. The XPANDA parameters of the hosts used here are given in Table~\ref{tab:params} and in the text; the full catalogue will be released with Belokurov et al. (in preparation). The orbit posteriors, the search and injection outputs and the code are available from the corresponding author on reasonable request.

\bibliographystyle{mnras}
\bibliography{example}

\clearpage
\appendix

\section{XPANDA: stellar parameters from Gaia DR4 XP spectra}
\label{app:xp}

\begin{figure*}
\includegraphics[width=\textwidth]{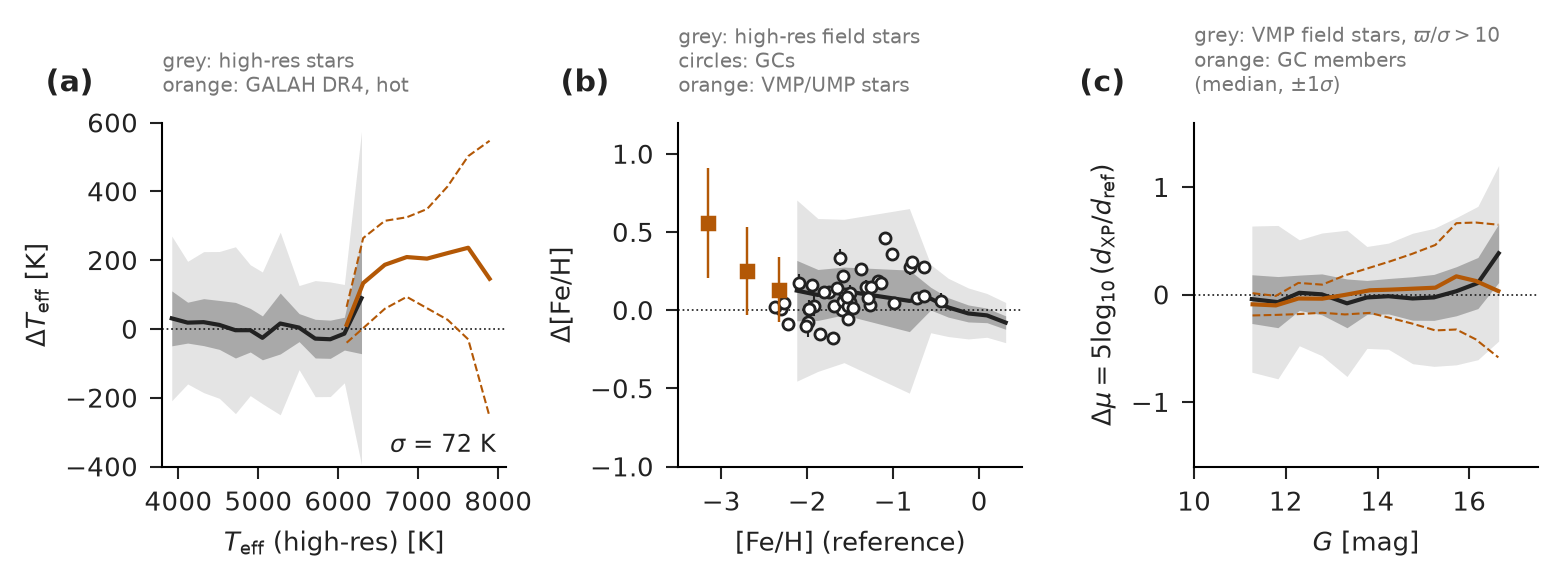}
\caption{Validation of the XPANDA stellar parameters (release 5.4); no star shown was used in training. Black lines: running median of the
residuals; dark and light grey bands: $\pm1$ and $\pm3$ robust standard deviations ($1.4826\times$ the median absolute deviation) in
each bin, drawn where a bin holds at least 15 stars. (a) $T_\mathrm{eff}$ minus the high-resolution spectroscopic value, for field
stars and globular-cluster members together. Orange: GALAH DR4 \citep{GALAH_DR4} stars hotter than 6\,000\,K (median and $\pm1\sigma$). (b) [Fe/H] minus the reference: field stars with high-resolution abundances (bands);
globular clusters (circles: fitted mean XPANDA [Fe/H] of the quality-selected members in the cluster outskirts minus the
[Fe/H] of the cluster from \citealt{Harris96}, for 44 clusters with at least ten such members; error bars: 16--84 per cent of the fitted mean). Orange squares: very and ultra metal-poor
stars (Pristine follow-up compiled by \citealt{Sestito20}, and \citealt{Sestito19}; median and robust standard deviation per bin; the bins below $-3.5$, at $+0.95$ and $+1.6$, lie off the plot). (c) XP-only
distance modulus minus the reference, against $G$: very metal-poor field stars with $\varpi/\sigma_\varpi>10$ against their parallax
(grey bands), and globular-cluster members, star by star, against the distance of their cluster (orange: median and $\pm1\sigma$).}
\label{fig:xp}
\end{figure*}

\subsection{Inputs and network}
Each Gaia \citep{GaiaMission16} DR4 \citep{GaiaDR4} XP mean spectrum \citep{DeAngeli26} is described by 106 BP and RP coefficients. We divide them by their sum, so the network sees the shape of
the spectrum but not its brightness, and add the \citet{SFD98} reddening $E(B-V)$ at the position of the star. Each of these 107
numbers is standardised (median and $1.4826\times$ the median absolute deviation over the training set) and passed through
$\sinh^{-1}$, which compresses the rare large values.

XPANDA is a fully connected multilayer perceptron with $1.7\times10^{6}$ parameters. A shared trunk of three layers (768, 768
and 512 units, SiLU activations; \citealt{Hendrycks16,Elfwing17}) feeds four heads, one per quantity, each with a hidden layer of 256 units. Each head returns the
probabilities of a fixed set of bins: $\log_{10}T_\mathrm{eff}$ from 3.45 to 4.35 in steps of 0.005 (180 bins), $\log g$ from $-0.5$
to 5.6 in steps of 0.05 (122), [Fe/H] from $-4.5$ to 1.0 in steps of 0.05 (110) and $M_G$, the absolute magnitude in the $G$ band
synthesised from the XP spectrum, from $-6$ to 16 in steps of 0.25 (88).

\subsection{Training}
\paragraph*{Labels.} The training set holds $4.0\times10^{6}$ stars with spectroscopic $T_\mathrm{eff}$, $\log g$ and [Fe/H] from
DESI DR1 \citep{DESI_DR1}, APOGEE DR17 \citep{APOGEE_DR17}, GALAH DR4 \citep{GALAH_DR4}, LAMOST \citep{Cui12} and SDSS/SEGUE
\citep{Yanny09}, $3\times10^{5}$ hot stars with $T_\mathrm{eff}$ and $\log g$ only, and $2\times10^{4}$ white dwarfs and hot subdwarfs that contribute
through their parallaxes only. For $T_\mathrm{eff}$, $\log g$ and [Fe/H] the loss is the cross-entropy between the predicted bin
probabilities and a Gaussian centred on the label, of width 0.006\,dex in $\log_{10}T_\mathrm{eff}$ (80\,K at 5\,800\,K), 0.10\,dex in
$\log g$ and 0.08\,dex in [Fe/H].

\paragraph*{Absolute magnitude.} $M_G$ has no label. Its head is trained on the Gaia parallax $\varpi$ (stars with RUWE $<1.4$; \citealt{Lindegren21}) through the
likelihood of the parallax given the predicted distribution:
\begin{align}
\mathcal{L} &= \sum_k p_k\, \mathcal{N}\!\left(\varpi \,\middle|\, \varpi_k,\; \sigma_\varpi^2 + (0.04\,\varpi_k)^2\right), \\
\varpi_k &= 10^{\,0.2\,(M_k - G_\mathrm{XP} + A_G) + 2}\ \mathrm{mas},
\end{align}
where $p_k$ is the probability of bin $k$, $M_k$ its centre, $G_\mathrm{XP}$ the apparent magnitude and $A_G$ the extinction from
3D dust maps. The loss is $-\ln\mathcal{L}$. Parallaxes are never inverted, so stars with noisy or negative parallaxes contribute
without bias, and the 4 per cent term allows for errors in $A_G$ and in the label temperature used to compute it.

\paragraph*{Faint spectra.} Most training stars are bright, but the catalogue must work to $G\approx19.5$. In every epoch each
training spectrum is given a random target magnitude, drawn uniformly between its own $G$ and 19.5. If the target is more than
0.5\,mag fainter, we add real XP noise to it. The noise comes from a library of observed spectra in the validation pixels: for a
star observed at the target magnitude, its noise is its spectrum minus the mean spectrum of ten stars at least 2\,mag brighter
with the closest labels and reddening. We take the noise of a star with a similar XP colour. Each star is weighted by $19.5-G$, so that
every star brighter than the target contributes equally at every noise level. This stops the network from inferring the
luminosity from how noisy the spectrum is.

\paragraph*{Metal-poor stars.} Metal-poor stars are rare in the training set. We weight each star by
$\min[\max((\pi/\pi_\mathrm{max})^{-1/2}, 1), 10]$, where $\pi$ is the fraction of training stars in its 0.25-dex [Fe/H] bin, so that the
most metal-poor bins count up to ten times more. The catalogue [Fe/H] is the network posterior divided by this weight, i.e. a
posterior under the natural prior of the training set.

\paragraph*{Optimisation and ensemble.} The networks were trained with AdamW \citep{Loshchilov17} (batch 4\,096, weight decay $10^{-4}$, one-cycle \citep{Smith17} learning
rate with a peak of $2\times10^{-3}$) for 30 epochs, keeping the epoch with the lowest validation loss. The catalogue is the mean of
the posteriors of three networks trained from different random seeds.

\paragraph*{Test stars.} The sky is divided into HEALPix \citep{Gorski05} level-5 pixels, each assigned to training, validation (choice of epoch and
the noise donors) or test. Before training, 20 per cent of the training pixels were set aside and used only once, for the final
assessment. On those stars the robust scatter against the spectroscopic labels is 50\,K in $T_\mathrm{eff}$, 0.09\,dex in
$\log g$ and 0.06\,dex in [Fe/H] for $G<16$ (59\,K, 0.13 and 0.10\,dex at all magnitudes), and 0.22\,mag in $M_G$.

\subsection{Distances}
The XP-only distance solves $5\log_{10}(d/10\,\mathrm{pc}) = G_\mathrm{XP} - M_G - A_G(d)$, where $A_G(d)$ is the extinction
from 3D dust maps at the distance $d$ itself (in order of preference DECaPS, \citealt{Zucker25}; Bayestar19, \citealt{Green19}; and \citealt{Marshall06};
rescaled to the SFD scale).

\subsection{Validation}
Fig.~\ref{fig:xp} compares the catalogue with external measurements for stars that were not used in training.
\begin{itemize}
\item \textit{Temperature} (panel a). Against high-resolution spectroscopy (APOGEE DR17, \citealt{APOGEE_DR17}; GALAH DR4, \citealt{GALAH_DR4}; ASPCAP in SDSS DR19,
\citealt{SDSS_DR19}; Gaia-ESO, \citealt{Gilmore22,Randich22}) for 1\,631
field stars and 5\,100 globular-cluster members, $T_\mathrm{eff}$ is unbiased (median $-1$\,K) with a scatter of 54\,K for field stars and
79\,K for the cluster giants. Above 6\,250\,K, against 6\,863 GALAH DR4 stars on sky not used in training, XPANDA is too hot by $+130$\,K at 6\,250--6\,500\,K and by $+190$ to $+240$\,K at
6\,500--7\,750\,K, with a scatter of 120--270\,K. The hot training labels are on the DESI scale, but DESI and GALAH agree to
$\lesssim30$\,K on common stars at 6\,250--6\,750\,K, so the offset is not a difference between the two reference scales.
\item \textit{Metallicity} (panel b). Below $[\mathrm{Fe/H}]\approx-3$ the XPANDA values saturate: almost no training labels lie there, and the
smallest [Fe/H] returned for 5\,376 very metal-poor stars is $-3.24$. Against medium-resolution follow-up of Pristine \citep{Starkenburg17} stars compiled by \citet{Sestito20} and the
high-resolution compilation of ultra metal-poor stars of \citet{Sestito19}
the offset is $+0.13$ at $-2.5<[\mathrm{Fe/H}]<-2$, $+0.25$ at $-3<[\mathrm{Fe/H}]<-2.5$, $+0.56$ at $-3.5<[\mathrm{Fe/H}]<-3$ and
$+1.6$\,dex for the 36 stars below $-4$ (orange squares; the two lowest bins are off the plot). An XPANDA value near $-3$ is therefore an upper limit on [Fe/H]. We compare globular clusters as wholes, using members in the cluster outskirts
(members with membership probability $>0.9$ in \citealt{VasilievBaumgardt21}, beyond two projected half-light radii from the database of \citealt{BaumgardtHilker18}, in clusters with
$E(B-V)<0.35$ in \citealt{Harris96}, 2010 edition)
that pass the catalogue quality mask and have no sign of blending in Gaia (at most 10 per cent of BP and RP transits blended or
contaminated, at most 5 per cent of multi-peaked image windows, RUWE $<1.4$); these cuts were fixed before any comparison was made.
For each of the 44 clusters with at least ten such stars we fit the catalogue [Fe/H] values with a Gaussian of free mean and width,
convolved with each star's uncertainty, plus a uniform term that absorbs field contaminants, and compare the fitted mean with the
[Fe/H] of the cluster in \citet{Harris96} (2010 edition; \citealt{Harris10}). The median offset is $+0.01$\,dex for the six clusters with $-2.6<[\mathrm{Fe/H}]<-2$,
$+0.03$\,dex for $-2<[\mathrm{Fe/H}]<-1.5$ and $+0.09$ to $+0.15$\,dex for more metal-rich clusters; the cluster-to-cluster scatter
is 0.10\,dex. The largest offsets (up to $+0.46$\,dex) belong to clusters with $-1.7<[\mathrm{Fe/H}]<-0.6$, several of them towards the
bulge. They are cluster-wide shifts, not contamination (the fitted contaminant fraction is $\lesssim5$ per cent). For the three of
them that we also fitted with the prior-free [Fe/H] likelihood (NGC 6171, 6218 and 6352) the offsets drop to $+0.18$ to $+0.23$\,dex,
so part of the shift comes from the training prior. Field stars with high-resolution abundances (1\,710 stars,
mostly $[\mathrm{Fe/H}]>-1$) show an offset of $-0.01$\,dex and a scatter of 0.07\,dex. Of very and ultra metal-poor stars
with $[\mathrm{Fe/H}]<-2.5$ from \citet{Sestito19,Sestito20}
86 per cent receive $[\mathrm{Fe/H}]<-2$.
\item \textit{Distance} (panel c). For 3\,051 of the Sestito stars with $\varpi/\sigma_\varpi>10$ the XP-only distance modulus agrees with
the parallax to $-0.01$\,mag (scatter 0.21\,mag), and the 16--84 per cent intervals of $M_G$ contain the parallax value for 69 per cent
of them. The same fit applied to the XP-only distance moduli of the cluster members agrees with the cluster distances of
\citet{BaumgardtVasiliev21}
to $-0.02$\,mag, with a cluster-to-cluster scatter of 0.08\,mag; restricting the members to beyond three half-light radii changes
neither the [Fe/H] nor the distance offsets by more than 0.02. Fitting each cluster separately in 1-mag bins of $G$
(not shown) reveals a magnitude trend that the cluster distance cannot cause: within a cluster, the faintest bin lies
$+0.16$\,mag (median of 33 clusters) above the brightest, about two magnitudes away; the median over clusters runs from $-0.09$\,mag
at $G=11.5$ to $+0.16$\,mag at $G=16.5$. The largest single offsets (NGC 6656, up to $+1.2$\,mag at $G\approx15.5$; NGC 6397,
$+0.55$\,mag) belong to nearby, reddened clusters. %
\end{itemize}

\section{Orbit fits of the candidates}
\label{app:orbits}

\begin{figure*}
    \centering
    \includegraphics[width=0.32\textwidth]{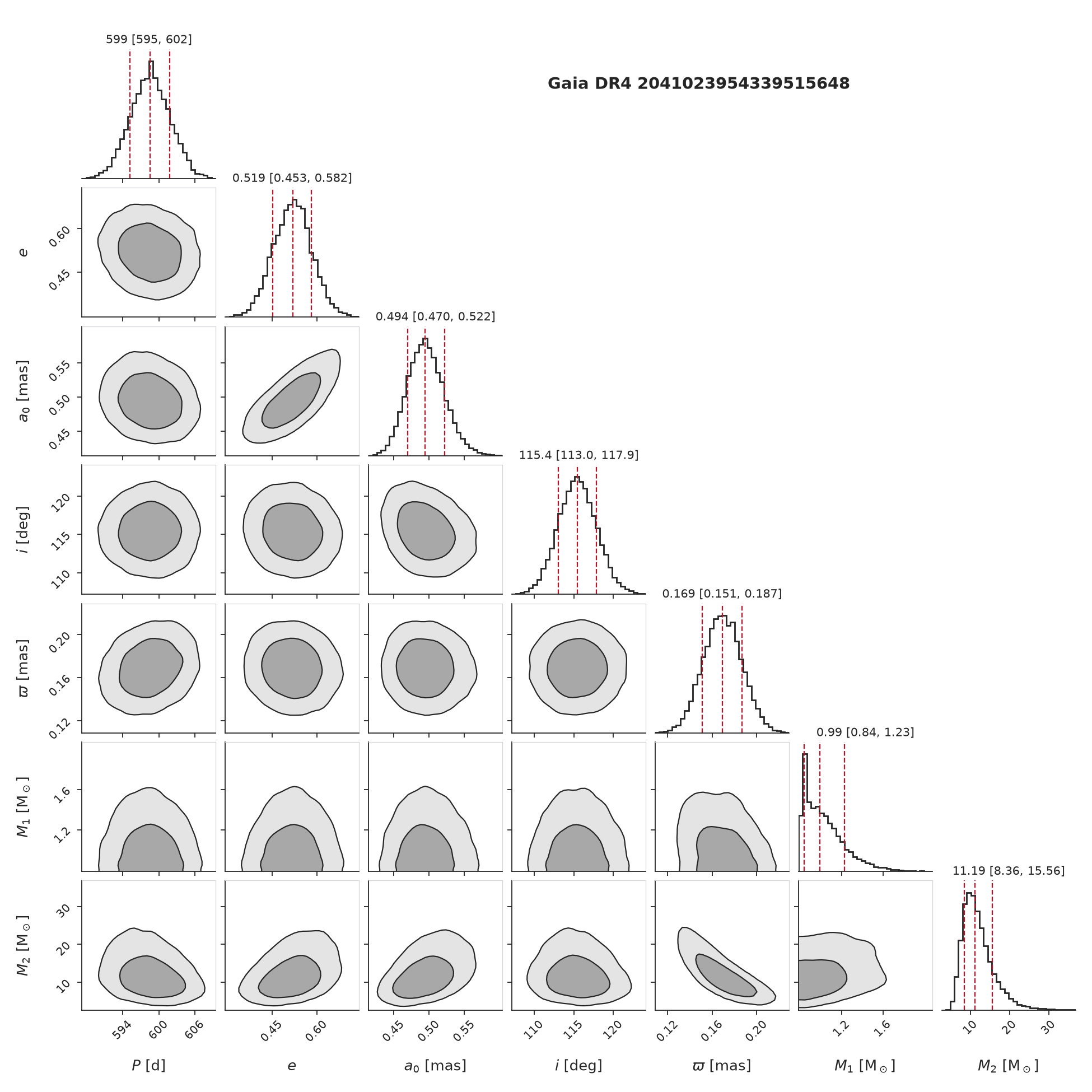}\hfill
    \includegraphics[width=0.32\textwidth]{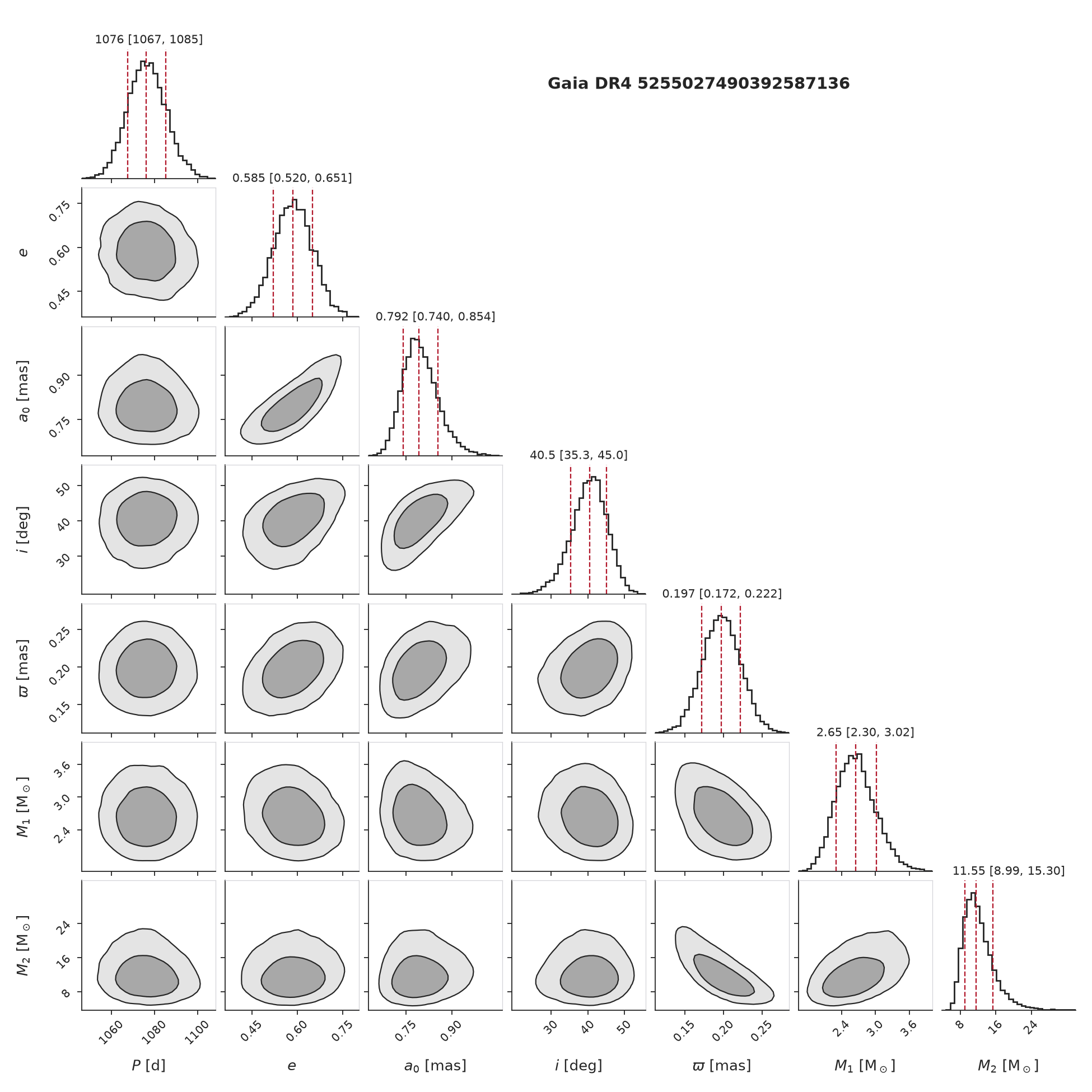}\hfill
    \includegraphics[width=0.32\textwidth]{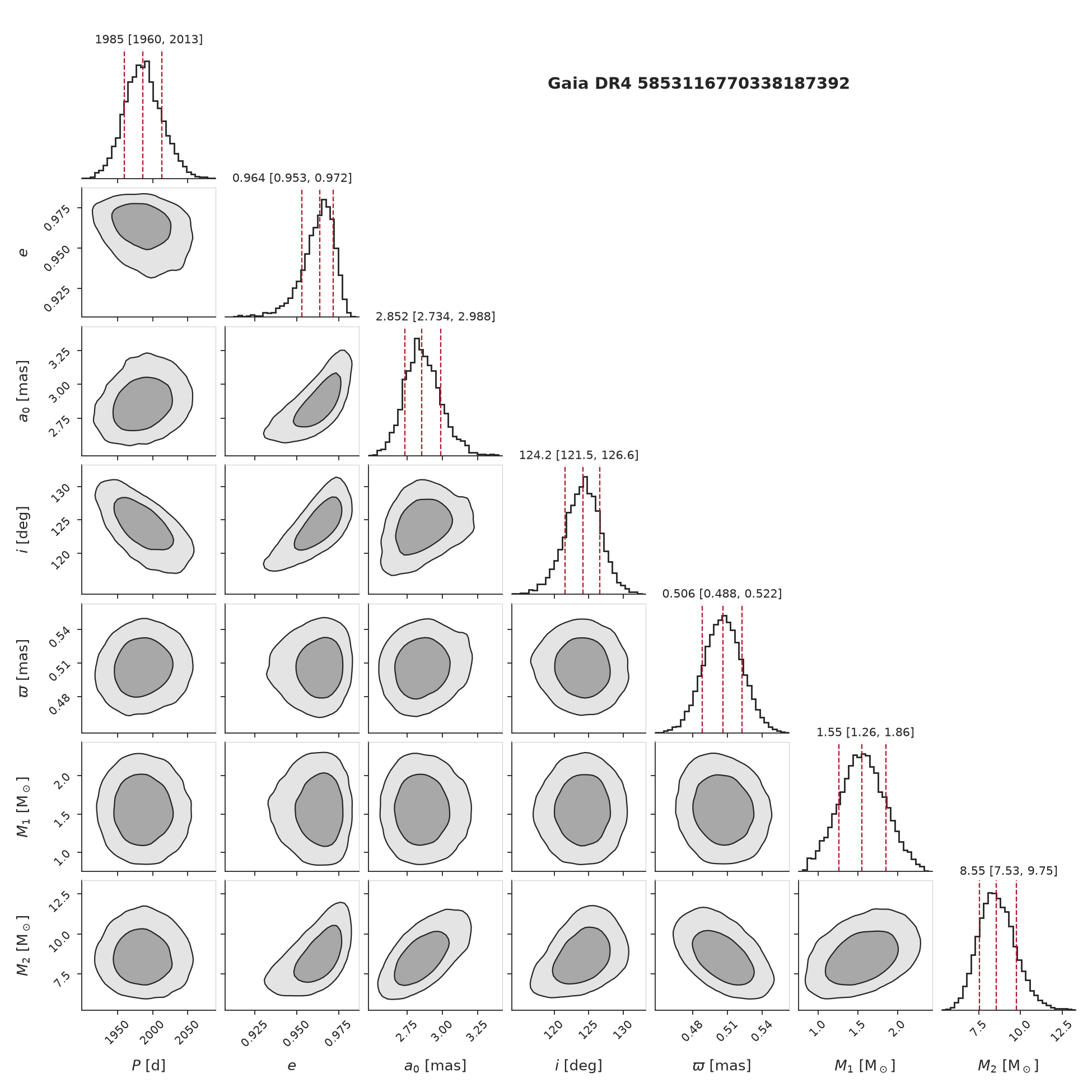}\\[0.4em]
    \includegraphics[width=0.32\textwidth]{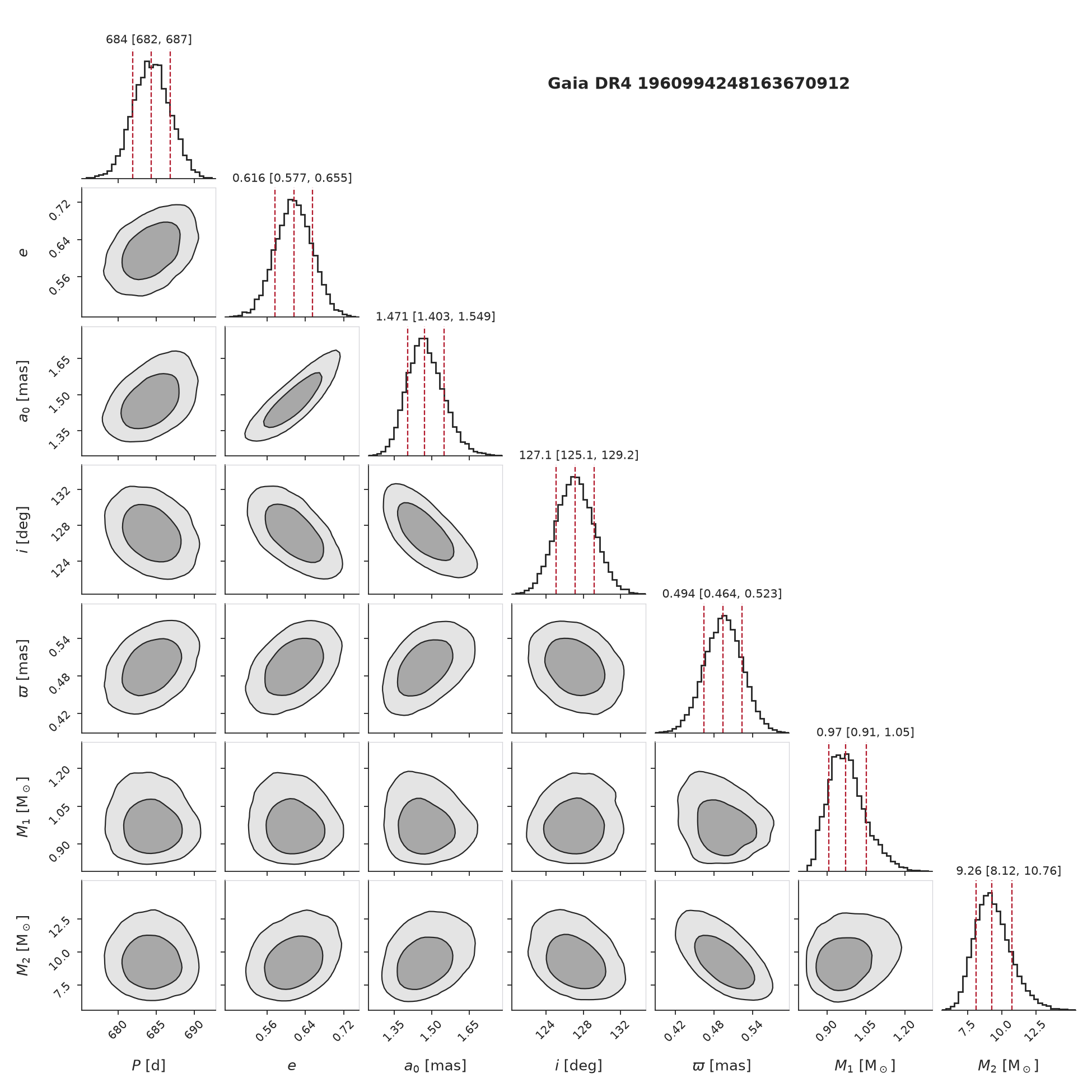}\hfill
    \includegraphics[width=0.32\textwidth]{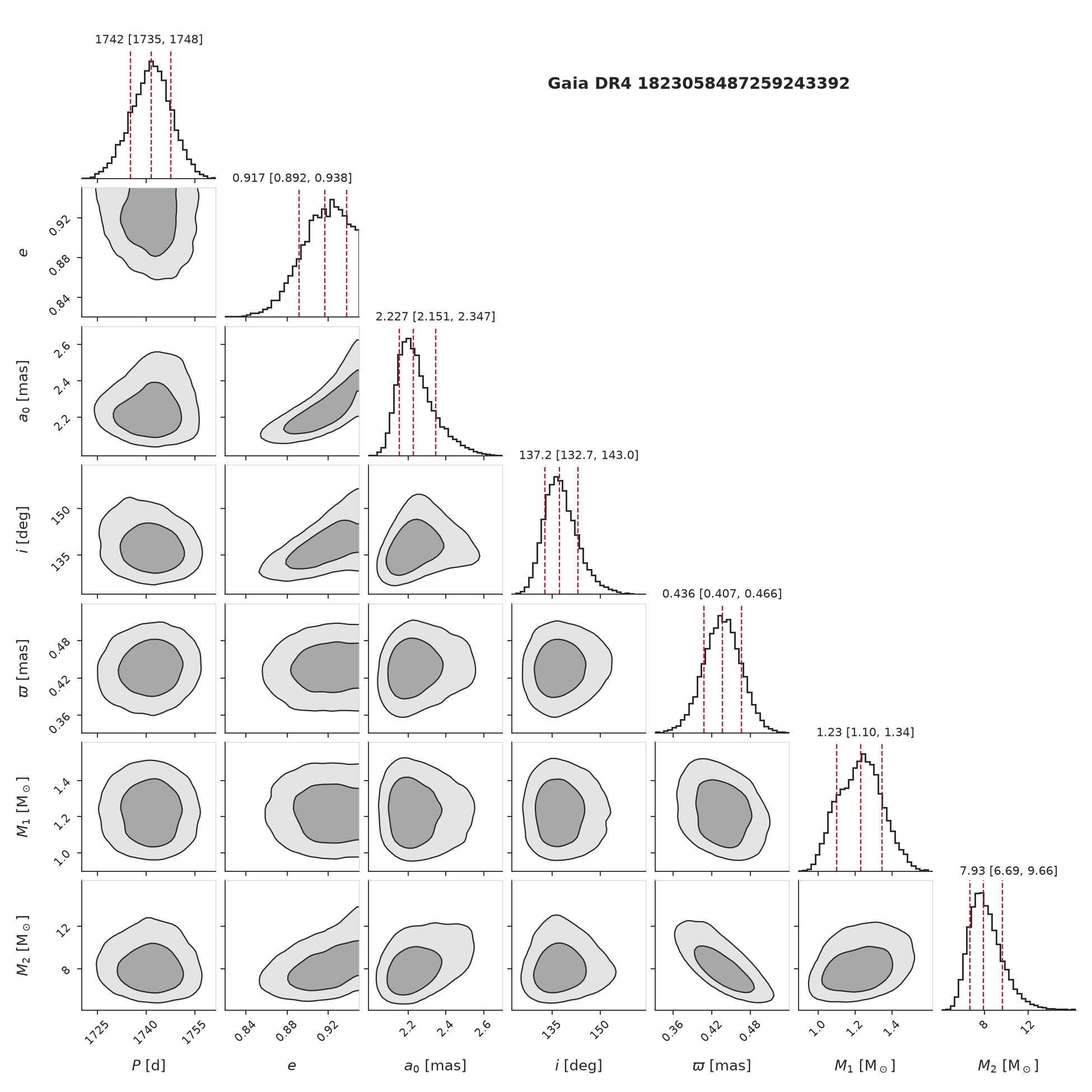}\hfill
    \includegraphics[width=0.32\textwidth]{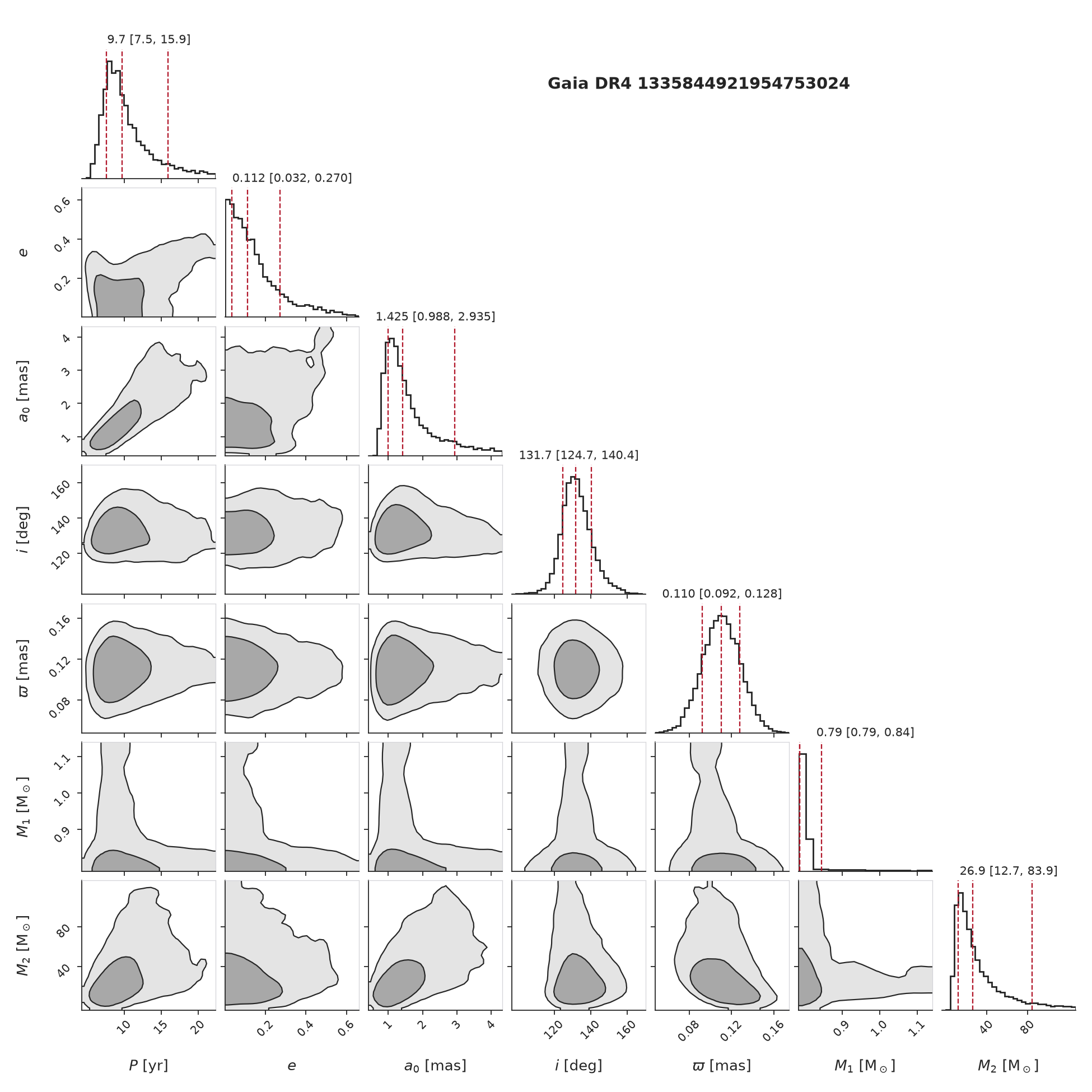}
    \caption{Posteriors of the orbits and masses of the \Ncand{} candidates, one panel per star (titled by its Gaia DR4 source ID): orbital period $P$ (in years for 1335), eccentricity $e$, semi-major axis of the photocentre $a_0$, inclination $i$, zero-point-corrected parallax $\varpi$, host mass $M_1$ and companion mass $M_2$. Dark and light grey: 68 and 95 per cent of the posterior; red dashed lines: 16th, 50th and 84th percentiles, also given above each histogram.}
    \label{fig:corners}
\end{figure*}

\begin{figure*}
    \centering
    \includegraphics[width=0.9\textwidth]{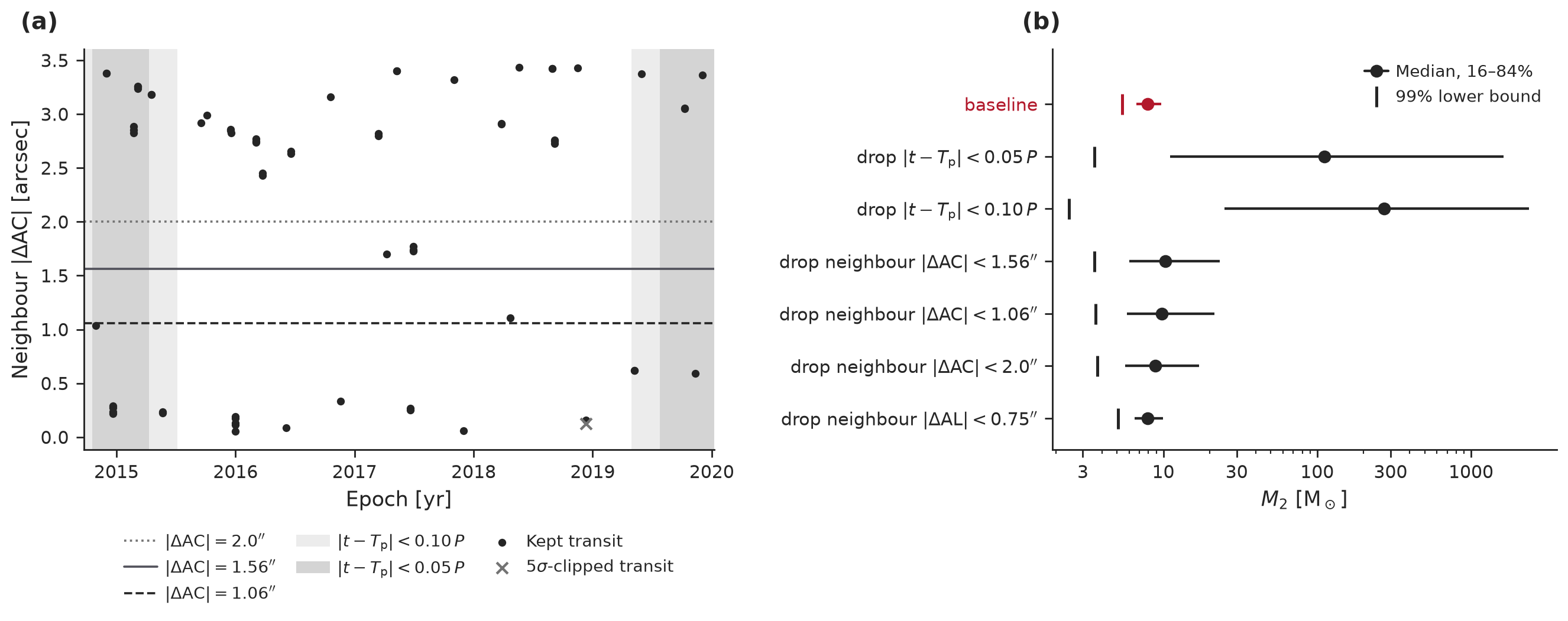}
    \caption{Leave-out tests for 1823. (a) Across-scan separation of the neighbour against epoch for all transits. (b) $M_2$ for each refit; the last row omits the 10 transits with the neighbour within 0.75\,arcsec along scan.}
    \label{fig:robust_1823}
\end{figure*}

\begin{figure*}
    \centering
    \includegraphics[width=0.9\textwidth]{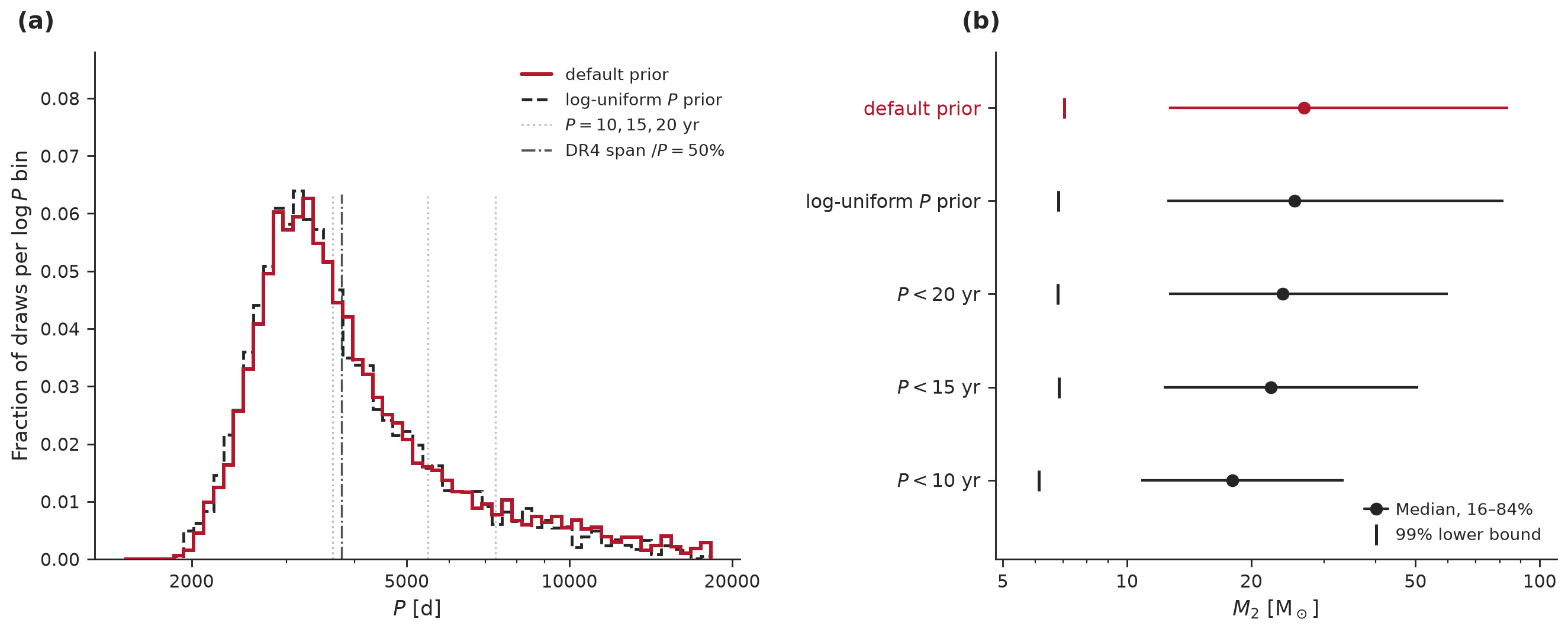}
    \caption{Effect of the period prior on 1335. (a) Posterior of $P$; dash-dotted line: $P$ equal to twice the time span of the transits ($3\,790$\,d). (b) $M_2$ for each prior; the truncated priors reweight the default posterior.}
    \label{fig:robust_1335}
\end{figure*}

Fig.~\ref{fig:corners} shows the posteriors of the orbit fits of Section~\ref{sec:orbits}, and Figs~\ref{fig:robust_1823} and \ref{fig:robust_1335} the tests of 1823 and 1335.
For the astrometry-only fits we run \textsc{nautilus} with $n_\mathrm{live}=500$ and $n_\mathrm{eff}=10\,000$.
The linear parameters have zero-mean Gaussian priors of width 100\,mas (offsets), 20\,mas (parallax), 50\,mas\,yr$^{-1}$ (proper motions) and $s$ (Thiele--Innes constants); $s$ and the jitter have log-uniform priors over 0.01--100 and 0.01--1\,mas, respectively.
The $\ln P$ range is divided into windows around the peaks of a preliminary likelihood scan in frequency and the remaining range; each window and the remainder are sampled separately, and the runs are combined with weights given by their evidences.
For 5853 the joint fit samples $(a_0, i, \omega, \Omega)$ and the parallax directly ($n_\mathrm{live}=700$, $2<P<25$\,yr), and an outlying radial velocity is drawn from a Gaussian of width 200\,km\,s$^{-1}$ about the systemic velocity.
The MIST v1.2 grid spans $-4.0\le[\mathrm{Fe/H}]\le+0.5$; host luminosities use the $G$-band bolometric correction of \citet{Andrae18} and a 10 per cent uncertainty on $A_G$.
Draws with no matching model (none for four hosts, 0.03 per cent for 5255 and 9.8 per cent for 1335) take $M_1$ from a randomly chosen matched draw of the same star, so that the orbit posterior is not truncated.

\section{Gaia DR4 non-single-star selection}
\label{app:missed}

\begin{figure*}
    \centering
    \includegraphics[width=\textwidth]{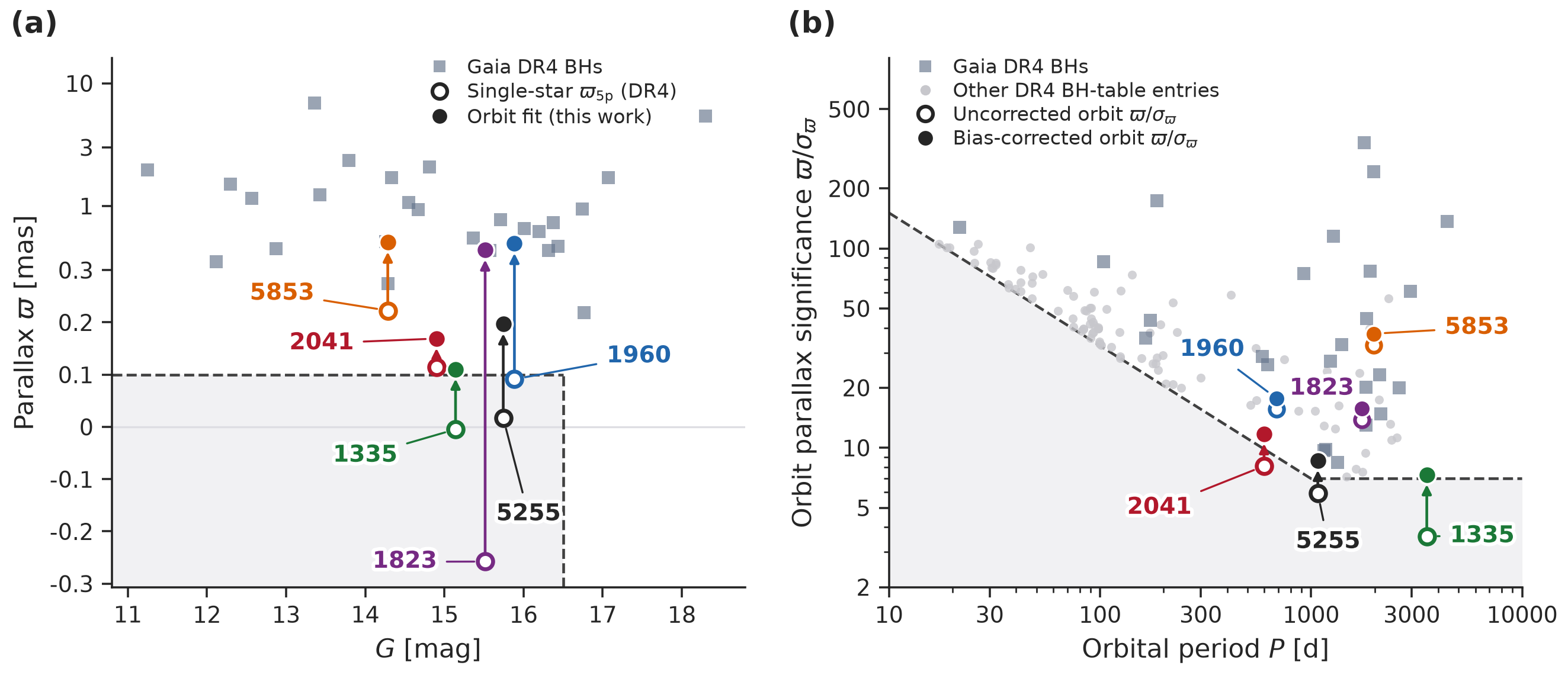}
    \caption{Gaia DR4 non-single-star selection criteria \citep[][Appendices~A and~B]{Arenou26} applied to our \Ncand{} candidates. (a) Input-list cut at $G<16.5$: stars in the shaded region ($\varpi_{5\mathrm{p}}\le0.1$\,mas, uncorrected) do not enter the non-single-star pipeline; arrows run from the uncorrected DR4 single-star parallax to our bias-corrected orbit parallax. (b) Publication cut for \texttt{Orbital} solutions, $\varpi/\sigma_\varpi>\max(7,700/P^{2/3})$ with $P$ in days (dashed). All \Ncand{} candidates are plotted from our orbit fits (no DR4 orbital solution is published for 2041 or 5853, and panel~b is hypothetical for the four excluded in panel~a), with arrows from uncorrected to bias-corrected $\varpi/\sigma_\varpi$ using the statistical orbit $\sigma_\varpi$. BH4 ($P=1.9$\,d) is off scale; the grey dots are the other 93 entries of the DR4 black-hole table.}
    \label{fig:why_missed}
\end{figure*}

Fig.~\ref{fig:why_missed} compares our \Ncand{} candidates with the input and publication cuts of the Gaia DR4 astrometric-binary pipeline \citep[][Appendices~A and~B]{Arenou26}, which operate on parallaxes before the zero-point bias correction ($-0.05$ to $-0.06$\,mas for our hosts; Table~\ref{tab:params} lists them after correction).
At $G<16.5$, a star outside the distance-limited sample ($\varpi+2\sigma_\varpi>2$\,mas) enters the NSS input list only if $\varpi_{5\mathrm{p}}>0.1$\,mas (the $\mathrm{RUWE}>1.15$ route opens only at $16.5<G<19$, and the acceleration route requires $\varpi_{5\mathrm{p}}>0.5$\,mas and $\varpi_{5\mathrm{p}}/\sigma_\varpi>20$).
Four candidates (1960, 1823, 5255 and 1335) have $\varpi_{5\mathrm{p}}=0.091$, $-0.258$, $0.017$ and $-0.005$\,mas and therefore satisfy none of the input criteria (Fig.~\ref{fig:why_missed}a): for 1960, 1823 and 5255 unmodelled orbital motion pulls $\varpi_{5\mathrm{p}}$ below 0.1\,mas (their uncorrected orbit parallaxes are 0.44, 0.38 and 0.14\,mas), whereas for 1335 the uncorrected orbit parallax (0.05\,mas) is itself below 0.1\,mas and only the bias correction raises it to 0.11\,mas.
2041 ($\varpi_{5\mathrm{p}}=0.115$\,mas) and 5853 ($0.223$\,mas) enter through the magnitude-limited route, but neither has a published DR4 orbital solution.
Using our orbit fits (Fig.~\ref{fig:why_missed}b), 2041 has an uncorrected parallax significance $\varpi/\sigma_\varpi=8.1$, below both the \texttt{Orbital} limit $\max(7,700/P^{2/3})=9.9$ at $P=599$\,d ($P$ in days) and the \texttt{OrbitalPoorlyConstrained} limit of 21, while removing the zero-point bias lifts it to 11.7 (or 9.6 with the 10-$\mu$as zero-point uncertainty included).
Hypothetically, had the four input-excluded stars been fitted, 1960 and 1823 would pass the \texttt{Orbital} cut uncorrected (15.7 and 13.8) and 5255 and 1335 would fail (5.9 and 3.6; 8.6 and 7.3 after bias correction, using statistical $\sigma_\varpi$).
5853 clears the parallax cut easily (32.7 uncorrected, 37.4 corrected), but our reproduction of DR4's prior-free orbit fit (a Levenberg--Marquardt fit of $(a_0,i,\omega,\Omega,P,e,T_p)$) converges at $e=0.9885$, inflating $\sigma_{a_0}$ to 4.96\,mas; the resulting $a_0/\sigma_{a_0}=0.81$ fails both \texttt{Orbital} ($a_0/\sigma_{a_0}>5$) and \texttt{OrbitalPoorlyConstrained} ($1\le a_0/\sigma_{a_0}<5$ and $e\le0.95$).

\section{Search benchmarks}
\label{app:benchmarks}
\begin{figure}
    \centering
    \includegraphics[width=\columnwidth]{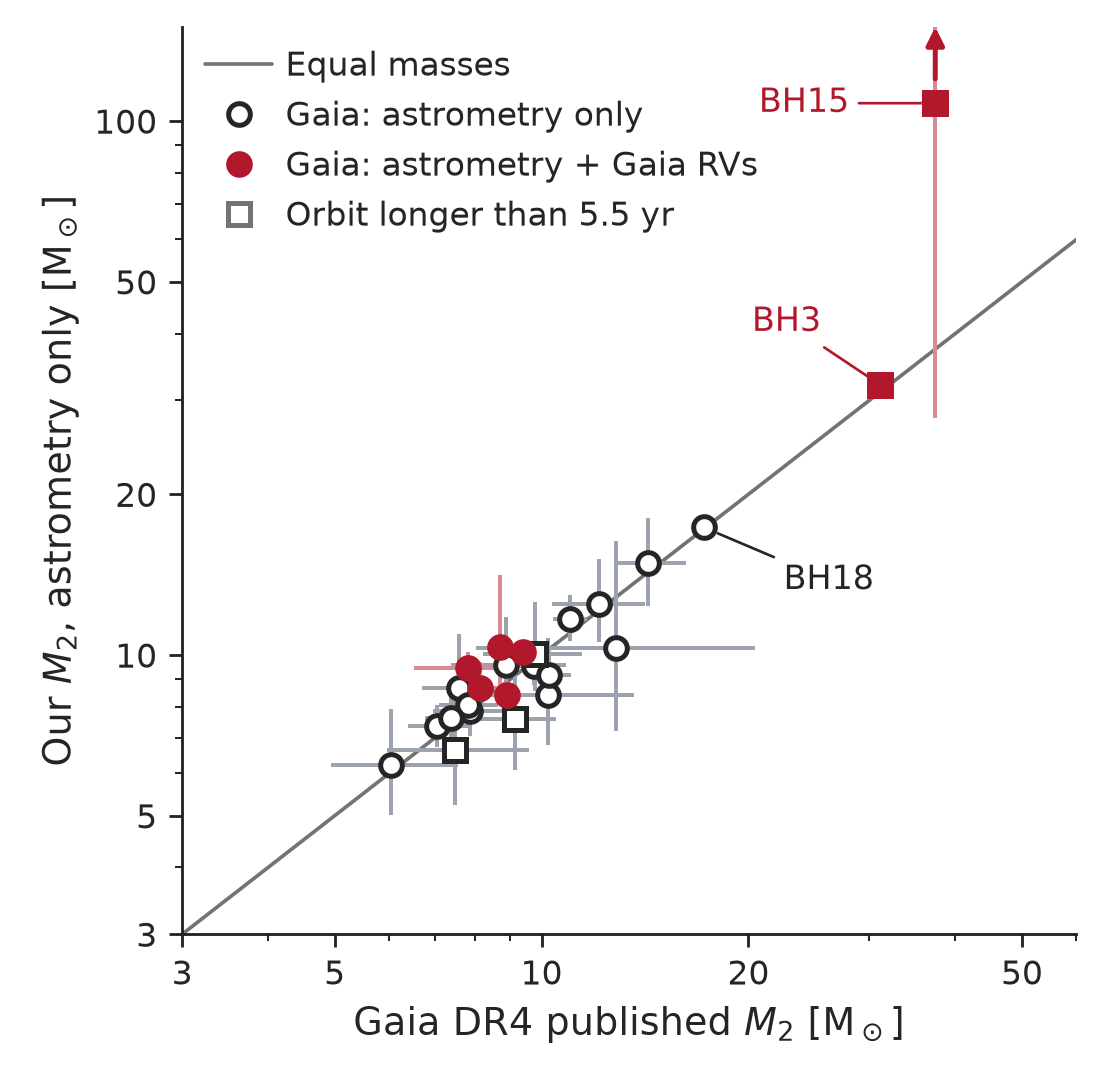}
    \caption{Companion masses of the 25 Gaia DR4 black holes with astrometric orbits: our fits (Section~\ref{sec:orbits}, with the published $M_1$ and a 10\,$\mu$as parallax zero-point uncertainty) against the published DR4 values \citep{GaiaBH26}. BH4 (1.88\,d), whose orbit is constrained mainly by radial velocities, is omitted (Section~\ref{sec:completeness}). Error bars: our 16--84 per cent intervals and the published uncertainties; the arrow marks the upper bar of BH15, which extends beyond the plotted range.}
    \label{fig:published_bh}
\end{figure}

Fig.~\ref{fig:published_bh} compares our astrometry-only companion masses of the published Gaia DR4 black holes with the published values (Section~\ref{sec:completeness}).

\section{Gaia RVS spectra of 2041}
\label{app:rvs2041}

\begin{figure*}
    \centering
    \includegraphics[width=\textwidth]{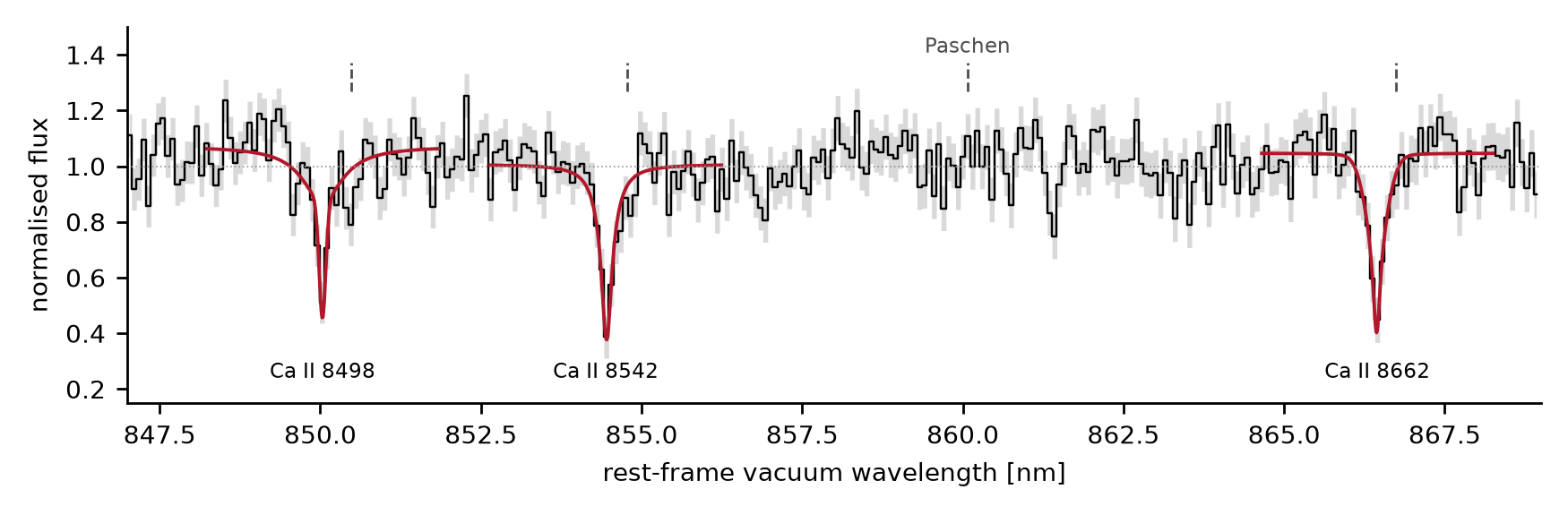}
    \caption{Co-added Gaia DR4 RVS spectrum of 2041 in the rest frame of the giant (61 transits, binned to 0.075\,nm; grey: $1\sigma$). Red: Gaussian+Lorentzian fits to the Ca\,\textsc{ii} triplet. Dashed ticks: Paschen 13--16, where a hot companion would absorb.}
    \label{fig:rvs2041}
\end{figure*}

Each of the 61 RVS epoch spectra of 2041 \citep{GaiaDR4} is divided by a linear continuum fitted outside $\pm0.35$\,nm of the Ca\,\textsc{ii} cores, shifted to the rest frame of the giant with the velocity curve fitted to the spectra on the median astrometric orbit ($K_1=61$\,km\,s$^{-1}$), and co-added with inverse-variance weights. The co-add reaches S/N\,$\approx10$ per resolution element (Fig.~\ref{fig:rvs2041}). We fit each Ca\,\textsc{ii} line within $\pm1.8$\,nm with a Gaussian core plus a Lorentzian, so that the equivalent width includes the wings, and estimate the uncertainty by re-co-adding 300 bootstrap resamples of the transits. This gives $\mathrm{EW}(8542)+\mathrm{EW}(8662)=4.5\,[3.6,5.3]$\,\AA. The integrated flux within a fixed window misses part of the wings and gives 2--3\,\AA. No Paschen absorption is seen at the systemic velocity.

\section{Pulsation timing of 5255}
\label{app:timing}
\begin{figure*}
    \centering
    \includegraphics[width=\textwidth]{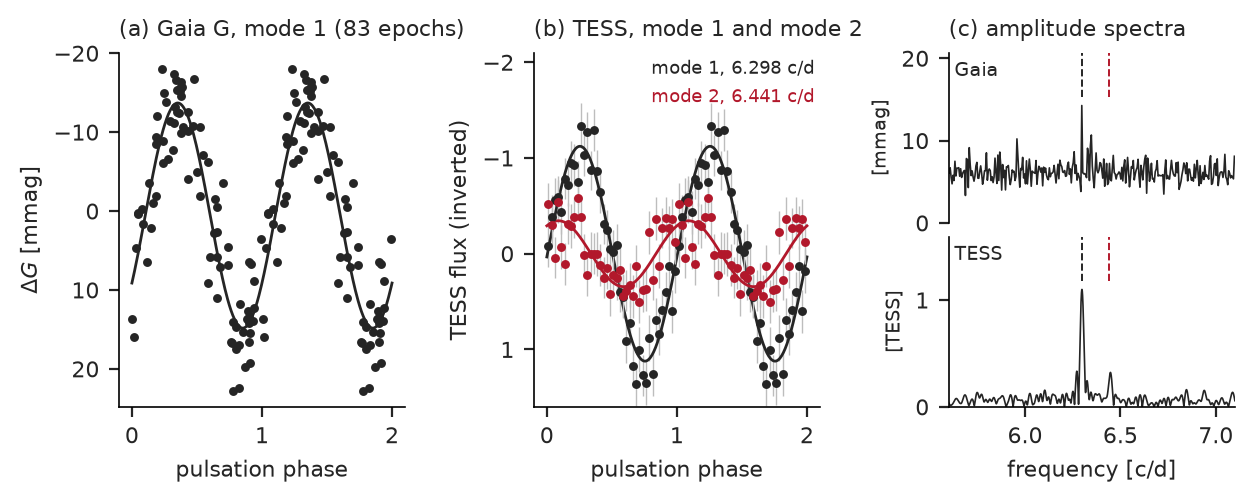}
    \caption{Pulsations of the host of 5255.
    (a) Gaia DR4 $G$ epochs (83, one outlier removed) folded at mode~1 (6.298\,d$^{-1}$), with the best-fitting sinusoid.
    (b) TESS sectors 63 and 64 folded at mode~1 (black, mode~2 subtracted) and at mode~2 (red, 6.441\,d$^{-1}$, mode~1 subtracted), averaged in 40 phase bins; the flux is in diluted, arbitrary units and inverted so that up is brighter, as in (a).
    (c) Amplitude spectra (unweighted least-squares sinusoid fits) of the Gaia epochs (top; maximum in 0.005-d$^{-1}$ bins) and of TESS sectors 63 and 64 (bottom); dashed lines mark modes 1 (black) and 2 (red).}
    \label{fig:lc5255}
\end{figure*}

The host of 5255 is a $\delta$~Scuti pulsator (Fig.~\ref{fig:lc5255}).
The Gaia DR4 $G$ epoch photometry \citep{GaiaDR4} has 84 epochs between 2014.6 and 2020.0; after removing one epoch more than five median absolute deviations from the fit, it shows a single mode at 6.2982\,d$^{-1}$ with a semi-amplitude of 14.3\,mmag.
TESS \citep{Ricker15} observed the star in seven sectors between 2019 and 2026; we extract light curves from full-frame-image cutouts \citep{Brasseur19}.
TESS resolves a second mode at 6.4415\,d$^{-1}$ with 0.31 of the amplitude of the first, which is not significant in Gaia (1.6\,mmag).
The TESS amplitudes are diluted by neighbours within the 21-arcsec pixels in this low-latitude field, so only the TESS pulsation phases are used.

\bsp
\label{lastpage}
\end{document}